\documentclass[journal=dce]{CUP-JNL-DTM}%
\usepackage{graphicx}
\usepackage{multicol,multirow}
\usepackage{amsmath,amssymb,amsfonts}
\usepackage{mathrsfs}
\usepackage{amsthm}
\usepackage{rotating}
\usepackage{appendix}
\usepackage{ifpdf}
\usepackage[T1]{fontenc}
\usepackage{newtxtext}
\usepackage{newtxmath}
\usepackage{textcomp}
\usepackage{xcolor}
\usepackage{lipsum}
\usepackage[colorlinks,allcolors=blue]{hyperref}
\usepackage{caption}
\usepackage{algorithm}
\usepackage{algpseudocode}

\newtheorem{theorem}{Theorem}[section]
\newtheorem{lemma}[theorem]{Lemma}
\newtheorem{corollary}[theorem]{Corollary}
\newtheorem{proposition}[theorem]{Proposition}
\theoremstyle{definition}
\newtheorem{remark}[theorem]{Remark}
\newtheorem{definition}[theorem]{Definition}

\numberwithin{equation}{section}

\jname{Preprint}
\articletype{PREPRINT}
\jyear{2026}

\begin{document}

\begin{Frontmatter}

\title{Sensor-Aware Proper Orthogonal Decomposition for Sparse Linear Reconstruction of High-Dimensional Fluid Flows
}

\author[1]{Kevin H. Manohar}
\author[2]{Krithika Manohar}
\author[1]{Owen Williams}


\address[1]{\orgdiv{William E. Boeing Department of Aeronautics and Astronautics}, \orgname{University of Washington}, \orgaddress{\city{Seattle}, \postcode{98105}, \state{WA},  \country{United States of America}}. \email{kmanoh@uw.edu}}

\address[2]{\orgdiv{Department of Mechanical Engineering}, \orgname{University of Washington}, \orgaddress{\city{Seattle}, \postcode{98105}, \state{WA},  \country{United States of America}}}

\authormark{Manohar K.H. et al.}



\abstract{

We introduce Sensor-Aware Proper Orthogonal Decomposition (SAPOD), a reduced-basis construction for reconstructing high-dimensional flow fields from sparse measurements. A bound on coefficient-estimation error identifies three sources of sensitivity: conditioning of the retained sensor--representation map, sensor-visible unresolved dynamics, and measurement noise. Motivated by this bound, SAPOD selects modes that are orthonormal in the sensor-induced metric and maximize retained sensor-visible variance, yielding a generalized eigenvalue problem and an efficient snapshot implementation. Under linear-Gaussian assumptions, we further show that the sensor-metric projection coefficients of inverse-noise-weighted SAPOD maximize mutual information with the measurements among all linear projections of the same rank. We assess the method on a laminar two-dimensional pitching-airfoil direct numerical simulation, the one-dimensional Kuramoto--Sivashinsky equation, and experimental particle image velocimetry measurements of turbulent separated flow over a three-dimensional Gaussian bump. Conventional proper orthogonal decomposition (POD) and SAPOD are compared using unregularized pseudoinverse and covariance-regularized Wiener estimators under QR-selected and random sensor configurations. Depending on sensor configuration and estimator, improvements with SAPOD range from modest to several orders of magnitude relative to unregularized Gappy POD, with the largest gains occurring when the POD sensor--representation map is poorly conditioned. In the experimental bump data, SAPOD-based estimates substantially reduce large-amplitude coherent artifacts present in POD-based reconstructions. 
These findings demonstrate the importance of accounting for sensor--representation compatibility in representation design for sparse reconstruction.
}

\end{Frontmatter}

\section*{Impact Statement}
Many engineering applications require reliable estimates of complex flow fields when full-field measurements are expensive, intrusive, or unavailable in real time. In experimental settings, sensor locations are often constrained by geometry, optical access, and instrumentation, limiting opportunities to optimize their placement. This work introduces a method for constructing reduced-order representations that account for the information available from a prescribed sensing configuration. Across simulated and experimental datasets, these sensor-aware representations improve reconstruction accuracy, particularly when conventional representations are poorly matched to the measurements. 
Once constructed, the reduced basis enables computationally inexpensive linear inference, making the approach attractive for low-latency flow estimation without modifying existing sensor configurations. These findings support the development of reliable flow estimation and monitoring methods in sensing-constrained engineering applications.


\section{Introduction}
\label{sec:introduction}

Reconstructing high-dimensional dynamical states from sparse measurements is a central challenge in experimental fluid mechanics, reduced-order modeling, and flow control \citep{rowley2017,brunton2020machine,manohar2018}. In experimental settings, full-field measurements are often limited by optical access, acquisition rate, experimental cost, or sensor intrusiveness, while the quantities required for analysis or control remain high dimensional \citep{adrian1991}. Consequently, sparse measurements must be used to infer flow states with substantially more degrees of freedom than are directly observed \citep{willcox2006,manohar2018}. Reliable reconstruction from such measurements depends on the information contained in the sensor array, the reduced representation of the state, and the estimator used to relate the measurements to the coordinates of that representation. Although sensor placement, representation design, and estimator design are intrinsically coupled in the reconstruction problem, they are often treated as separate design tasks. In this work, we focus on the representation-design problem and connect these tasks to construct the reduced basis around the information available from a prescribed sensing configuration.

The sparse reconstruction problem is formulated as follows. Let \(u\in\mathbb{R}^{M}\) denote a mean-subtracted state, where $M$ is the number of (e.g., spatial) degrees of freedom, and \(y=Hu+\varepsilon\in\mathbb{R}^{N_s}\) a set of $N_s$ sparse measurements obtained through the sensing operator \(H\in\mathbb{R}^{N_s\times M}\) with measurement noise $\varepsilon\in\mathbb{R}^{N_s}$. We consider a rank-\(r\) reconstruction \(u_r=\Psi_r q_r\), where the reduced representation \(\Psi_r\in\mathbb{R}^{M\times r}\) contains the retained modes and \(q_r\in\mathbb{R}^{r}\) their coefficients/coordinates.
The sparse reconstruction problem then consists of estimating the coefficient vector \(q_r\) from the measurements \(y\). The representation \(\Psi_r\) determines which coordinates are to be estimated, while the estimator maps the measurements to those coordinates; their compatibility with the sensing configuration enters explicitly through the sensor-representation map \(C_r=H\Psi_r\).

Proper Orthogonal Decomposition (POD) provides a natural reduced representation for such problems by identifying modes that optimally capture the variance, or energy, of a snapshot ensemble \citep{lumley1967structure,berkooz1993,holmes2012}. This property has made POD a standard basis for sparse flow reconstruction. For instance, Gappy POD is used to estimate POD coefficients from incomplete or sparse measurements through a least-squares problem \citep{everson1995,willcox2006}. Related approaches such as linear stochastic estimation (LSE), Wiener estimation, conditional estimation, or time-delayed variants are used to infer full fields or POD coefficients from limited measurements \citep{adrian1994,bonnet1994,tinney2006,hudy2007,durgesh2010}. More recently, nonlinear data-driven estimators have been used to infer flow fields and latent coordinates from sparse observations, including neural-network, recurrent, attention-based, and generative approaches \citep{fukami2021,erichson2020,guastoni2021, manohar2022, manohar2023,du2024}.

In many sparse-reconstruction approaches, considerable attention has been given to the estimator, while the representation to be estimated is often prescribed in advance. In the case of POD, the retained coordinates are selected according to their contribution to the full-state energy, although an energetic mode need not produce a strong or distinguishable response from a prescribed set of sensors. In particular, the coefficients must ultimately be inferred through \(C_r=H\Psi_r\), which risks the sparse reconstruction becoming poorly conditioned even when the retained basis provides an accurate low-rank approximation of the state. Related work has recognized this representation--measurement compatibility problem. In particular, \citet{mathelin2018} introduced Goal-Oriented BAsis Learning (GOBAL), which jointly learns a (possibly redundant) dictionary and its recovery map from the observations using sparse coefficient representations to minimize the reconstruction error. The present work addresses the same underlying problem by introducing \textit{Sensor-Aware Proper Orthogonal Decomposition (SAPOD)}, a POD-like linear framework that derives a basis whose modes are orthonormal in the sensor-induced metric through a generalized eigenvalue problem. This construction avoids iterative joint dictionary learning while providing explicit conditioning guarantees for the retained sensor--representation map.

Nonlinear estimators can help reduce the resulting reconstruction error by exploiting nonlinear correlations between the sensor measurements and the reduced coordinates, but they do not change the information inherently available about these target coordinates in the sensor measurements \citep{mathelin2018, erichson2020}. For instance, a sufficiently expressive estimator may instead achieve low training or in-distribution error by exploiting correlations between weakly observed coordinates and the measurements rather than information that uniquely identifies those coordinates. Such correlations may be less robust to changes in operating condition, sensor placement, or data distribution, thereby limiting generalization in practical sensing environments.

This issue becomes particularly important for multiscale systems, such as high-Reynolds-number turbulent flows, where physically relevant dynamics are distributed across a broad range of spatial and temporal scales, and an adequate
reduced representation may therefore require a large number of retained degrees of freedom to resolve key dynamical behavior \citep{jayaraman2019,callaham2019,manohar2023}. Sparse reconstruction becomes correspondingly more demanding because the available measurements may resolve
the large coherent structures substantially better than the smaller-scale dynamics \citep{encinar2019, manohar2023}. Consequently, recent work has explored physics-informed and frequency-domain linear estimators for turbulent flows; for example, \citet{arun2023} reconstruct velocity fluctuations in turbulent channel flow from sparse measurements using resolvent- and Spectral POD (SPOD)-based estimation. 
A separate challenge arises when the representation dimension becomes large relative to the number of sensors ($r\gg N_s$). In this regime, small modal-estimation errors can accumulate in the reconstructed field. For example, \citet{manohar2023} find that a long short-term memory (LSTM) neural network driven by time-resolved wall-pressure measurements is able to recover leading POD dynamics, spectra, and Reynolds stress distributions of a high-Reynolds-number turbulent separated flow from particle image velocimetry (PIV) data, while cumulative instantaneous reconstruction error increases as additional POD modes are included in the estimation model. Similarly, \citet{ozawa2022} show that POD-based reconstruction of a supersonic jet from near-field acoustic measurements is most successful for flow phenomena that are represented in the microphone signals. These observations are consistent with a broader limitation -- that increasing estimator complexity does not guarantee that the available measurements contain enough information to reliably infer all coordinates in a given reduced representation. This motivates designing the representation itself with explicit consideration of how its retained coordinates are observed through the sensing configuration.

A complementary body of work addresses this difficulty through sensor placement. Gappy-POD sensor selection, empirical interpolation, Discrete Empirical Interpolation Method (DEIM), QR-based DEIM (QDEIM), pivoted-QR methods, and related optimization procedures seek measurement locations that provide an informative or well-conditioned sampling of a
prescribed basis \citep{willcox2006,chaturantabut2010,drmac2016,manohar2018,karnik2024constrained}. On the other hand, Bayesian optimal experimental design (OED) provides a related statistical view, where sensor locations are selected to reduce posterior uncertainty or maximize an information-based design criterion \citep{alexanderian2014,alexanderian2021}. Recent formulations connect these ideas directly to data-driven low-rank reconstruction. For instance, \citet{farazmand2023} retain the inherent multidimensional structure of the state using a tensor representation and develop a tensorized DEIM procedure for sensor placement and reconstruction. More recently, \citet{klishin2026} consider noise-aware Bayesian reconstruction in a POD basis and characterize sensor configurations through a D-optimal criterion. These approaches differ in how the measurements are selected and how the state is represented computationally, but the sensing configuration is optimized with respect to a prescribed representation. In many experimental configurations, such as wind tunnel setups, sensor locations are constrained by geometry, optical or physical access, hardware or instrumentation packaging, leaving limited freedom to redesign the measurement system.

Reduced representation design has also been used to incorporate properties other than snapshot energy. Dynamic Mode Decomposition (DMD) identifies modes associated with approximate dynamical evolution \citep{schmid2010}, while SPOD organizes coherent structures by frequency \citep{sieber2016,towne2018}. Balanced Proper Orthogonal Decomposition (BPOD) is particularly relevant because it explicitly incorporates observability, together with controllability, into the reduced coordinates \citep{rowley2005,bui2005}. BPOD, however, addresses a different model-reduction problem in that it approximates balanced truncation for a linear input-output dynamical system using forward and adjoint impulse-response snapshots to approximate controllability and observability Gramians. Therefore, the resulting BPOD modes are associated with an assumed evolution model and its input-output dynamics. The problem considered in the present work is static in this sense; i.e., neither an evolution operator, an actuation model nor an adjoint simulation is assumed. Instead, we seek a representation directly from state snapshots and a prescribed measurement operator, with the objective of reconstructing the instantaneous state from sparse measurements.

The discussion above motivates the central question of this work:
\begin{center}
    \textit{How should a reduced representation be designed when its latent coordinates must be inferred from a prescribed set of sparse measurements?}
\end{center}


We address this problem with SAPOD, a reduced-basis construction adapted to a prescribed sensing operator. We derive SAPOD through the linear pseudoinverse estimator, which provides an analytically tractable baseline in which the principal mechanisms governing sparse reconstruction error can be isolated. Defining the sensor-induced quadratic form $G=H^\top H$, the construction imposes
\begin{equation}\label{eq:G_norm}
    \Psi_r^\top G \Psi_r=I_r,
\end{equation}
so that the retained sensor-representation map $C_r$ is well-conditioned, and then minimizes the remaining sensor-visible residual $H(u-\hat u_r)$, where $\hat u_r$ is the sensor-based reconstruction. The following generalized eigenvalue problem minimizes this residual:  
\begin{equation}\label{eq:gevp1}
    G\Sigma_uG\psi_j=\lambda_j G\psi_j,
\end{equation}
where $\Sigma_u=\mathbb{E}[uu^\top ]\in\mathbb{R}^{M\times M}$ is the state covariance, the generalized eigenvectors $\{\psi_j\}_{j=1}^r$ are the SAPOD modes forming the columns of the SAPOD basis $\Psi_r=[\psi_1,\ldots,\psi_r]\in\mathbb{R}^{M\times r}$, and $\{\lambda_j\}_{j=1}^r$ are the corresponding eigenvalues. In this sense, SAPOD can be viewed as the sensor-aware analogue of POD: POD captures variance in the full-state norm, whereas SAPOD captures variance in the metric $G$ induced by the measurements.

The main contributions are:
\begin{enumerate}
    \item We derive SAPOD as the solution \eqref{eq:gevp1} of a sensor-visible residual minimization problem motivated by a coefficient-error upper bound. This bound shows that sparse linear reconstruction error depends on inverse amplification through $\|C_r^\dagger\|_2^2$, sensor-visible unresolved dynamics, and measurement noise. By imposing sensor-metric $G$-orthonormality \eqref{eq:G_norm}, SAPOD directly controls the conditioning of the retained sensor--representation map $C_r=H\Psi_r$.

    \item We also show that, under a linear-Gaussian sensing model, the natural projection coefficients of inverse-noise-weighted SAPOD maximize mutual information with the sensor measurements among all rank-$r$ linear projections of the state. This establishes an exact correspondence between the SAPOD modes and the information-optimal projection directions through the sensing operator and sensor-noise covariance.
\end{enumerate}

The remainder of the paper is organized as follows. \S\ref{sec:sapod} formulates the sparse linear reconstruction problem, analyzes failure modes of sensor-unaware bases, derives the reconstruction error bound, and develops the SAPOD generalized eigenvalue problem. \S\ref{sec:information_theoretic_interpretation} develops the noise-weighted and information-theoretic interpretation of SAPOD. \S\ref{sec:methods} describes the implementation, datasets, baselines, sensor configurations, and metrics used for validation. \S\ref{sec:results} presents results for a laminar flow pitching-airfoil direct numerical simulation (DNS) dataset, a 1D Kuramoto--Sivashinsky system, and 2D planar particle image velocimetry (PIV) wind tunnel measurements of turbulent separated flow over a three-dimensional Gaussian bump. \S\ref{sec:discussion} discusses the results and practical implications of the linear framework. \S\ref{sec:conclusions} summarizes the main findings.

\section{Sensor-Aware Proper Orthogonal Decomposition}\label{sec:sapod}

\subsection{Linear Reconstruction Framework}\label{subsec:linear_reconstruction_framework}
Let $u \in \mathbb{R}^M$ denote a high-dimensional mean-subtracted state. We consider a decomposition
\begin{equation}\label{eq:state}
    u = \Psi_r q_r + \Psi_\perp q_\perp,
\end{equation}
where $\Psi_r = [\psi_1,\ldots,\psi_r]\in \mathbb{R}^{M \times r}$ is the retained basis, or representation matrix, and $q_r=[q^{(1)},\ldots,q^{(r)}]^\top \in\mathbb{R}^r$ is the corresponding vector of latent coordinates, also referred to as modal coefficients. The columns $\psi_j$ are the retained modes, and the entries $q^{(j)}$ are the modal coefficients associated with those modes. The matrix $\Psi_\perp$ spans the discarded subspace, with corresponding discarded coefficients $q_\perp$. The retained rank-$r$ component associated with this decomposition is
\begin{equation}\label{eq:true_recon}
    u_r = \Psi_r q_r.
\end{equation}

Measurements are obtained through a linear sensing operator
\begin{equation}\label{eq:linear_measurement_model}
    y = H u + \varepsilon,
\end{equation}
where $y \in \mathbb{R}^{N_s}$, $H \in \mathbb{R}^{N_s \times M}$, $N_s$ is the number of sensors, and $\varepsilon\in\mathbb{R}^{N_s}$ is measurement noise. Substituting \eqref{eq:state} into \eqref{eq:linear_measurement_model} gives
\begin{equation}\label{eq:measurement_model}
    y = C_r q_r + C_\perp q_\perp + \varepsilon,
\end{equation}
where
\begin{equation}\label{eq:sensor_mode_matrices}
    C_r = H \Psi_r, \qquad C_\perp = H \Psi_\perp.
\end{equation}
The matrix $C_r$ is the retained sensor--representation map: its $j$th column, $H\psi_j$, is the sensor signature of mode $\psi_j$. The matrix $C_\perp$ is the sensor image of the discarded/truncated subspace.

The reconstruction problem consists of estimating $q_r$ from $y$. In the linear setting, a natural estimator is given by the least-squares solution
\begin{equation}\label{eq:pinv}
    \hat{q}_r := C_r^\dagger y,
\end{equation}
where $(\cdot)^\dagger$ denotes the Moore--Penrose pseudoinverse. The corresponding sensor-based reconstructed (mean-subtracted) state is 
\begin{equation} \label{eq:sensor_recon}
    \hat u_r = \Psi_r \hat q_r.
\end{equation}

\subsection{Failure modes of sensor-unaware representations}\label{subsec:failure_modes}
The retained basis $\Psi_r$ may not be well aligned with the sensing geometry defined by $H$, in that $\Psi_r$ may contain modes that are poorly represented by $H$.
In particular, if \(\|H\psi_j\|_2 \approx 0\), the corresponding coefficient $q^{(j)}$ contributes little to the measurements and is difficult to infer from $y$. More generally, if the sensor signatures $\{H\psi_j\}_{j=1}^r$ -- i.e., the columns of $C_r$ -- are weak or nearly linearly dependent, then different combinations of modal coefficients produce similar sensor measurements. This makes $C_r$ ill-conditioned and the inverse problem \eqref{eq:pinv} becomes sensitive to perturbations. 

Formally, the stability of coefficient recovery depends on the singular values of $C_r$. In particular, if $C_r$ is rank deficient, then there exists a nonzero latent direction $\delta q_r$ such that $C_r \delta q_r=0$, suggesting that distinct coefficient vectors produce identical sensor measurements, which renders a non-unique inverse problem. On the other hand, if $C_r$ has full column rank but contains a small singular value, then perturbations in the coefficients along the corresponding singular direction produce only small changes in the measurements. This makes the recovery of these coefficients through the pseudoinverse highly sensitive to measurement perturbations. Concretely, for a measurement perturbation $\delta y$, the corresponding pseudoinverse estimate is \(\delta \hat q_r = C_r^\dagger \delta y\) by \eqref{eq:pinv} for a full-column-rank $C_r$, with worst-case amplification $\|C_r^\dagger\|_2 = 1 / \sigma_{\min}(C_r)$, where $\sigma_{\min}(C_r)$ denotes the minimum singular value of $C_r$\footnote{This is a standard result obtained by taking the singular value decomposition (SVD) of a matrix and bounding the spectral norm of its inverse, as follows. If the SVD of $C_r$ is $C_r=U_r\Sigma_rV_r^\top$ where $\Sigma_r=\mathrm{diag}(\sigma_1,\dots,\sigma_r)$ with $\sigma_1\geq\dots\geq\sigma_r >0$, then its pseudoinverse is $C_r^\dagger=V_r\Sigma_r^{-1}U_r^\top.$ Taking its spectral norm yields the stated result: $\|C_r^\dagger\|_2 = \| \Sigma_r^{-1} \|_2 = \max\big(\{1/\sigma_i\}_{i=1}^{r}\big) = 1/\sigma_r = 1/\sigma_{\min}.$  }.
Consequently, measurement perturbations satisfy
\(
    \|\delta\hat q_r\|_2
    \leq
    \|\delta y\|_2\,/\,\sigma_{\min}(C_r).
\)
The relative conditioning of the retained sensor-representation matrix is thus characterized by its condition number:
\begin{equation}\label{eq:C_r_condition_number}
    \kappa(C_r) = \frac{\sigma_{\max}(C_r)}{\sigma_{\min}(C_r)},
\end{equation}
where $\sigma_{\max}(C_r)$ denotes its largest singular value.

These observations highlight a limitation of sensor-unaware representations. A basis may retain modes that are energetic in the full state but weakly distinguishable from the available sensor measurements.
Regularized or nonlinear estimators may mitigate the resultant reconstruction error by exploiting statistical relationships between the measurements and retained coefficients of the training dataset. However, when these relationships provide limited information about certain latent coefficients, their estimates may be sensitive to changes in sensor noise, sensor-placement changes, or shifts in operating conditions, leading to degraded performance in practical environments. As a result, the underlying recoverability problem remains dependent on the combined sensing operator and reduced basis, $C_r=H\Psi_r$. This motivates designing reduced-order bases that explicitly account for the sensing geometry, so that the retained modal coordinates correspond to features that are distinguishable from the measurements.

\subsection{Theoretical reconstruction error analysis}\label{subsec:error_analysis}
We now analyze how the choice of representation affects sparse reconstruction under the linear pseudoinverse estimator. The purpose of this section is to identify the mechanisms by which a basis can make sparse reconstruction stable or unstable. 

Recall the decomposed measurement model \eqref{eq:measurement_model} where $C_r=H\Psi_r$ is the retained sensor-representation matrix and $C_\perp = H\Psi_\perp$ is the sensor image of the discarded subspace. We assume throughout this subsection that $C_r$ has full column rank, so that $C_r^\dagger C_r=I_r$.

\begin{lemma}[Exact coefficient error identity]
Under the measurement model \eqref{eq:measurement_model}, the linear pseudoinverse estimate \eqref{eq:pinv} 
satisfies
\begin{equation}\label{eq:exact_coeff_error}
    \hat q_r - q_r
    =
    C_r^\dagger C_\perp q_\perp + C_r^\dagger \varepsilon.
\end{equation}

\end{lemma}
\begin{proof}
Substituting the measurement model \eqref{eq:measurement_model} into the linear pseudoinverse estimator in \eqref{eq:pinv} gives
\[
\hat q_r
=
C_r^\dagger y
=
C_r^\dagger(C_r q_r + C_\perp q_\perp + \varepsilon).
\]
Since $C_r$ has full column rank, \(C_r^\dagger C_r = I_r\), and therefore
\[
\hat q_r
=
q_r + C_r^\dagger C_\perp q_\perp + C_r^\dagger \varepsilon.
\]
Rearranging gives \eqref{eq:exact_coeff_error}.
\end{proof}

Equation~\eqref{eq:exact_coeff_error} separates the latent error into two contributions. The first term arises from discarded dynamics that remain visible to the sensors, which enter the measurements through $C_\perp q_\perp$ and are mapped into the retained coordinates by $C_r^\dagger$. The second term is direct amplification of measurement noise by the same inverse map. Thus, this identity shows that poor conditioning of $C_r$ amplifies both unresolved sensor-visible content and sensor noise.

Next, we pass from this deterministic error identity to a mean-square error decomposition. We assume that $q_\perp$ and $\varepsilon$ are zero mean, with second moments $\Sigma_\perp := \mathbb E[q_\perp q_\perp^\top]$ and $\Sigma_\varepsilon := \mathbb E[\varepsilon \varepsilon^\top]$,
and cross-covariance
\(
    \Sigma_{\perp\varepsilon} := \mathbb E[q_\perp \varepsilon^\top].
\)   
No whiteness assumptions are imposed on either \(q_\perp\) or \(\varepsilon\); the discarded coordinates may be correlated with one another, and the sensor noise may be correlated.

\begin{lemma}[Mean-square coefficient error]\label{lemma:mse}
Under the preceding assumptions, 

\begin{equation}\label{eq:full_exp_coeff_MSE} 
\mathbb E\|\hat q_r-q_r\|_2^2
    = \operatorname{tr} \left( C_r^\dagger C_\perp \Sigma_\perp C_\perp^\top (C_r^\dagger)^\top \right) 
    + \operatorname{tr} \left( C_r^\dagger \Sigma_\varepsilon (C_r^\dagger)^\top \right) 
    + 2\,\operatorname{tr} \left( C_r^\dagger C_\perp \Sigma_{\perp\varepsilon} (C_r^\dagger)^\top \right). 
\end{equation}

If \(q_\perp\) and \(\varepsilon\) are uncorrelated, so that 
\( \Sigma_{\perp\varepsilon}=0,
\)
then the cross term vanishes and \eqref{eq:full_exp_coeff_MSE} becomes

\begin{equation}\label{eq:exp_coeff_MSE} 
\mathbb E\|\hat q_r-q_r\|_2^2 = \operatorname{tr} \left( C_r^\dagger C_\perp \Sigma_\perp C_\perp^\top (C_r^\dagger)^\top \right) + \operatorname{tr} \left( C_r^\dagger \Sigma_\varepsilon (C_r^\dagger)^\top \right).
\end{equation} 

\end{lemma}

\begin{proof}
    See Appendix~\ref{app:mse_proof}.
\end{proof}

The first term in \eqref{eq:exp_coeff_MSE} is the contribution of sensor-visible unresolved dynamics, while the second is the contribution of measurement noise. Both are filtered through $C_r^\dagger$, which motivates the following upper bound.

\begin{theorem}[Expected coefficient MSE upper bound]{\label{th:upperBoundCoeffError}}
Assume $\Sigma_{\perp\varepsilon}=0$. Then the mean-square coefficient estimation error satisfies
\begin{equation}\label{eq:exp_coeff_mean_upper_bound}
    \mathbb E\|\hat q_r-q_r\|_2^2
    \le
    \|C_r^\dagger\|_2^2 
    \left[ 
    \underbrace{
    \operatorname{tr}
    \left(
        C_\perp \Sigma_\perp C_\perp^\top
    \right)
    }_{\mathrm{sensor-visible\,\,unresolved\,\,energy}}
    + 
    \underbrace{
    \operatorname{tr}(\Sigma_\varepsilon)
    }_{\mathrm{sensor-noise\,\,variance}} 
    \right]
\end{equation}
\end{theorem}

\begin{proof}
Define
\(
M := (C_r^\dagger)^\top C_r^\dagger \succeq 0,
\)
and
\(
N_1 := C_\perp \Sigma_\perp C_\perp^\top \succeq 0,\,
N_2 := \Sigma_\varepsilon \succeq 0.
\)
Using \eqref{eq:exp_coeff_MSE},
\[
\mathbb E\|\hat q_r-q_r\|_2^2
=
\operatorname{tr}(M N_1)
+
\operatorname{tr}(M N_2).
\]
Applying the trace inequality in Lemma~\ref{lemma:trace_inequality} to each term yields:
\[
\operatorname{tr}(M N_1)
\le
\|M\|_2 \operatorname{tr}(N_1),
\qquad
\operatorname{tr}(M N_2)
\le
\|M\|_2 \operatorname{tr}(N_2).
\]
Since
\(
\|M\|_2
=
\|(C_r^\dagger)^\top C_r^\dagger\|_2
=
\|C_r^\dagger\|_2^2,
\)
the stated result \eqref{eq:exp_coeff_mean_upper_bound} follows.
\end{proof}

The bound in \eqref{eq:exp_coeff_mean_upper_bound} identifies two basis-dependent mechanisms. The factor \(\|C_r^\dagger\|_2^2\) measures inverse amplification: if the retained sensor-representation map, \(C_r\), is poorly conditioned, both unresolved content and measurement noise are magnified in the inferred coordinates. The term $\operatorname{tr} \left( C_\perp\Sigma_\perp C_\perp^\top \right)$ measures the amount of discarded dynamics that remains visible to the sensors. Thus, a representation may -- under the pseudoinverse estimator \eqref{eq:pinv} -- lead to poor reconstructions either because its retained coordinates are hard to infer, or because its discarded coordinates continue to contaminate the measurements.

This observation exposes a limitation of sensor-unaware basis design for sparse reconstruction. Standard POD chooses an orthonormal basis $\Phi_r$ to minimize the full-state projection error
\begin{equation}\label{eq:pod_full_state_objective}
    \min_{\Phi_r^\top \Phi_r=I_r} \mathbb{E}\|u - \Phi_r \Phi_r^\top u\|_2^2,
\end{equation}
without accounting for how the retained and discarded directions are seen by the sensors. However, the error bound \eqref{eq:exp_coeff_mean_upper_bound} shows that sparse reconstruction depends on the sensor images of both subspaces through $C_r=H\Psi_r$ and $C_\perp = H\Psi_\perp$. A mode can be energetic in the full state while being weakly observable by the sensors, and discarded modes can still be strongly visible in the measurements, echoing the discussion in \S\ref{subsec:failure_modes}.

The error bound thus suggests a sensor-aware representation principle: for a prescribed sensing operator \(H\), the retained latent coordinates should be well-conditioned in sensor space, while the discarded sensor-visible residual should be minimized. The next subsection derives the basis that satisfies these requirements.

\subsection{Derivation of the SAPOD basis}
\label{subsec:sapod_solution}

We now convert this principle into an optimization problem. The SAPOD construction first sets the conditioning amplification \(\|C_r^\dagger\|_2^2\) to unity by imposing orthonormality in the sensor-induced metric defined below, and then selects the basis that minimizes the remaining sensor-visible residual.

\begin{definition}
     Let $G := H^\top H\succeq0$ denote the sensor-induced quadratic form.
\end{definition}

\begin{proposition}[Sensor-metric orthonormality implies perfect conditioning]\label{prop:G_ortho}
    Let $H \in \mathbb R^{N_s \times M}$, $G := H^\top H$, and let $\Psi_r \in \mathbb R^{M\times r}$ be a full-column-rank basis satisfying the sensor-metric orthonormality constraint:
    \begin{equation}\label{eq:G_ortho}
        \Psi_r^\top G \Psi_r = I_r.
    \end{equation}

    With the retained sensor--representation map defined as $C_r := H\Psi_r \in \mathbb R^{N_s \times r}$, it can be shown that $C_r^\top C_r = I_r$, and consequently $\kappa(C_r) = 1$ and $\|C_r^\dagger\|_2 = 1$.
\end{proposition}
\begin{proof}
    See Appendix~\ref{app:G_ortho_proof}.
\end{proof}

Thus, enforcing \eqref{eq:G_ortho} makes the retained modes orthonormal as seen by the sensors. In the error bound \eqref{eq:exp_coeff_mean_upper_bound}, this reduces the inverse-amplification factor to unity. The remaining basis-design problem is therefore to choose, among all $G$-orthonormal bases, the one that minimizes the portion of the unresolved reconstruction error visible to the sensors.

To express this residual as a function of the retained subspace, we first identify the noiseless reconstruction produced by the pseudoinverse estimator (i.e., \eqref{eq:pinv} for the noiseless measurement model $y=Hu$). For a basis satisfying \eqref{eq:G_ortho}, we can define the
\(G\)-projection coefficients of the state \(u\) by
\begin{equation}
    q_r^G := \Psi_r^\top G u .
    \label{eq:q_r_G}
\end{equation}
The associated \(G\)-orthogonal projected state is
\begin{equation}
    u_r^G
    =
    \Psi_r q_r^G
    =
    \Psi_r\Psi_r^\top G u.
    \label{eq:u_r_G}
\end{equation}
These quantities are the ideal noiseless
coefficients and state obtained by projecting \(u\) onto
\(\operatorname{span}(\Psi_r)\) in the sensor-induced metric $G$. 

Moreover, $q_r^G$ and $u_r^G$ are directly connected to the sensor-based estimator. In the noiseless
case \(y=Hu\),
\begin{align}
    \hat q_r
    &=
    C_r^\dagger y \qquad \eqref{eq:pinv} \nonumber\\
    &=
    C_r^\top Hu
    \quad \text{(Proposition~\ref{prop:G_ortho})} \nonumber\\
    &=
    q_r^G \qquad \eqref{eq:q_r_G}.
    \label{eq:q_r_G_hat_q_r}
\end{align}
Thus, in the absence of measurement noise, the sensor-based reconstruction coincides with the \(G\)-orthogonal projection:
\begin{equation}
    \hat u_r
    =
    \Psi_r\hat q_r
    =
    \Psi_r q_r^G
    =
    u_r^G .
    \label{eq:u_r_hat_G}
\end{equation}
With measurement noise, \(\hat u_r\) contains an additional noise-induced component. Since that contribution has already been accounted for in the error bound \eqref{eq:exp_coeff_mean_upper_bound}, the remaining basis-design problem is to minimize the sensor-visible signal residual
\begin{equation}\label{eq:sensor_visible_residual}
    \mathcal{E}(\Psi_r) := \mathbb E\|H(u-u_r^G)\|_2^2 .
\end{equation}

\begin{lemma}[Error bound minimization under $G$-orthonormality]\label{lemma:min_bound}
    Let $\Psi_r$ be restricted to the admissible class $\mathcal A_r := \{ \Psi_r \in \mathbb R^{M\times r} : \Psi_r^\top G \Psi_r = I_r \}$.
    For $\Psi_r\in\mathcal{A}_r$, let $u_r^G=\Psi_r\Psi_r^\top G u$ denote the associated $G$-orthogonal projected state. 
    
    Consider the upper bound on the mean-square coefficient estimation error \eqref{eq:exp_coeff_mean_upper_bound}:
    \[
    \mathcal B(\Psi_r) := \|C_r^\dagger\|_2^2 \left[ \operatorname{tr}\!\left(C_\perp \Sigma_\perp C_\perp^\top \right) + \operatorname{tr}(\Sigma_\varepsilon) \right].
    \]
    Over $\mathcal A_r$, minimizing $\mathcal B(\Psi_r)$ is equivalent, up to the basis-independent measurement-noise term $\operatorname{tr}(\Sigma_\varepsilon)$, to minimizing the expected sensor-visible residual
    $\mathcal{E}(\Psi_r)= \mathbb E\|H(u- u_r^G)\|_2^2$ of \eqref{eq:sensor_visible_residual}.
\end{lemma}
\begin{proof}
    See Appendix~\ref{app:min_bound_proof}.
\end{proof}

This objective has a direct interpretation: after conditioning has been controlled by enforcing \eqref{eq:G_ortho}, the optimal basis is the one that leaves as little sensor-visible energy as possible in the discarded subspace, or equivalently, retains as much sensor-visible energy as possible in the reduced representation. In this sense, SAPOD is a POD-like variational problem, but posed in the inner product induced by the sensing matrix rather than in the standard Euclidean state norm.

\begin{lemma}[Equivalent captured-energy objective]\label{lemma:objective_equivalence}
    Under the $G$-orthonormality constraint \eqref{eq:G_ortho} ($\Psi_r^\top G \Psi_r = I_r$), minimizing the expected sensor-visible residual \eqref{eq:sensor_visible_residual} ($\mathcal{E}(\Psi_r)= \mathbb E\|H(u-u_r^G)\|_2^2$) is equivalent to maximizing the captured sensor-visible variance:
    \begin{equation}\label{eq:obj_equivalence}
        \max_{\Psi_r^\top G \Psi_r = I_r} \operatorname{tr}\!\left(\Psi_r^\top G \Sigma_u G \Psi_r \right).
    \end{equation}
    
\end{lemma}
\begin{proof}
    See Appendix~\ref{app:objective_equivalence_proof}.
\end{proof}

Equation~\eqref{eq:obj_equivalence} is the sensor-aware analogue of the POD variance-maximization problem. Standard POD maximizes variance in the full state norm, whereas SAPOD maximizes variance after the state has been observed through the sensor-induced metric $G$.

\begin{theorem}[Sensor-aware POD basis]\label{th:sapod}
    Let $G = H^\top H \succeq 0$. 
    The rank-$r$ basis satisfying $\Psi_r^\top G \Psi_r = I_r$ that minimizes $\mathcal E(\Psi_r) = \mathbb E\|H(u- u_r^G)\|_2^2$ is given by the leading generalized eigenvectors of:
    \begin{equation}\label{eq:gevp}
        G \Sigma_u G \psi = \lambda\, G \psi.
    \end{equation}
\end{theorem}
\begin{proof}
    See Appendix~\ref{app:sapod_proof}.
\end{proof}

Therefore, under the $G$-orthonormality constraint \eqref{eq:G_ortho}, the SAPOD basis $\Psi_r$ -- given by the leading generalized eigenvectors of \eqref{eq:gevp} -- removes conditioning amplification in the retained sensor-representation map and minimizes the remaining sensor-visible residual. The resulting modes are optimal for sparse linear reconstruction in the sense that they capture the most variance visible through the prescribed sensing operator $H$ while maintaining a perfectly conditioned latent sensor-representation map, $C_r=H\Psi_r$. 

It is useful to distinguish the interpretation of the SAPOD eigenvalues from that of standard POD eigenvalues. In standard POD, the eigenvalues measure variance captured in the Euclidean state norm, and their cumulative sum gives the optimal rank-\(r\) energy content of the data. In SAPOD, the generalized eigenvalues instead measure variance captured in the sensor-induced metric. For a \(G\)-normalized SAPOD mode \(\psi_j^\top G\psi_j=1\), the associated eigenvalue satisfies
\(
    \lambda_j
    =
    \psi_j^\top G\Sigma_uG\psi_j
\)
by \eqref{eq:gevp}.
Thus \(\lambda_j\) quantifies sensor-visible variance.
\section{Noise-Weighted and Information-Theoretic Interpretation}
\label{sec:information_theoretic_interpretation}

The SAPOD derivation in \S\ref{sec:sapod} defines sensor awareness through the quadratic
metric $G = H^\top H$, which corresponds to measuring sensor-space residuals in the standard Euclidean norm. This is appropriate when all sensor channels are treated equally. In many settings, however, different sensors may have different noise levels, or the sensor noise may be correlated. In that case, the natural sensor-space norm is a noise-weighted norm that penalizes errors according to the inverse sensor-noise covariance.

This motivates the \textit{weighted SAPOD} formulation in \S\ref{subsec:weighted_sapod}, where the sensing metric is generalized from $G=H^\top H$ to $G_W=H^\top W H$, with $W\succeq0$. \S\ref{subsec:mi} then shows that this construction has an information-theoretic interpretation. Under a linear-Gaussian sensing model - with a Gaussian-distributed state, linear measurements \eqref{eq:linear_measurement_model}, and independent Gaussian sensor
noise $\varepsilon\sim\mathcal N(0,R)$, $R\succ0$ - the natural projection coefficients of inverse-noise-weighted SAPOD ($W=R^{-1}$) maximize mutual information with the measurements among all rank-$r$ linear projections of the state. Thus, the noise-weighted SAPOD construction identifies latent coordinates
whose uncertainty is most reduced by the available measurements.


\subsection{Weighted SAPOD}\label{subsec:weighted_sapod}
The SAPOD derivation in \S\ref{subsec:sapod_solution} uses the Euclidean norm to measure sensor-space residuals, \(\|H(u-\hat u_r)\|_2^2,\)
which induces the sensor metric
\(G = H^\top H.\)
Defining $W\succeq0$ to be a sensor-space weighting matrix, and the transformed sensing operator as $H_W := W^{1/2} H\label{eq:H_W}$ so that $H_W^\top H_W = H^\top W H = G_W$, we can show that Theorem~\ref{th:sapod} applies directly to $H_W$ since the weighted residual $\|W^{1/2}H(u-\hat u_r)\|_2^2$ is exactly the unweighted SAPOD residual applied to $H_W$:

\begin{corollary}[Weighted sensor-aware POD basis]
Let \(W\succeq0\), \(G_W := H^\top W H,\) and assume the set of $G_W$-orthonormal rank-$r$ bases satisfying $\Psi_r^\top G_W \Psi_r=I_r$ is nonempty.
Then the rank-\(r\) basis minimizing the weighted sensor-visible residual
\(
\mathcal E_W(\Psi_r)
=
\mathbb E\big[\|W^{1/2}H(u- u_r^{G_W})\|_2^2\big]
\), where $u_r^{G_W}=\Psi_r \Psi_r^\top G_W u$,
is given by the leading generalized eigenvectors of
\begin{equation}\label{eq:weighted_gevp}
    G_W\Sigma_uG_W\psi
=
\lambda G_W\psi.    
\end{equation}

\end{corollary}

\begin{proof} 
Immediate from Theorem~\ref{th:sapod} applied to \(H_W=W^{1/2}H\). 
\end{proof}

The unweighted choice \(W=I\) is natural for white sensor noise $\varepsilon\sim \mathcal N(0,\sigma^2 I)$.
For correlated or heteroscedastic noise, $\varepsilon\sim\mathcal N(0,R), ~ R\succ0,$
the inverse-noise-weighted residual 
\[ \|R^{-1/2}H(u- u_r^{G_W})\|_2^2 \]
corresponds to $\label{eq:inverse_noise_weighting}
    W=R^{-1}, ~ G_R=H^\top R^{-1}H,$
which is equivalent to applying SAPOD after whitening the sensor measurements by \(R^{-1/2}\). The following \S\ref{subsec:mi} shows this choice is also the information-theoretically optimal one.

\subsection{Information-Theoretic Interpretation}\label{subsec:mi}

The preceding subsection introduces weighted SAPOD from the perspective of sensor-space residuals. We now give a complementary statistical interpretation, in that a useful latent coordinate should be one whose uncertainty is reduced by the available measurements. Mutual information provides a natural framework to quantify this reduction in uncertainty.

\subsubsection{Mutual information and information-null directions}
\label{subsec:information_null_directions}
Mutual information measures the statistical dependence between two variables,
or equivalently the reduction in uncertainty about one variable given the other.

\begin{definition}[Mutual information]
For random variables \(a\) and \(b\) with joint density or probability mass
function \(p(a,b)\), the mutual information is defined as
\begin{equation}
    I(a;b)
    =
    \mathbb E_{a,b}
    \left[
        \log
        \frac{p(a,b)}{p(a)p(b)}
    \right],
    \label{eq:mi}
\end{equation}
whenever the expectation is well defined \citep{cover1999}. Equivalently,
\(I(a;b)\) is the Kullback--Leibler divergence between the joint distribution
\(p(a,b)\) and the product of the marginals \(p(a)p(b)\).
\end{definition}

\begin{definition}[Conditional mutual information]
For random variables \(a\), \(b\), and \(c\), the conditional mutual information
is, 
\begin{equation}
    I(a;b\mid c)
    =
    \mathbb E_{a,b,c}
    \left[
        \log
        \frac{p(b\mid a,c)}{p(b\mid c)}
    \right],
    \label{eq:cond_mi}
\end{equation}
whenever the conditional densities are well defined.
\end{definition}

\begin{proposition}[Information-null coordinate]
\label{prop:information_null_direction}
Let \(q=(q_j,q_{-j})\) be a latent vector, where \(q_j\) is one coordinate and
\(q_{-j}\) denotes the remaining coordinates. If
\begin{equation}
    p(y\mid q_j,q_{-j})
    =
    p(y\mid q_{-j}),
    \label{eq:information_null_condition}
\end{equation}
then
\begin{equation}
    I(q_j;y\mid q_{-j})=0.
\end{equation}
\end{proposition}

\begin{proof}
By definition,
\begin{equation}
    I(q_j;y\mid q_{-j})
    =
    \mathbb E_{q_j,y,q_{-j}}
    \left[
        \log
        \frac{p(y\mid q_j,q_{-j})}{p(y\mid q_{-j})}
    \right].
\end{equation}
If \eqref{eq:information_null_condition} holds, then the logarithm is zero everywhere, and therefore the conditional mutual information vanishes.
\end{proof}

Condition~\eqref{eq:information_null_condition} states that \(q_j\) is conditionally independent of the measurements given the remaining latent coordinates $q_{-j}$: i.e., \(y\perp q_j\mid q_{-j}\). Thus \(q_j\) contributes no additional sensor-relevant information beyond that already contained in \(q_{-j}\). In the linear model \(y=C_r q_r+C_\perp q_\perp+\varepsilon\), the analogous situation occurs when the column of \(C_r\) associated with \(q_j\) is zero: i.e., perturbing \(q_j\) leaves the measurements unchanged. More generally, small or nearly dependent columns of \(C_r\) correspond to weakly distinguishable latent directions, which - consistent with Proposition~\ref{prop:information_null_direction} - are information-poor.


\subsubsection{Linear-Gaussian consistency: Recovering SAPOD}
\label{sec:linear_gauss}

\begin{theorem}[Information optimality of noise-weighted SAPOD coordinates]
\label{th:linear_gaussian_equivalence}

Let $u\sim\mathcal N(0,\Sigma_u)$ with $\Sigma_u\succ0$, and let
\[
    y=Hu+\varepsilon,
    \qquad
    \varepsilon\sim\mathcal N(0,R),
    \qquad R\succ0,
\]
where $\varepsilon$ is independent of $u$. Define
\[
    G_R:=H^\top R^{-1}H,
    \qquad
    \Sigma_{u|y}:=(\Sigma_u^{-1}+G_R)^{-1} \succ 0,
\]
where $\Sigma_{u|y}$ denotes the
conditional covariance of $u$ given $y$.
Assume $1\le r\le\operatorname{rank}(G_R)$.

Among all full-column-rank matrices $V_r\in\mathbb R^{M\times r}$, the mutual-information objective
\begin{equation}
    \max_{\operatorname{rank}(V_r)=r}
    I(V_r^\top u;y)
    \label{eq:mi_max_objective}
\end{equation}
is attained by the subspace spanned by the leading generalized eigenvectors $v_j$ satisfying
\begin{equation}
    \Sigma_u v_j
    =
    \kappa_j\Sigma_{u|y}v_j.
    \label{eq:mi_generalized_eigenproblem}
\end{equation}

Let $\psi_j$ denote the corresponding noise-weighted SAPOD modes that satisfy
\begin{equation}
    G_R\Sigma_uG_R\psi_j
    =
    \lambda_jG_R\psi_j,
    \label{eq:mi_sapod_correspondence}
\end{equation}
with $\lambda_1\ge \cdots \ge \lambda_r>0$. The information-optimal projection directions $v_j$ can be normalized so that
\begin{equation}
    v_j=G_R\psi_j,
    \qquad
    \kappa_j=1+\lambda_j.
    \label{eq:mi_mode_mapping}
\end{equation}

Consequently, for $\Psi_r=[\psi_1,\ldots,\psi_r]$ and $V_r=G_R\Psi_r$, the SAPOD sensor-metric coefficients satisfy
\begin{equation}
    q_r^{G_R}
    :=
    \Psi_r^\top G_Ru
    =
    V_r^\top u.
    \label{eq:mi_optimal_sapod_coordinates}
\end{equation}

Thus, the sensor-metric projection coefficients of inverse-noise-weighted SAPOD maximize mutual information with the measurements among all rank-$r$ linear projections of the state.
\end{theorem}

\begin{proof}
See Appendix~\ref{app:linear_gaussian_equivalence_proof}.
\end{proof}

\begin{corollary}[Maximum mutual information of weighted SAPOD coordinates]
\label{cor:mi_sapod_maximum}
Under the assumptions of Theorem~\ref{th:linear_gaussian_equivalence},
the maximum mutual information attainable by a rank-$r$ linear projection
of the state is
\begin{equation}\label{eq:max_mi_sapod}
    \max_{\operatorname{rank}(V_r)=r} I(V_r^\top u;y)
    =
    \frac{1}{2}\sum_{j=1}^{r}\log(1+\lambda_j),
\end{equation}
where $\lambda_1\ge\cdots\ge\lambda_r>0$ are the leading positive
eigenvalues of the inverse-noise-weighted SAPOD generalized eigenproblem \eqref{eq:mi_sapod_correspondence}.
\end{corollary}

\begin{proof}
Under the linear-Gaussian assumptions, mutual information is given by
\[
    I(V_r^\top u;y)
    =
    \frac{1}{2}
    \log
    \frac{\det(V_r^\top\Sigma_uV_r)}
         {\det(V_r^\top\Sigma_{u|y}V_r)},
\]
which can be derived similarly as done in Lemma~\ref{sec:lin_gauss_proof_main} with \eqref{eq:det_obj}.
We can then apply the generalized determinant Rayleigh-Ritz result in
Lemma~\ref{lemma:gen_det_rr} with
$A=\Sigma_u$ and $B=\Sigma_{u|y}$, yielding
\begin{equation}\label{eq:det_ratio}
    \max_{\operatorname{rank}(V_r)=r}
    \frac{\det(V_r^\top\Sigma_uV_r)}
         {\det(V_r^\top\Sigma_{u|y}V_r)}
    =
    \prod_{j=1}^{r}\kappa_j,
\end{equation}
where $\kappa_j$ are the leading generalized eigenvalues of
\eqref{eq:mi_generalized_eigenproblem}. Since
$\kappa_j=1+\lambda_j$ by \eqref{eq:mi_mode_mapping} in Theorem~\ref{th:linear_gaussian_equivalence},
taking the logarithm yields \eqref{eq:max_mi_sapod}.
\end{proof}

\begin{remark}[Connection to likelihood-informed subspaces]
The inverse-noise-weighted SAPOD eigenproblem \eqref{eq:weighted_gevp} is closely related to likelihood-informed subspaces (LIS) used in Bayesian inverse problems \citep{cui2014,spantini2015}. In particular, in the linear-Gaussian setting, the LIS directions satisfy
\begin{equation}\label{eq:lis_gevp}
    G_R\phi_j=\lambda_j\Sigma_u^{-1}\phi_j,
\end{equation}
where $G_R=H^\top R^{-1}H$ represents the negative log-likelihood
Hessian and $\Sigma_u^{-1}$ is the prior precision matrix. Comparing $G_R$-weighted SAPOD in \eqref{eq:mi_sapod_correspondence} with the LIS formulation of \eqref{eq:lis_gevp} shows that, for each positive SAPOD eigenvalue, choosing the eigenvector
$\phi_j=\lambda_j^{-1}\Sigma_uG_R\psi_j$ recovers this LIS eigenproblem. This establishes the spectral correspondence between the two formulations.

The present SAPOD construction derives these directions from a coefficient-error bound for sparse linear reconstruction with explicit control of the retained sensor-representation map and minimization of the sensor-visible truncation residual as in \S\ref{subsec:error_analysis}, which differs from the motivation of \citet{cui2014}.
\end{remark}

\subsubsection{Interpretation: Information content and noise weighting}\label{subsec:sapod_gaussian_limit_interpretation}

Theorem~\ref{th:linear_gaussian_equivalence} and Corollary~\ref{cor:mi_sapod_maximum} provide a statistical interpretation of the SAPOD eigenvalues. The determinant ratio \eqref{eq:det_ratio} compares the prior uncertainty of the projected state with its posterior uncertainty after observing the measurements. In the linear-Gaussian setting, each retained SAPOD eigenvalue $\psi_j$ contributes $(1/2)\log(1+\lambda_j)$ to the maximum mutual information. Therefore, directions whose uncertainty is substantially reduced by the measurements are information-rich, whereas those with small eigenvalues contribute little additional information.

The inverse-noise weighting $W=R^{-1}$ connects the above interpretation to measurement reliability. In particular, applying unweighted SAPOD \eqref{eq:gevp} to the whitened sensing operator $H_W=R^{-1/2}H$ is equivalent to applying inverse-noise-weighted SAPOD in the original sensor coordinates \eqref{eq:mi_sapod_correspondence}, since $H_W^\top H_W= H^\top R^{-1}H=G_R$. For spatially uncorrelated noise with equal variance ($R=\sigma^2I$) the weighted and unweighted formulations yield the same modal subspaces.
For correlated or heteroscedastic noise, the weighting $W=R^{-1}$ accounts for unequal noise levels and correlations between sensor errors, so that noisy sensor channels, or noise-dominated combinations of channels, have less influence on the SAPOD metric. The resulting basis is thus biased toward state directions that are supported by more reliable sensor information.

In experimental applications, the noise covariance $R$ may not be known exactly. Consequently, the weighting matrix $W$ may be estimated based on empirical calibration data or through a sensor-noise model. Note that the exact mutual-information optimality result applies under the assumed linear-Gaussian model and covariance. However, when these quantities are imperfectly characterized, approximate weighting can provide a practical extension. Beyond the linear-Gaussian setting, the result motivates mutual information as a criterion for sensor-aware representation design, although the equivalence with weighted SAPOD need not hold.

\section{Methods}
\label{sec:methods}

This section describes the practical implementation details of SAPOD in \S\ref{subsec:practical_computation_sapod}, datasets in \S\ref{subsec:datasets_tasks}, reconstruction tasks in \S\ref{subsec:baselines_estimators}, sensor configurations in \S\ref{subsec:sensor_configurations}, and evaluation metrics in \S\ref{subsec:parameter_sweeps} that are used to assess SAPOD. Across all cases, the goal is to isolate the effect of representation design on sparse linear reconstruction. Unless otherwise stated, the same sensor measurements, train/test splits, target ranks, and linear estimators are used for POD and SAPOD comparisons.

\subsection{Practical Computation: Snapshot SAPOD}
\label{subsec:practical_computation_sapod}

The generalized eigenvalue problem \eqref{eq:gevp} is written in terms of \(M\times M\) operators such as \(G=H^\top H\) and \(\Sigma_u=\mathbb E[uu^\top]\). In practical flow applications, the state dimension \(M\) is typically too large to form these matrices explicitly. An efficient implementation can instead be obtained through a sensor-aware extension of the method of snapshots used in classical POD
\citep{sirovich1987}. This \textit{snapshot SAPOD} procedure avoids eigendecompositions in the full state space and computes a SAPOD basis within the span of the training snapshots.
Algorithm \ref{alg:snapshot_sapod_basis} outlines the construction of the SAPOD basis from full-state training snapshots and a prescribed sensing operator. Algorithm \ref{alg:snapshot_sapod_reconstruction} illustrates how the resulting basis is then used to reconstruct a new state from sparse measurements. A derivation of the snapshot formulation is provided in Appendix~\ref{app:practical_sapod}.


\small
\begin{algorithm}[h]
\caption{Snapshot SAPOD basis construction}\label{alg:snapshot_sapod_basis}

\begin{algorithmic}[1]
\Require Centered full-state snapshots
\(X=[u_1,\dots,u_N]\in\mathbb{R}^{M\times N}\), sensing operator
\(H\in\mathbb{R}^{N_s\times M}\), target rank \(r\)
\Ensure SAPOD basis \(\Psi_r\in\mathbb{R}^{M\times r}\)

\State Compute the sensor snapshots:
\[
    Y = HX \in \mathbb{R}^{N_s\times N}.
\]

\State Form the sensor-snapshot Gram matrix:
\[
    K = Y^\top Y \in \mathbb{R}^{N\times N}.
\]

\State Solve the eigenvalue problem
\[
    K a_j = \mu_j a_j,
    \qquad
    \mu_1\ge \mu_2\ge \cdots \ge 0.
\]

\State Retain the first \(r\le \operatorname{rank}(Y)\le \min(N_s,N)\)
eigenvectors associated with nonzero eigenvalues.

\For{\(j=1,\dots,r\)}
    \State Lift the snapshot eigenvector to the state space:
    \[
        \tilde\psi_j = Xa_j \in \mathbb{R}^{M}.
    \]
    \State Normalize in the sensor-induced metric:
    \[
        \psi_j
        =
        \frac{\tilde\psi_j}
        {\sqrt{\tilde\psi_j^\top H^\top H\tilde\psi_j}}
        =
        \frac{\tilde\psi_j}{\sqrt{\mu_j}},
        \qquad \text{for unit-norm } a_j .
    \]
\EndFor

\State Assemble the SAPOD basis:
\[
    \Psi_r = [\psi_1,\dots,\psi_r]\in\mathbb{R}^{M\times r}.
\]

\State Verify, up to numerical tolerance, that
\[
    (H\Psi_r)^\top(H\Psi_r) = I_r .
\]
\end{algorithmic}
\end{algorithm}
\normalsize
%


\small
\begin{algorithm}[h]
\caption{Sensor-based reconstruction using a SAPOD basis}\label{alg:snapshot_sapod_reconstruction}

\begin{algorithmic}[1]
\Require SAPOD basis \(\Psi_r\in\mathbb{R}^{M\times r}\), sensing operator
\(H\in\mathbb{R}^{N_s\times M}\), mean-centered sensor measurement
\(y_{\mathrm{new}}\in\mathbb{R}^{N_s}\)
\Ensure Reconstructed centered state \(\hat u_{\mathrm{new}}\in\mathbb{R}^M\)

\State Form the retained sensor--representation map:
\[
    C_r = H\Psi_r \in \mathbb{R}^{N_s\times r}.
\]

\State Estimate the latent coefficients using the pseudoinverse estimator:
\[
    \hat q_{\mathrm{new}}
    =
    C_r^\dagger y_{\mathrm{new}}.
\]

\State For the \(G\)-orthonormal SAPOD basis, use
\[
    C_r^\dagger = C_r^\top,
\]
so that
\[
    \hat q_{\mathrm{new}}
    =
    C_r^\top y_{\mathrm{new}}
    =
    \Psi_r^\top H^\top y_{\mathrm{new}}.
\]

\State Reconstruct the centered state:
\[
    \hat u_{\mathrm{new}}
    =
    \Psi_r\hat q_{\mathrm{new}}.
\]

\end{algorithmic}
\end{algorithm}
\normalsize

\begin{remark}[Centering the data]
    The reconstruction in Algorithm~\ref{alg:snapshot_sapod_reconstruction} is written for mean-centered data, consistent with the construction of the snapshot matrix $X$. For an uncentered (i.e., mean-subtracted) measurement $y_{\text{new}}^{\text{raw}}$, one should first subtract the sensor-space mean,
    \[
    y_{\text{new}} = y_{\text{new}}^{\text{raw}} - H\bar u,
    \]
    where $\bar u$ is the training-set mean used to center the snapshots. The algorithm then reconstructs the centered fluctuation $\hat u_{\text{new}}$. The corresponding full-state reconstruction is obtained by adding the mean back:
    \[
    \hat u_{\text{new}}^{\text{raw}} = \bar u + \hat u_{\text{new}},
    \]
    
    Thus, the same training mean must be used consistently when centering both the full-state snapshots and the sensor measurements.
\end{remark}

\subsection{Datasets and reconstruction tasks}
\label{subsec:datasets_tasks}

We evaluate SAPOD on three datasets of increasing dynamical and experimental complexity: a low-Reynolds-number pitching-airfoil simulation with coherent separated-flow dynamics, a spatiotemporally chaotic Kuramoto--Sivashinsky (KS) system, and experimental high-dimensional turbulent separated flow over a three-dimensional Gaussian bump that exhibits broadband turbulent fluctuations. In all cases, snapshots are mean-centered using the training-set mean before constructing POD and SAPOD bases. The reconstruction task is to recover the centered state from sparse, noisy sensor measurements.

\textbf{Pitching-airfoil DNS.}
The first validation case is an open-source two-dimensional direct numerical simulation (DNS) of a low-Reynolds-number pitching flat-plate airfoil \citep{towne2023database}. The dataset consists of incompressible Navier--Stokes simulations conducted using an immersed-boundary method at Reynolds number \(Re=U_{\infty}\,c\,/\,\nu= 100\) where $U_{\infty}$ is the freestream speed, $c$ is the chord length and $\nu$ is the kinematic viscosity. Sinusoidal pitching is simulated about the midchord at two base angles \(\alpha_0\in\{25^\circ,30^\circ\}\) with fixed pitching amplitude \(\alpha_P=5^\circ\) and various dimensionless pitching frequencies \(f_P\in\{0.05,0.1,0.2,0.25,0.3,0.35,0.4,0.5\}\) \citep{towne2023database,dawson2016lift}. Each pitching case contains time-resolved velocity and vorticity fields sampled at \(\Delta t=0.1c/U_\infty\). We use the \(\alpha_0=30^\circ\) family because it provides strongly coherent separated-wake dynamics. The nominal case uses a pitching frequency of \(f_P=0.25\), which is used for rank, sensor count, and noise sweeps.

\begin{figure}[h!]
    \centering
    \includegraphics[width=\textwidth]{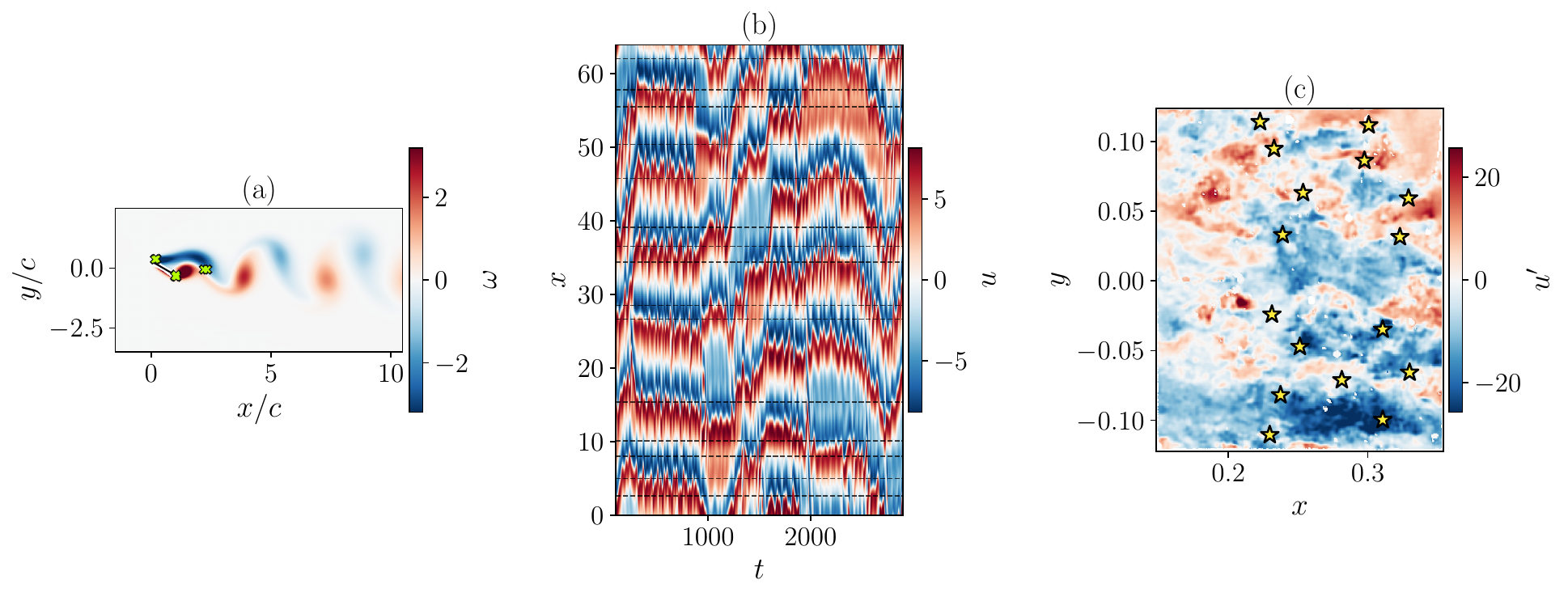}
\caption{
Overview of the three validation datasets and sparse reconstruction
tasks.
(a) Sample pitching-airfoil DNS vorticity snapshot $\omega$ with
QR-selected point sensors ($N_s=7$). Several sensor locations
are closely spaced and their markers overlap at the scale shown.
(b) KS training-set Hovm\"oller diagram of $u(x,t)$, with QR sensor
locations ($N_s=16$) indicated by dashed horizontal lines.
(c) Sample Gaussian-bump PIV streamwise velocity fluctuation
snapshot, $u'$, with QR-selected point sensors ($N_s=16$).
All panels show ground-truth training data; no reconstruction is
performed.
}

    \label{fig:datasets_tasks_overview}
\end{figure}

To avoid including numerically ambiguous cells near the moving immersed boundary, we exclude a narrow time-swept band around the airfoil surface from the analysis domain. This mask is applied consistently to the state vector, basis construction, sensor candidate set, reconstructions, and error metrics described later in this section. Consequently, POD, SAPOD, and all estimators described hereafter operate only on resolved flow degrees of freedom outside the body-transition region. The mask also prevents QR-pivoted sensor selection from clustering sensors unrealistically on the
leading or trailing edge while preserving access to the energetic near-wake structures. Figure~\ref{fig:datasets_tasks_overview}a shows a sample snapshot of the vorticity field, \(\omega\), along with the QR-selected point sensors ($N_s=7$), later described in Section~\ref{subsec:sensor_configurations}.

The body transition mask excludes 731 grid points, resulting in a dataset consisting of $M=178,370$ uniform grid points with spatial resolution $\Delta x= \Delta y = 0.02\,c$ where $c$ is the chord length, and $N=1001$ total snapshots in the dataset. In the results below, the reconstructed state is the mean-subtracted vorticity field, vectorized as \(u_k\in\mathbb R^M\), and the centered sensor measurements are collected as $y=Hu+\varepsilon$ according to \eqref{eq:measurement_model}, where $H\in\mathbb R^{N_s\times M}$ selects sparse sensor channels and $\varepsilon$ is additive sensor noise.  Unless otherwise stated, the nominal configuration uses \(N_s=7\) sensors and a target truncation rank of \(r=7\) for both POD and SAPOD, selected based on the cumulative POD energy content. The sensor measurements are corrupted by additive Gaussian noise with noise fraction \(\eta=0.02\), where the noise standard deviation \(\sigma_\varepsilon\) is defined relative to the root-mean-square training sensor signal amplitude:
\[
    \sigma_y
    =
    \frac{\|HX_{\mathrm{train}}\|_F}
    {\sqrt{N_sN_{\mathrm{train}}}},
    \qquad
    \sigma_\varepsilon = \eta \,\sigma_y ,
\]
with \(\eta\) denoting the prescribed sensor-noise fraction. 

\textbf{1D Kuramoto--Sivashinsky equation.}
The second validation case is the one-dimensional (1D) Kuramoto--Sivashinsky (KS) equation ~\citep{kuramoto1978diffusion,sivashinsky1977nonlinear},
\begin{equation}
    u_t + uu_x + u_{xx} + u_{xxxx}=0,
    \label{eq:ks}
\end{equation}
on a periodic domain \(x\in[0,L)\). This system provides a controlled spatiotemporally chaotic test case in which sensor count, rank, noise level, and sensor placement can be varied systematically. We use \(L=64\) and discretize the domain using \(M=512\) uniformly spaced grid points using a Fourier pseudospectral method, exploiting the periodic boundary conditions. 
Time integration is performed with the fourth-order Exponential Time Differencing Runge-Kutta (ETDRK4) scheme of \citet{cox2002exponential}, with the contour-integral stabilization of \citet{kassam2005fourth}. After discarding an initial transient of 100 time units, \(N=16{,}000\) snapshots are collected at intervals \(\Delta t=0.25\), giving a total simulated time of $N\Delta t=4000$ time units. The first \(70\%\) of the trajectory is used for training and the remaining \(30\%\) is held out for testing. Unless otherwise stated, the nominal configuration uses \(N_s=16\) sensors, rank \(r=16\), and additive Gaussian sensor noise with \(\eta=0.02\). The training-set Hovmöller diagram of the scalar state, \(u(x,t)\), is shown in Figure~\ref{fig:datasets_tasks_overview}b with QR-selected sensor locations ($N_s=16$) indicated by dashed lines.

\textbf{Gaussian-bump PIV.}
The third validation case is an experimental two-dimensional two-component planar PIV dataset of turbulent separated flow over the Boeing three-dimensional Gaussian bump collected in the University of Washington $3'\times 3$ Low-Speed Wind Tunnel. The field of view is a streamwise--spanwise (top--down) plane through the separated wake, acquired at 15 Hz, and positioned $0.53\,h$ above the surface of the splitter plate where $h=0.0766$ m is the bump height. The nominal Reynolds number is $Re=226,000$ with respect to $h$ and the freestream velocity. The present SAPOD validation uses the planar PIV field as the high-dimensional state with $M=81,810$ grid points and sparse point measurements within the PIV field of view as the sensors. The dataset contains \(N=4000\) snapshots in total, split into \(3200\) training snapshots and \(800\) held-out test snapshots.
Unless otherwise stated, the nominal target rank is \(r=16\), with a nominal sensor budget of \(N_s=16\) and additive Gaussian sensor noise with \(\eta=0.02\).
 Additional details on the experimental configuration, data collection and post-processing, and flow physics are given in \citet{manohar2026}.
This case tests whether SAPOD continues to help on noisy experimental data with broadband turbulent structure and spatially complex reconstruction errors.
For each dataset, the centered test measurements are modeled via \(y=Hu+\varepsilon\), identical to the above datasets, and $u_k\in\mathbb R^M$ is the vectorized state to be reconstructed and is defined as the temporal-mean-subtracted streamwise fluctuating velocity field \(u'\). A representative snapshot with QR-selected sensors ($N_s=16$) is provided in Figure~\ref{fig:datasets_tasks_overview}c.

\subsection{Representations and estimators}
\label{subsec:baselines_estimators}

We compare two reduced representations and two linear estimators, yielding a \(2\times2\) comparison that separates basis effects from estimator effects.
The first representation is the standard POD basis
\(\Phi_r\in\mathbb R^{M\times r}\), computed from the training snapshots and truncated to rank \(r\). The second is the SAPOD basis \(\Psi_r\in\mathbb R^{M\times r}\), computed from the same training data and the prescribed sensing operator \(H\) using the snapshot implementation in Algorithm~\ref{alg:snapshot_sapod_basis}. For either basis \(B_r\in\{\Phi_r,\Psi_r\}\), the retained sensor--representation matrix is \(C_r=HB_r\).

The first estimator is the direct pseudoinverse estimator $\hat q_r=C_r^\dagger y$ in \eqref{eq:pinv}. With \(B_r=\Phi_r\), this gives the standard Gappy POD baseline. With \(B_r=\Psi_r\), this gives the SAPOD reconstruction of Algorithm~\ref{alg:snapshot_sapod_reconstruction}. Comparing Gappy POD and SAPOD isolates the effect of the representation, since both use the same pseudoinverse estimator.

We also consider regularized linear estimators that incorporate prior statistical information about the modal coefficients and sensor noise, thereby reducing sensitivity to poorly conditioned or noise-contaminated measurements. In experimental fluid mechanics, linear stochastic estimation (LSE) is commonly used to infer large-scale flow quantities or POD coefficients from sparse measurements \citep{adrian1994,bonnet1994,tinney2006}. In the present finite-dimensional setting, the corresponding estimator is the linear-minimum-mean-square-error (LMMSE), or Wiener, estimator derived under the reduced observation model ($y=C_r q_r + \varepsilon$ -- see Appendix~\ref{app:lse_wiener_derivation}). For a generic basis, \(B_r\), we define the coefficient covariance to be \(\Sigma_q:=\mathbb E[q_r q_r^\top]\) and the sensor noise covariance to be \(\sigma_\varepsilon^2 I\). The LSE/Wiener coefficient estimate is
\begin{equation}
    \hat q_r
    =
    \Sigma_q C_r^\top
    \left(
        C_r\Sigma_q C_r^\top+\sigma_\varepsilon^2 I
    \right)^{-1}y,
    \qquad
    C_r=HB_r .
    \label{eq:lse_generic}
\end{equation}
A derivation of \eqref{eq:lse_generic} is provided in Appendix~\ref{app:lse_wiener_derivation}. This covariance-based estimator is mathematically identical to the LSE framework \citep{adrian1996}.
With \(B_r=\Phi_r\) and \(\Sigma_q=\Lambda_r\), where \(\Lambda_r\) contains the retained POD eigenvalues, \eqref{eq:lse_generic} gives the LSE-POD baseline.
Moreover, the LSE-POD estimator is equivalent to the maximum-a-posteriori (MAP) estimator of \cite{klishin2026} via the Woodbury identity.
Writing their prior and noise covariances
as $S^2$ and $\eta^2 I$ and their sensor-representation map as
$\Theta = C\Phi_r$, their MAP estimate
\begin{equation}
    \hat{a} = \left(S^{-2} + \frac{\Theta^\top \Theta}{\eta^2}\right)^{-1}
    \frac{\Theta^\top y}{\eta^2}
    \label{eq:klishin_map}
\end{equation}
is equivalent to \eqref{eq:lse_generic} by the Woodbury identity, with
$S^2 = \Sigma_q$ and $\eta^2 = \sigma_\varepsilon^2$;
their prior $S^2$ is, like $\Lambda_r$, the empirical POD coefficient covariance up
to a normalization convention (see also \cite{kakasenko2026bridging} for a related
hierarchical prior). Their $\Theta = C\Phi_r$ is always built from standard POD, so
their MAP estimator is mathematically our LSE-POD baseline. 

By contrast, with \(B_r=\Psi_r\), we obtain LSE-SAPOD. The SAPOD coefficient covariance is estimated using the same sensor-consistent coordinates used in the SAPOD
projection (see Appendix~\ref{app:sapod_coeffs} for details):
\begin{equation}\label{eq:sapod_coeff_cov_emp}
    \Sigma_q^\Psi
    =
    \frac{1}{N_{\mathrm{train}}-1}
    Q_\Psi Q_\Psi^\top,
    \qquad
    Q_\Psi
    =
    \Psi_r^\top G X_{\mathrm{train}}.    
\end{equation}

For an exact SAPOD basis in the population limit, these coefficients are uncorrelated in the sensor-induced metric, so \(\Sigma_q^\Psi\) is diagonal with entries given by the retained SAPOD eigenvalues (see \eqref{eq:sapod_coeff_cov_pop}). In finite data, we use the empirical covariance \eqref{eq:sapod_coeff_cov_emp}.
Thus, LSE-POD and LSE-SAPOD use the same covariance-regularized estimator structure and differ only in the basis used to define the latent coordinates.

The four methods compared in the results are therefore:
\[
\begin{array}{lll}
\text{Gappy POD} &:& \text{POD basis} \;+\; \text{pseudoinverse estimator \eqref{eq:pinv}},\\
\text{SAPOD} &:& \text{SAPOD basis} \;+\; \text{pseudoinverse estimator \eqref{eq:pinv}},\\
\text{LSE-POD} &:& \text{POD basis} \;+\; \text{LSE/Wiener estimator \eqref{eq:lse_generic} with $B_r=\Phi_r$},\\
\text{LSE-SAPOD} &:& \text{SAPOD basis} \;+\; \text{LSE/Wiener estimator \eqref{eq:lse_generic} with $B_r=\Psi_r$}.
\end{array}
\]
The first pair (Gappy POD / SAPOD) tests whether changing the basis improves reconstruction under a given estimator. The second pair (LSE-POD / LSE-SAPOD) tests whether the SAPOD basis remains beneficial when the estimator is covariance-regularized.

\subsection{Sensor configurations}
\label{subsec:sensor_configurations}

We consider random and QR-pivoted sensor placements. For all comparisons within a given experiment, the same sensor locations are used for all four reconstruction methods so that differences reflect the representation and estimator rather than changes in the sensing geometry.

Random sensor sets are sampled uniformly without replacement from the valid spatial degrees of freedom $M$. The number of independent sensor configurations varies by experiment and is reported in the corresponding figure captions. Where shown, random-sensor curves represent the ensemble mean, with variability indicated by one population standard deviation.

As a deterministic structured baseline, we use QR pivoted sensor placement. Let \(\Phi_{r_{\mathrm{ref}}}\in\mathbb R^{M\times r_{\mathrm{ref}}}\) be a reference POD basis used only for sensor placement. We apply column-pivoted QR to the transposed reference basis,
\begin{equation}
    \Phi_{r_{\mathrm{ref}}}^\top \Pi = QR,
    \label{eq:qr_sensor_placement}
\end{equation}
where \(\Pi\) is a permutation matrix. The first \(N_s\) pivot columns identify the selected sensor locations. This DEIM-style procedure greedily selects locations that reduce linear dependence in the sampled reference basis and is a strong deterministic baseline for sparse reconstruction \citep{drmac2016,manohar2018}. Unless otherwise stated, we set \(r_{\mathrm{ref}}\ge N_s\) so that the QR procedure has enough reference modes to select \(N_s\) sensors. The QR-selected sensors are then held fixed across Gappy POD, SAPOD, LSE-POD, and LSE-SAPOD.

The use of a POD reference basis for QR placement provides a common structured sensor configuration for evaluating both representations. Since the selected locations depend on this reference basis, the QR results should be interpreted as comparisons under POD-based sensor placement, as opposed to independently optimized sensor configurations for each method.

\subsection{Parameter sweeps and diagnostic tests}
\label{subsec:parameter_sweeps}

The validation experiments vary the retained rank \(r\), the number of sensors \(N_s\), and the noise fraction \(\eta\). The primary rank comparisons are performed in regimes where the retained sensor--representation matrix
\(C_r=HB_r\) can have full column rank, namely \(r\le N_s\). These rank-matched comparisons are the most direct tests of the reconstruction theory, because the pseudoinverse estimator is not underdetermined.

We also include a requested-rank diagnostic to expose a common failure mode of sensor-unaware reconstructions. In this diagnostic, \(N_s\) is fixed while the requested truncation rank \(r_{\mathrm{req}}\) is increased. For POD-based pseudoinverse reconstruction, increasing \(r_{\mathrm{req}}\) increases the number of modal coefficients inferred from the same sensor measurements. As \(r_{\mathrm{req}}\) approaches or exceeds \(N_s\), the retained sensor--representation matrix $C_r$ can become poorly conditioned, leading to large reconstruction errors. Related peaks in reconstruction error near this region ($r\approx N_s$) have been reported in sparse sensing and discussed in connection with the double-descent phenomenon \citep{klishin2026, klishin2026doubleDescent}.

SAPOD behaves differently by construction because the snapshot formulation retains only sensor-visible modes associated with numerically significant eigenvalues of the sensor-snapshot Gram matrix
\(
    K=(HX_{\mathrm{train}})^\top(HX_{\mathrm{train}})
\)
(Algorithm~\ref{alg:snapshot_sapod_basis}). In the implementation, an eigenvalue \(\mu_j\) of \(K\) is retained when
\(
    \mu_j > \epsilon_{\mathrm{eig}}\,\mu_{\max}
\)
for 
\(
    \epsilon_{\mathrm{eig}}=10^{-10},
\)
where \(\mu_{\max}\) is the largest eigenvalue of \(K\). Equivalently, this corresponds to retaining singular values of \(HX_{\mathrm{train}}\) exceeding \(\sqrt{\epsilon_{\mathrm{eig}}}=10^{-5}\) times its largest singular value. Consequently, the effective SAPOD rank satisfies
\(
    r_{\mathrm{eff}}^{\mathrm{SAPOD}}
    \le
    \min\left(
        r_{\mathrm{req}},
        N_s,
        N_{\mathrm{train}}
    \right).
\)

For \(r_{\mathrm{req}}>N_s\), the comparison is thus not rank matched: POD-based reconstruction attempts to estimate more modal coefficients than there are sensor channels, whereas SAPOD is limited to the number of independent sensor-visible directions determined by the numerical rank. We therefore treat this region as an underdetermined stress test of the reconstruction methods.

\subsection{Evaluation metrics}
\label{subsec:metrics}

The primary metric is the relative full-state reconstruction error on held-out test data,
\begin{equation}
    E_{\mathrm{rel}}
    =
    \frac{
        \|X_{\mathrm{test}}-\hat X_{\mathrm{test}}\|_F
    }{
        \|X_{\mathrm{test}}\|_F
    } .
    \label{eq:Erel}
\end{equation}
All quantitative reconstruction errors reported in the main text use this
normalization.

We also report the condition number of $C_r$ \eqref{eq:C_r_condition_number},
\(
    \kappa(C_r)
    =
    \sigma_{\max}(C_r) / \sigma_{\min}(C_r),
\)
when \(C_r\) has full column rank. This quantity measures the sensitivity of the latent coefficient estimate to perturbations in the sensor measurements. When \(C_r\) is rank deficient, we instead report the effective rank and interpret pseudoinverse results as underdetermined minimum-norm reconstructions.

For the two-dimensional airfoil and Gaussian-bump datasets, we additionally use spatial error maps to identify where reconstruction errors persist. The
test-averaged absolute error at spatial location \(m\) is
\begin{equation}\label{eq:mae}
    \mathrm{MAE}_m
    =
    \frac{1}{N_{\mathrm{test}}}
    \sum_{k=1}^{N_{\mathrm{test}}}
    \left|
        u_k(m)-\hat u_k(m)
    \right|,    
\end{equation}
where $N_{\mathrm{test}}$ is the number of snapshots in the test dataset.

\section{Results}\label{sec:results}

\subsection{Pitching-airfoil DNS: low-rank separated-flow reconstruction}
\label{subsec:results_airfoil}

We first evaluate SAPOD on the pitching-airfoil DNS dataset, which
provides a controlled benchmark with coherent vortical wake dynamics
and a rapidly decaying modal spectrum. The nominal operating condition
is the $\alpha_0=30^\circ$, $f_P=0.25$ pitching case, for which the
mean-subtracted vorticity field is reconstructed from sparse point
measurements. The state is restricted to the valid-flow mask described
in \S\ref{subsec:datasets_tasks}, excluding the time-swept
immersed boundary and a narrow standoff region around the moving
airfoil. Unless otherwise stated, the following results are for sensors placed using the
QR-pivoted strategy described in \S\ref{subsec:sensor_configurations}.

\begin{figure}[h!]
    \centering
    \includegraphics[width=\textwidth]{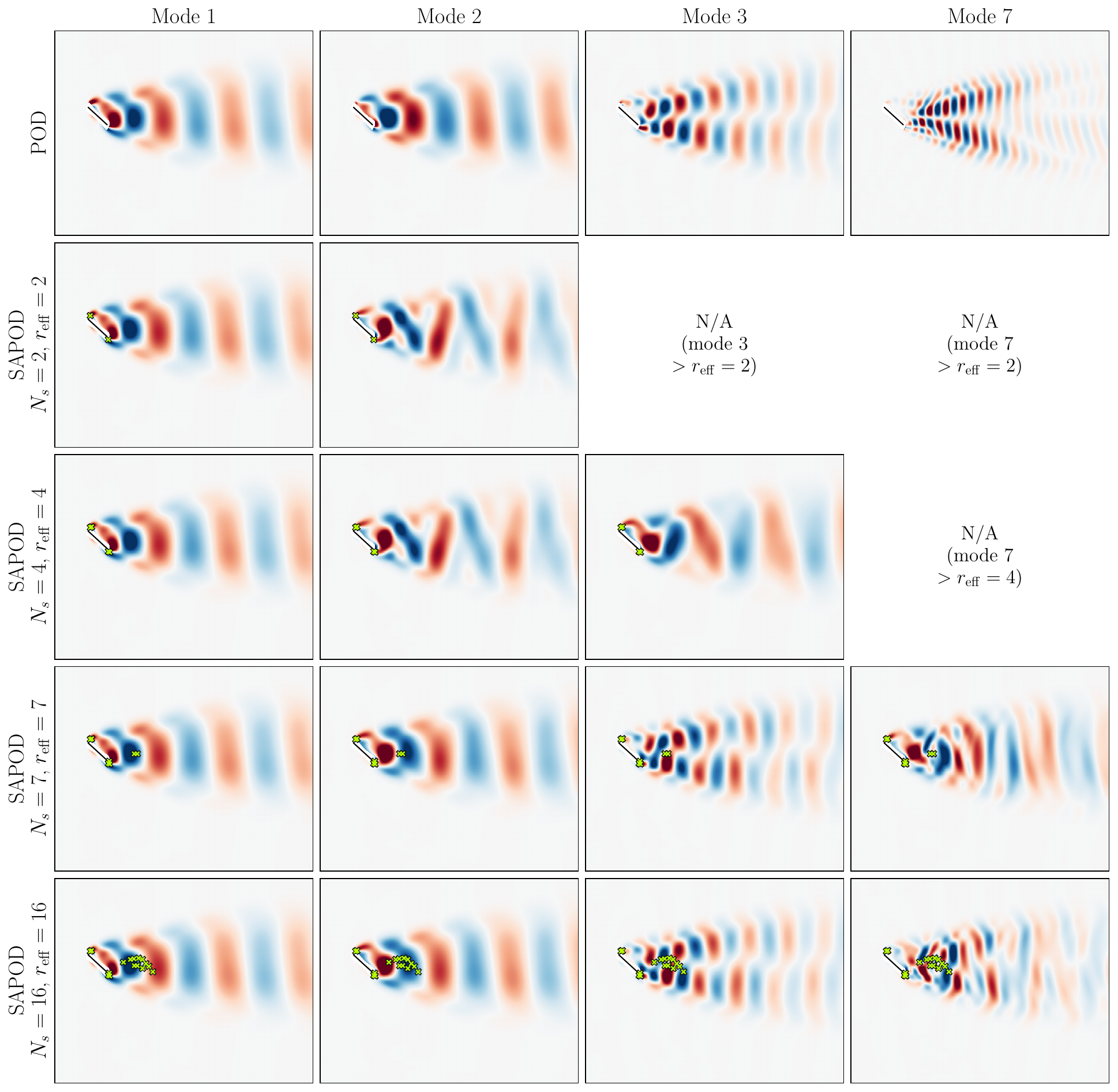}
    \caption{
    Airfoil DNS basis comparison with QR-selected sensors. The top row shows
    selected POD modes, which are independent of sensor placement. The remaining
    rows show SAPOD modes for \(N_s=\{2,4,7,16\}\), with sensor locations
    overlaid. Columns correspond to modes \(1,2,3,\) and \(7\). Entries marked
    N/A indicate that the requested mode index exceeds the effective SAPOD rank,
    which is bounded by the number of independent sensor-visible directions.
    }
    \label{fig:airfoil_modes_qr}
\end{figure}

Figure~\ref{fig:airfoil_modes_qr} compares POD and SAPOD modes for several sensor counts. The POD modes are independent of the sensing operator and capture the dominant coherent wake structures. The SAPOD modes, by contrast, appear to depend on the prescribed sensor configuration, with more pronounced difference in higher order modes (compare SAPOD Modes 2, 3 and 7 with that of Mode 1). At small $N_s$, the effective SAPOD rank limits the number of retained modes, while increasing the sensor count permits a richer representation of the wake dynamics, as seen by the ``N/A" panels for the $N_s=\{2,\,4\}$ cases (rows 2 and 3). The resulting modes reflect the variance visible through the measurements as opposed to the full-state energy used to rank POD modes. The sensitivity of SAPOD modes to sensor placement is further illustrated by the random-sensor comparison in Appendix~\ref{app:airfoil} (Figure~\ref{fig:airfoil_modes_random}), where poorly placed sensors can substantially reduce the effective SAPOD rank.

\begin{figure}[h!]
    \centering
    \includegraphics[width=\textwidth]{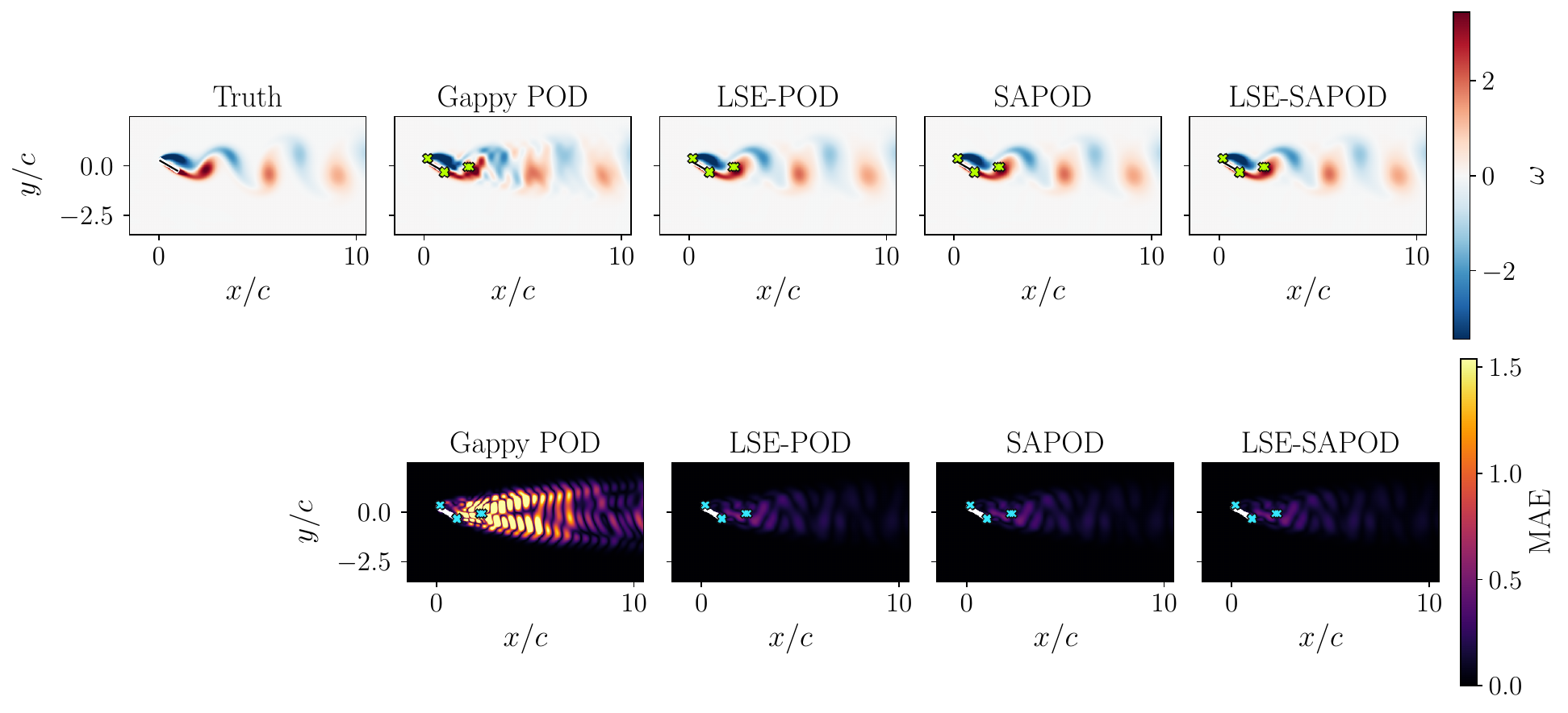}
    \caption{
    Airfoil DNS spatial reconstruction for a representative test snapshot using
    QR sensors in a matched-budget configuration, \(N_s=r=7\). Top row:
    instantaneous vorticity field for the truth and four reconstruction methods.
    Bottom row: test-averaged mean absolute error (MAE) maps for the four
    methods.
    In this low-rank matched-budget setting, visual differences between
    reconstructions are subtle, so the quantitative trends in
    Figure~\ref{fig:airfoil_quantitative_summary} carry the main performance
    comparison.
    }
    \label{fig:airfoil_spatial_recon}
\end{figure}

Figure~\ref{fig:airfoil_spatial_recon} compares the reconstructed
vorticity fields and test-averaged absolute-error distributions for
the matched configuration $N_s=r=7$. Gappy POD introduces pronounced
oscillatory artifacts in the wake that are absent from the reference
field (column 2). These artifacts are largely suppressed by LSE-POD, whose
reconstruction closely resembles those obtained with SAPOD and
LSE-SAPOD. The error maps show the largest discrepancies in the
near wake and in localized regions in the far wake. The relatively small differences among LSE-POD, SAPOD,
and LSE-SAPOD indicate that, for this coherent low-rank flow,
either covariance regularization or a sensor-aware representation
can substantially mitigate the instability of direct POD coefficient
recovery.

\begin{figure}[h]
    \centering
    \includegraphics[width=\textwidth]{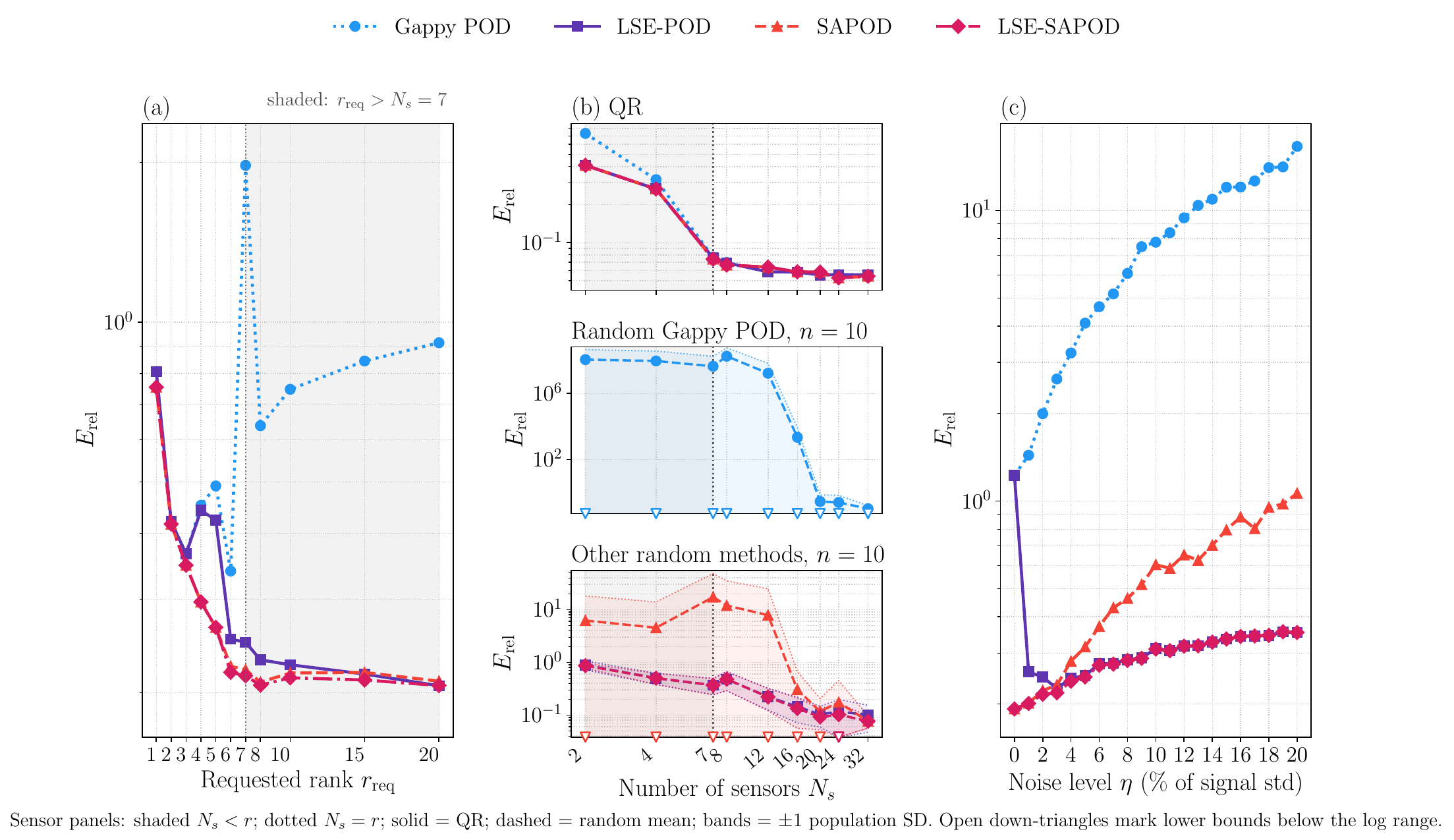}
    \caption{
    Airfoil DNS quantitative reconstruction summary. All panels report the normalized full-state reconstruction error \(E_{\mathrm{rel}}\). (a) Reconstruction error versus requested-rank at fixed \(N_s=7\), with the underdetermined region \(r_{\mathrm{req}}>N_s\) indicated. SAPOD is rank-capped by the number of independent sensor-visible directions, whereas POD-based pseudoinverse reconstruction attempts to estimate all requested coefficients. (b) Sensor-count sweep at fixed $r=7$. The stacked axes show QR-selected sensors (top), random-sensor Gappy POD (middle), and the remaining random-sensor methods (bottom). Random-sensor curves report the ensemble mean with bands indicating $\pm1$ population standard deviation over 10 sensor realizations. Open downward triangles indicate lower mean-minus-standard-deviation endpoints that fall below the plotted logarithmic range. (c) Noise sweep at the nominal matched setting \(N_s=r=7\).
    }
    \label{fig:airfoil_quantitative_summary}
\end{figure}

The parameter sweeps in Figure~\ref{fig:airfoil_quantitative_summary}
clarify when these improvements are most significant.
In the requested-rank diagnostic at fixed $N_s=7$
(Figure~\ref{fig:airfoil_quantitative_summary}a), Gappy POD
exhibits a sharp increase in reconstruction error as
$r_{\mathrm{req}}$ approaches the sensor count. Both SAPOD
and LSE-POD substantially reduce this error, with the SAPOD-based
methods giving the lowest errors near peak-error region $r_{\mathrm{req}}\approx N_s$.
For $r_{\mathrm{req}}>N_s$, SAPOD remains limited by its effective
sensor-visible rank, so this region constitutes an underdetermined
stress test rather than a rank-matched comparison.

The sensor-count sweep (Figure~\ref{fig:airfoil_quantitative_summary}b) reveals a strong dependence on sensor placement. With QR-selected sensors, the errors of all four methods decrease and become comparable as $N_s$ increases, indicating that a well-conditioned sensing configuration reduces the advantage of changing the representation. In contrast, random sensor placements expose much larger differences: Gappy POD exhibits extreme error amplification and large ensemble variability, whereas SAPOD appears to substantially limit these failures. Nevertheless, SAPOD without regularization can also be sensitive to unfavorable random configurations. The LSE-based methods are considerably more stable, and the difference between LSE-POD and LSE-SAPOD is generally smaller than that between Gappy POD and SAPOD.

The noise sweep (Figure~\ref{fig:airfoil_quantitative_summary}c)
shows a rapid increase in Gappy POD error with increasing noise
fraction. SAPOD is less sensitive, although its unregularized
reconstruction error also increases. In contrast, LSE-POD and
LSE-SAPOD remain close over the investigated noise levels,
illustrating the additional stabilizing effect of covariance
regularization.

Additional subspace diagnostics are provided in
Appendix~\ref{app:airfoil}
(Figure~\ref{fig:airfoil_subspace_diagnostics}), where we compare cumulative Euclidean subspace energy, normalized modal spectra, and projection-only errors in order to illustrate the full-state approximation cost of a sensor-aware representation from errors introduced by sparse coefficient estimation.

\subsection{Kuramoto--Sivashinsky equation: controlled 1D chaotic system}
\label{subsec:results_ks}

We next consider the Kuramoto--Sivashinsky (KS) system, a
spatiotemporally chaotic benchmark with broader modal content
than the pitching-airfoil case. The reconstructed state is the
mean-subtracted scalar field $u(x,t)$, with a nominal configuration
of $N_s=r=16$ QR-selected sensors.

\begin{figure}[h!]
    \centering
    \includegraphics[width=\textwidth]{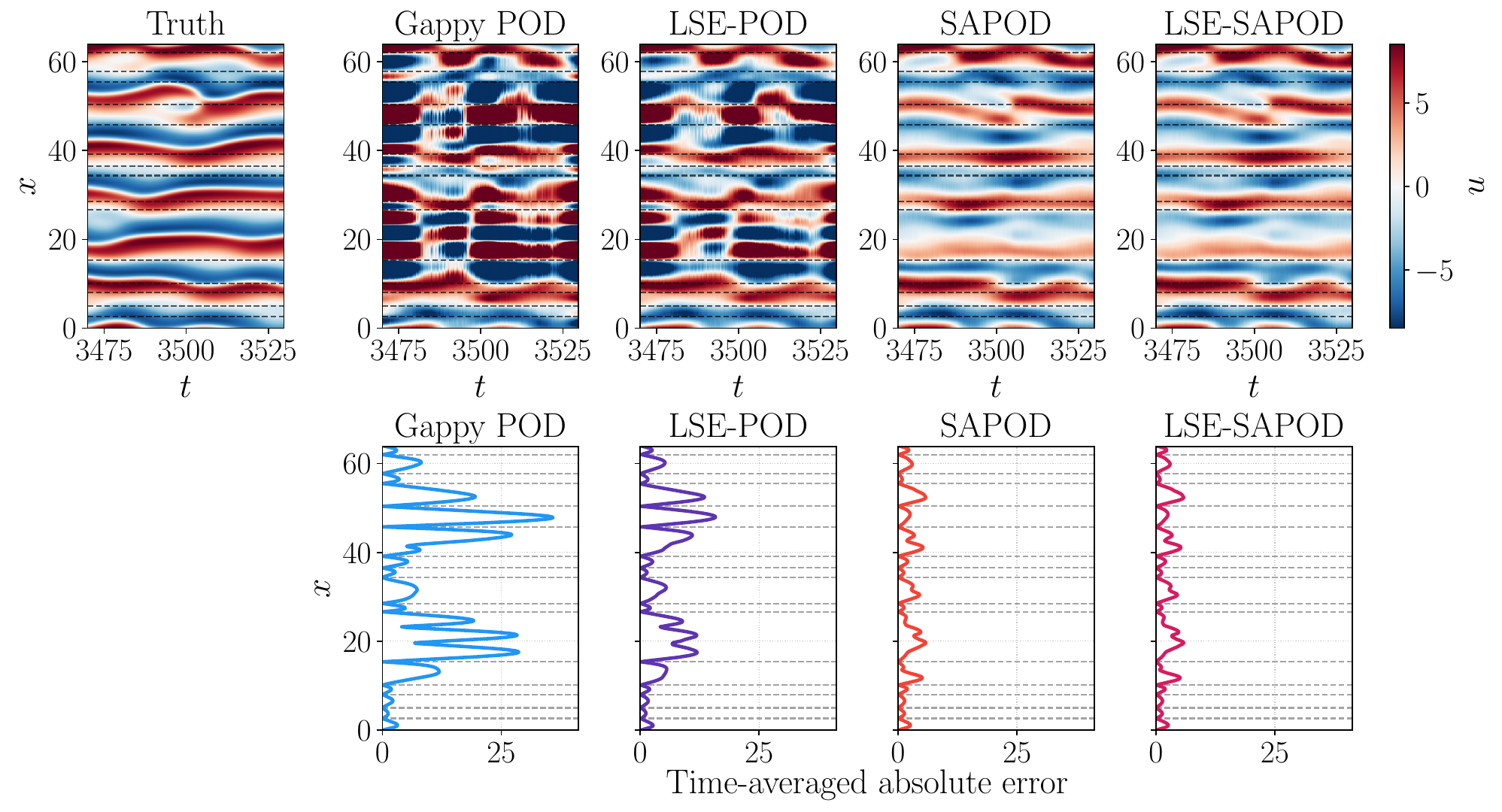}
    \caption{
    KS reconstruction over a representative held-out test window using QR
    sensors with \(N_s=r=16\). Top row: true scalar field \(u(x,t)\) and
    reconstructions from Gappy POD, LSE-POD, SAPOD, and LSE-SAPOD. Dashed
    horizontal lines indicate sensor locations. Bottom row: time-averaged
    absolute error profiles over the displayed window for the four methods.
    }
    \label{fig:ks_reconstruction}
\end{figure}

Figure~\ref{fig:ks_reconstruction} compares the reconstructed
spatiotemporal fields over a held-out test window. Gappy POD
and LSE-POD reproduce portions of the dominant structures but
introduce substantial localized distortions and spurious bands.
Both SAPOD-based reconstructions appear to more closely reproduce the
spatiotemporal organization of the reference field. Moreover, the
time-averaged absolute-error profiles show substantially larger
and more spatially variable errors for the POD-based methods,
whereas SAPOD and LSE-SAPOD maintain lower errors over most
of the domain.

\begin{figure}[h!]
    \centering
    \includegraphics[width=\textwidth]{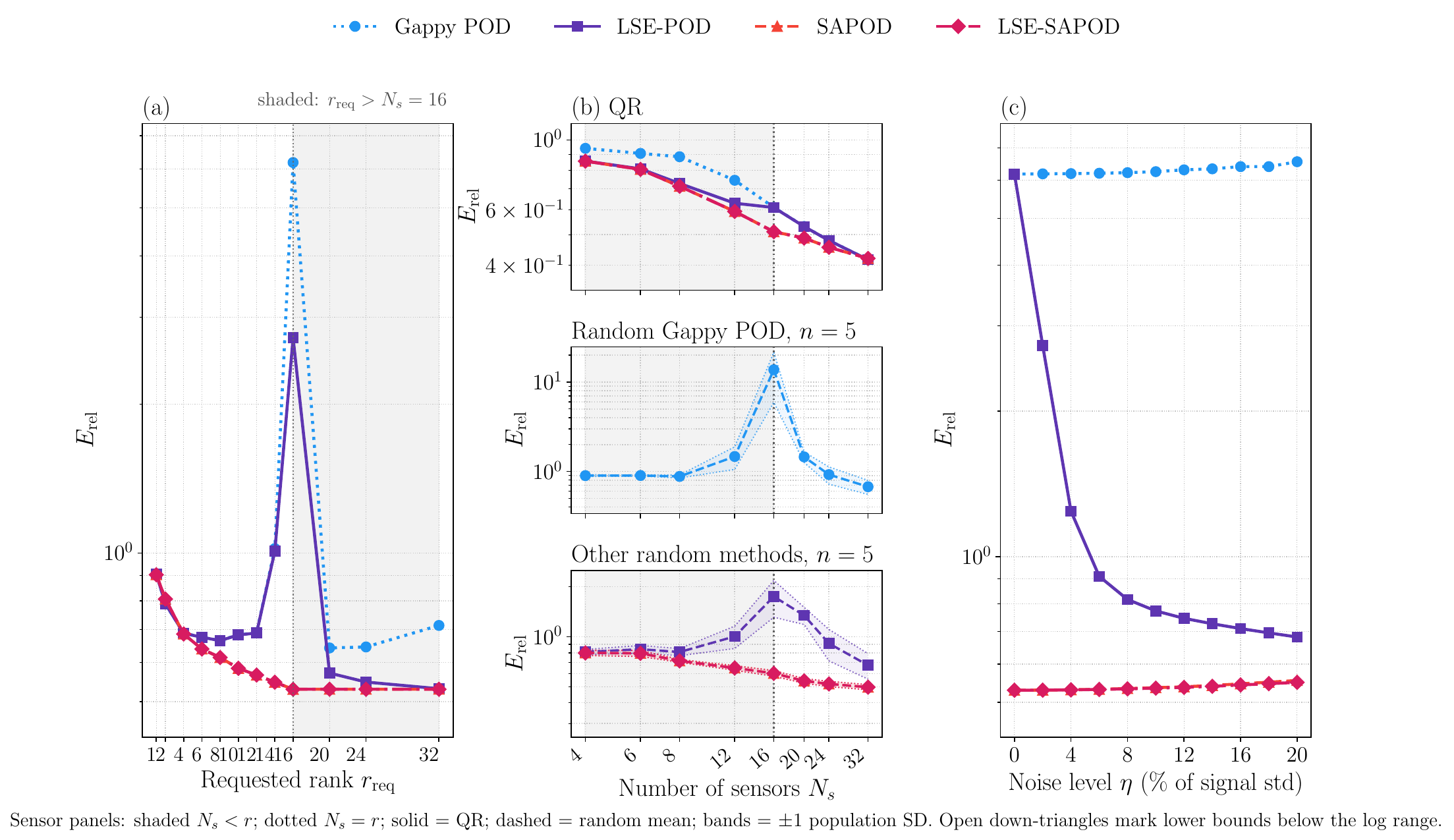}
    \caption{
    KS quantitative reconstruction summary. (a) Requested-rank sweep at fixed
    \(N_s=16\), with the underdetermined region \(r_{\mathrm{req}}>N_s\)
    indicated. (b) Sensor-count sweep at fixed $r=16$. The stacked axes
separate QR-selected sensors (top), random-sensor Gappy POD
(middle), and the remaining random-sensor methods (bottom).
Random-sensor curves show the ensemble mean and $\pm1$
population standard deviation over five realizations. (c) Noise sweep at \(N_s=r=16\). All
    panels report the normalized full-state reconstruction error
    \(E_{\mathrm{rel}}\).
    }
    \label{fig:ks_quantitative_summary}
\end{figure}

The quantitative results in Figure~\ref{fig:ks_quantitative_summary}
show that the benefit of SAPOD persists across the parameter sweeps.
In the requested-rank diagnostic
(Figure~\ref{fig:ks_quantitative_summary}a), both Gappy POD
and LSE-POD exhibit pronounced error peaks near
$r_{\mathrm{req}}=N_s=16$. The SAPOD-based methods avoid these
peaks and maintain lower reconstruction errors, which demonstrates
that covariance regularization alone does not eliminate the
sensitivity of the prescribed POD representation in this case.

The sensor-count sweep
(Figure~\ref{fig:ks_quantitative_summary}b) shows similar
behavior. We see that QR-selected sensors reduce reconstruction error as
the number of measurements increases, while random Gappy POD
exhibits a pronounced error peak near $N_s=r=16$.
Random-sensor LSE-POD also shows increased error near this
threshold, although the amplification is less severe.
SAPOD and LSE-SAPOD exhibit substantially smaller variations,
with the differences between methods narrowing as the sensor
count increases.

In the noise sweep (Figure~\ref{fig:ks_quantitative_summary}c),
Gappy POD retains a large reconstruction error, whereas
both SAPOD-based methods remain comparatively insensitive
to increasing noise. It is interesting to note that the LSE-POD error decreases as the prescribed noise fraction increases, consistent with stronger regularization through the noise-dependent Wiener gain \eqref{eq:lse_generic}. In particular, increasing the assumed noise covariance reduces the Wiener gain in poorly constrained measurement directions, thereby limiting the amplification of measurement perturbations and sensor-visible unresolved dynamics, \(C_\perp q_\perp\). The latter contribution is absent from the reduced observation model used to construct the Wiener estimator (Appendix~\ref{app:lse_wiener_derivation}). Therefore, the observed decrease in reconstruction error potentially suggests that this attenuation outweighs the additional measurement noise and regularization bias over the investigated range.

Additional mode comparisons and projection-only diagnostics
are provided in Appendix~\ref{app:ks}.

\subsection{Gaussian-bump PIV: experimental turbulent separated flow}
\label{subsec:results_bump}

Finally, we evaluate SAPOD using experimental planar PIV
measurements of turbulent separated flow over the three-dimensional
Gaussian bump. Unlike the preceding simulations, this dataset
contains broadband turbulent fluctuations measured over a
two-dimensional field of view of an inherently three-dimensional
flow \citep{manohar2026}. The reconstruction target is the
mean-subtracted streamwise velocity fluctuation, $u'$, with
$N_s=r=16$ QR-selected sensors in the nominal configuration.

\begin{figure}[t]
    \centering
    \includegraphics[width=\textwidth]{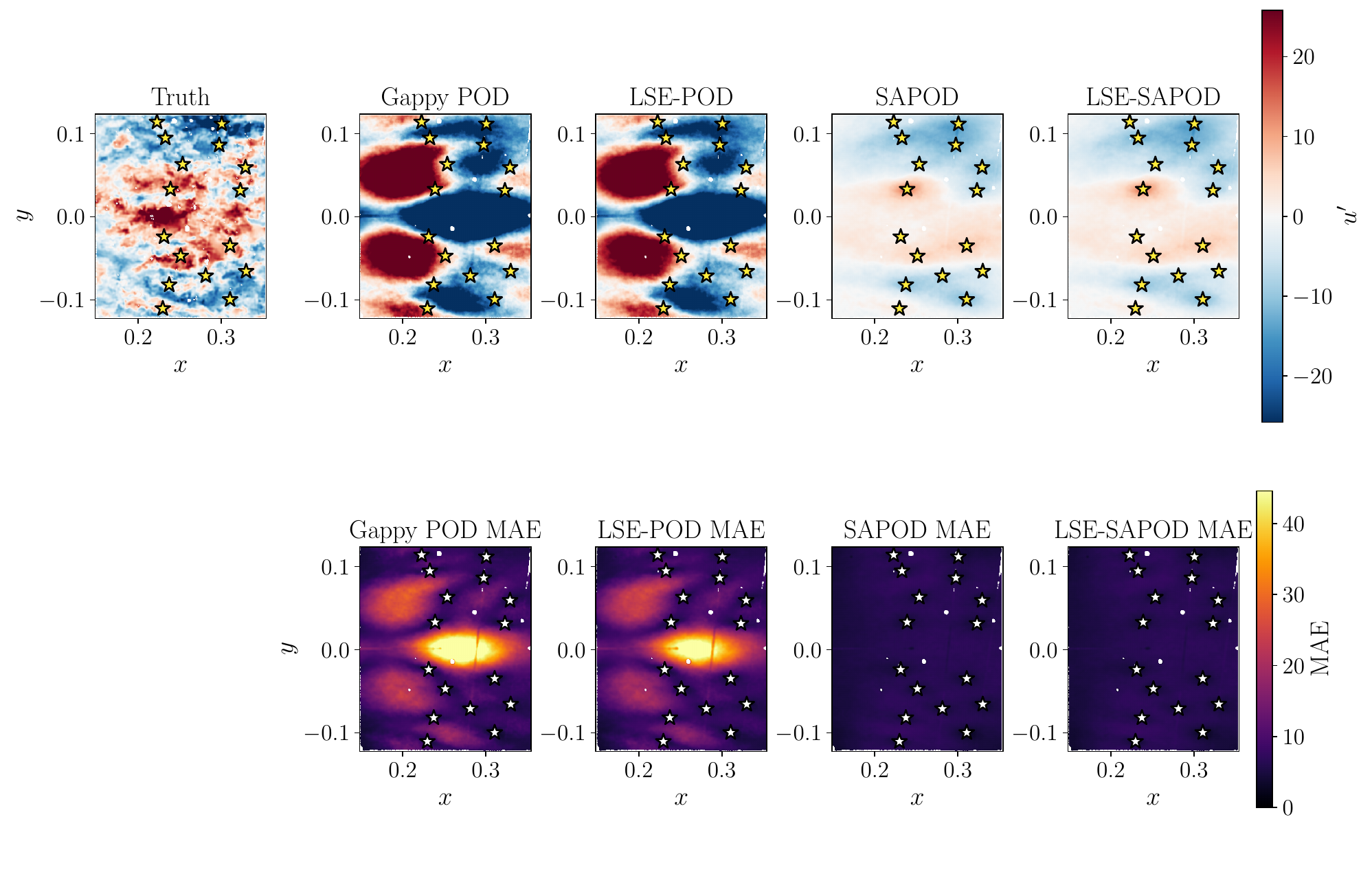}
    \caption{
    Bump PIV spatial reconstruction using QR sensors with \(N_s=r=16\). Top row:
    true streamwise velocity fluctuation \(u'\) and reconstructions from Gappy
    POD, LSE-POD, SAPOD, and LSE-SAPOD. All reconstruction panels share a robust
    symmetric color scale based on the truth snapshot. Bottom row:
    test-averaged MAE maps for the four reconstruction methods, shown with a
    common absolute-error scale. Sensor locations are overlaid in each panel.
    }
    \label{fig:bump_reconstruction}
\end{figure}

Figure~\ref{fig:bump_reconstruction} shows a representative
held-out PIV snapshot and its reconstructions. Both Gappy POD
and LSE-POD introduce large-amplitude coherent artifacts that
are absent from the measured field. These artifacts are present over large portions of the field of view and dominate the
corresponding test-averaged error maps. In contrast, SAPOD
and LSE-SAPOD appear to substantially suppress these artifacts and
recover a smoother large-scale fluctuation field. Their errors
are smaller and more spatially distributed, although fine-scale
fluctuations in the measured reference field remain unresolved.

\begin{figure}[t]
    \centering
    \includegraphics[width=\textwidth]{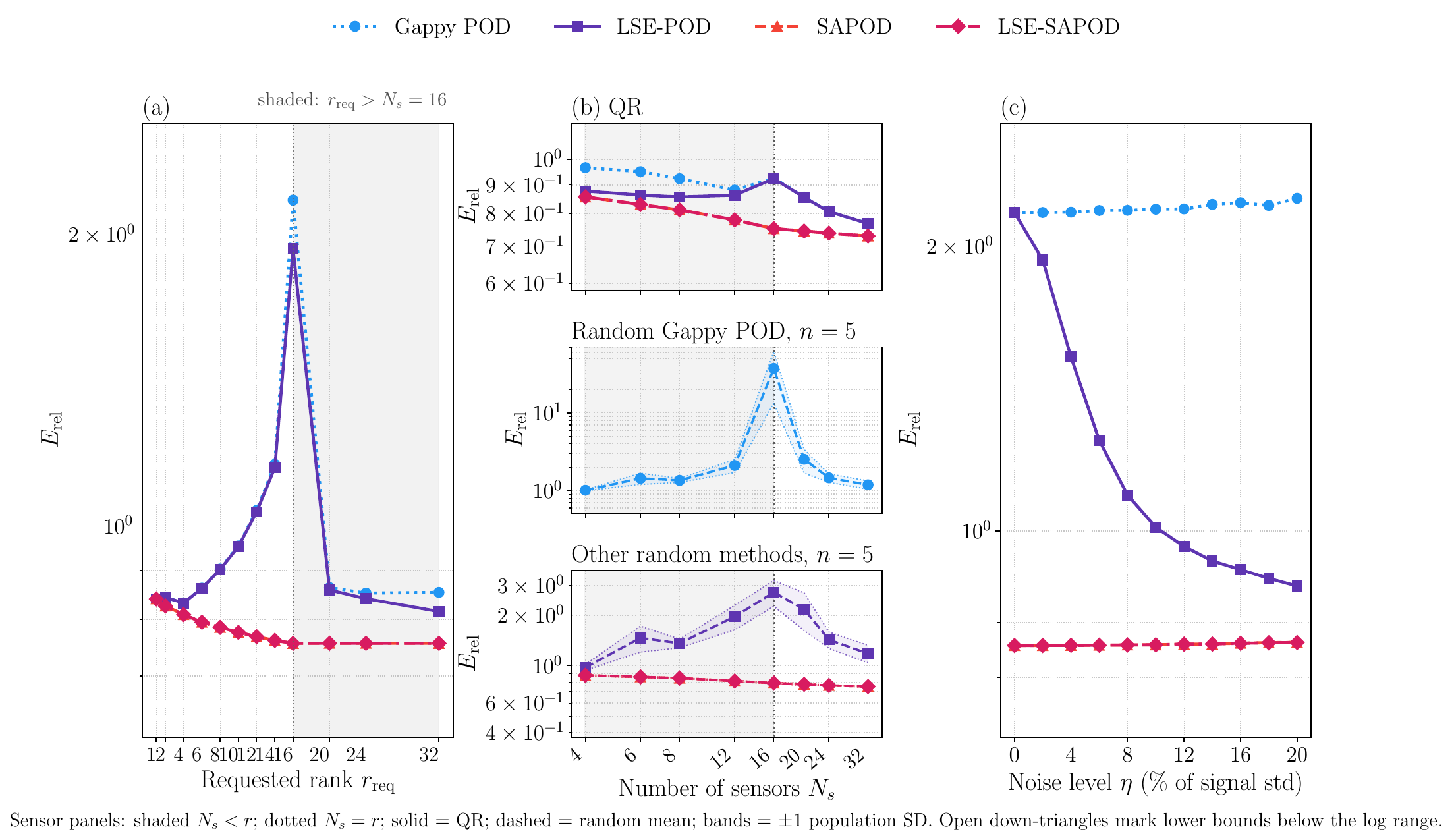}
    \caption{
    Bump PIV quantitative reconstruction summary. (a) Requested-rank sweep at
    fixed \(N_s=16\), with the underdetermined region
    \(r_{\mathrm{req}}>N_s\) indicated in shaded region. (b) Sensor-count sweep at fixed $r=16$, with QR-selected
sensors shown in the top axis and random-sensor results in
the two lower axes. Random-sensor curves report the ensemble
mean and $\pm1$ population standard deviation over five
realizations. 
    (c) Noise sweep at \(N_s=r=16\). All panels report the normalized
    reconstruction error \(E_{\mathrm{rel}}\) for the streamwise velocity
    fluctuation field.    }
    \label{fig:bump_quantitative_summary}
\end{figure}

The parameter sweeps in
Figure~\ref{fig:bump_quantitative_summary}
confirm that the improvement extends beyond the representative
snapshot. As in the KS case, both Gappy POD and LSE-POD
exhibit increased errors near the $r_{\mathrm{req}}\approx N_s$ region (Figure~\ref{fig:bump_quantitative_summary}a),
whereas the SAPOD-based methods remain comparatively stable.
The sensor-count sweep
(Figure~\ref{fig:bump_quantitative_summary}b) further shows
that random sensor configurations can produce substantial error
amplification for Gappy POD, with smaller but still noticeable
increases for LSE-POD. SAPOD and LSE-SAPOD maintain lower
errors across these configurations, while the differences
between methods are reduced with QR-selected sensors.

The noise sweep (Figure~\ref{fig:bump_quantitative_summary}c)
shows that SAPOD and LSE-SAPOD maintain nearly constant
reconstruction errors over the investigated noise range. In particular,
Gappy POD remains substantially less accurate, while LSE-POD
improves as the prescribed noise level increases, consistent
with stronger covariance regularization. The persistence of
large Gappy POD errors even at low noise levels potentially suggests
that sensor noise alone does not explain the reconstruction
artifacts observed in Figure~\ref{fig:bump_reconstruction}.

The remaining reconstruction errors highlight the limits of the linear framework in recovering fine-scale turbulent fluctuations. Additional diagnostics in Appendix~\ref{app:bump} examine how the SAPOD modes vary with sensor count and quantify the associated tradeoff between sensor-aware reconstruction and Euclidean full-state projection accuracy.


\section{Discussion}\label{sec:discussion}

This section discusses the conditions under which sensor-aware
representation design improves sparse reconstruction (\S\ref{subsec:discussion_when_help}), its relationship
to estimator design (\S\ref{subsec:discussion_estimators}) and sensor placement (\S\ref{subsec:discussion_sensor_placement}), and the limitations and potential extensions of the present linear framework (\S\ref{subsec:discussion_limitations}).

\subsection{When does SAPOD improve sparse reconstruction?}
\label{subsec:discussion_when_help}

The results indicate that SAPOD provides the greatest benefit when
the retained POD modes are poorly represented by the prescribed
sensors. This occurs when the sensor signatures of energetic modes
are weak or nearly linearly dependent, making their coefficients
sensitive to measurement perturbations. The improvement is most
pronounced for poorly conditioned sensor configurations, particularly
near $N_s\approx r$. With well-placed QR sensors and a low-rank
representation, as in the airfoil case, POD-based reconstruction
can achieve comparable accuracy, especially when combined with
covariance regularization.

The random-sensor experiments provide additional evidence for this
dependence on sensing geometry. Large Gappy POD errors coincide
with poorly conditioned sensor--representation maps. Some airfoil sensing configurations are also numerically rank deficient, while the corresponding KS and bump configurations can exhibit substantial error amplification despite retaining full numerical rank - see Table~\ref{tab:random-sensor-conditioning} in Appendix~\ref{app:random_conditioning}. These observations are consistent with the inverse-amplification mechanism identified in \S\ref{subsec:error_analysis}.

These observations also raise an important distinction between the conditioning of the retained sensor--representation map and the accuracy of the reconstructed field. For a fixed retained subspace, changing the normalization or linear combinations of its modes can improve the conditioning of $C_r=H\Psi_r$ without changing the reconstructed field obtained through the pseudoinverse estimator, provided $C_r$ has full column rank. In the present formulation, however, the SAPOD construction also determines the retained subspace by minimizing the sensor-visible residual, thereby changing the directions available for reconstruction. This distinction is particularly relevant to the requested-rank diagnostics, where the effective SAPOD rank is additionally limited by the number of numerically significant sensor-visible directions. Consequently, comparisons with $r_{\mathrm{req}}>N_s$ should be interpreted as stress tests involving underdetermined POD reconstruction, rather than rank-matched comparisons between the two representations.

\subsection{Relation to estimator design}
\label{subsec:discussion_estimators}

Representation and estimator design address complementary aspects
of sparse reconstruction: the representation determines which
coordinates are retained, while the estimator determines how
those coordinates are inferred from the measurements. The present
comparisons isolate the effect of representation by holding the
estimator fixed, using either the pseudoinverse (Gappy POD versus
SAPOD) or the covariance-regularized LSE/Wiener formulation
(LSE-POD versus LSE-SAPOD).

This distinction is evident in the airfoil results, where covariance regularization substantially reduces the instability of POD-based pseudoinverse reconstruction. However, the differences between LSE-POD and LSE-SAPOD persist in the more complex KS and bump cases, indicating that regularization alone does not always compensate for poor compatibility between the retained representation and the sensing operator. These results suggest that estimator regularization and sensor-aware representation design can provide complementary improvements in reconstruction accuracy.

The preceding comparisons are restricted to instantaneous linear estimators. More expressive estimators, including nonlinear and time history-based models, can capture relationships between measurements and latent coordinates beyond an instantaneous linear mapping \citep{durgesh2010,manohar2022, manohar2023}. Here, estimator expressivity refers to its capacity to represent such nonlinear or temporal dependencies. These models may exploit statistical correlations in the training data to infer coordinates that are poorly resolved by instantaneous linear measurements, but their accuracy depends on the persistence of those relationships across operating conditions and measurement configurations. The present work motivates the importance of designing recoverable representations even when more flexible estimators are available.

\subsection{Relation to sensor placement}
\label{subsec:discussion_sensor_placement}

The present results demonstrate that SAPOD is complementary to sensor-placement methods. The latter
typically optimize the sensing operator $H$ for a prescribed
basis, whereas SAPOD constructs a representation adapted to a
fixed sensing configuration. These are related design problems,
particularly in experimental settings where sensor locations
are constrained by geometry, optical access, or instrumentation.

The QR and random-sensor comparisons further illustrate this complementarity. With QR-selected sensors, reconstruction errors generally decrease across the methods, narrowing the advantage of sensor-aware representation design when the leading POD coordinates are already well observed. Under random sensor placement, however, the differences between POD- and SAPOD-based reconstructions can become substantially larger, as observed across the three datasets. This is particularly relevant to experimental configurations where sensor locations are fixed or cannot be optimized for the retained basis. Furthermore, unfavorable sensor configurations may support fewer numerically independent sensor-visible directions, reducing the effective SAPOD rank and limiting the information available for reconstruction.

It is also worth noting that the QR-selected configurations considered here are constructed using a POD reference basis. An alternative approach would be to couple sensor placement and representation design, for example by iteratively updating the QR-selected locations and the corresponding SAPOD basis. Such a procedure could produce different sensing configurations and reconstruction performance, but its evaluation is beyond the scope of the present work.

\subsection{Limitations and extensions}
\label{subsec:discussion_limitations}

The present framework deliberately assumes a prescribed linear sensing operator,
a rank-$r$ linear representation, and instantaneous linear
reconstruction. These assumptions permit explicit error bounds
and a generalized eigenvalue solution, but also limit the range
of dynamics that can be reconstructed. This limitation is evident in the bump PIV results, where the SAPOD-based reconstructions suppress large coherent artifacts observed in the POD-based estimates, although much of the fine-scale turbulent fluctuation content remains unresolved. This reflects both the information available from the sparse measurements and the representational capacity of a finite-dimensional linear subspace to capture multiscale flow structures.

The SAPOD subspace may also incur greater Euclidean projection error than the POD subspace, which remains optimal for full-state approximation at a prescribed rank. However, the additional diagnostics in Appendices~\ref{app:airfoil}, \ref{app:ks}, and \ref{app:bump} show that the cumulative Euclidean energy and projection-only errors of SAPOD with QR-selected sensors remain relatively close to those of POD. This is particularly relevant to the KS and Gaussian-bump results, where POD and SAPOD-QR exhibit similar Euclidean projection errors despite substantial differences in their sparse reconstruction accuracy.  These observations further support the importance of compatibility between the retained representation and the sensing operator, since a basis with similar full-state approximation properties can nevertheless produce considerably different sparse reconstruction errors when their coefficients are estimated from sparse measurements.

The formulation further assumes that $H$ adequately describes the relationship between the state and measurements. In applications involving indirect measurements, such as surface pressure used to infer velocity-field dynamics, this relationship may require an empirically identified linear sensing model. Such a model could be constructed through regression using synchronized measurements, although the resulting sensor metric would depend on the accuracy of this approximation and its validity across operating conditions.

Finally, the inverse-noise-weighted SAPOD formulation provides a statistical interpretation of the retained coordinates. Under linear-Gaussian assumptions, the corresponding sensor-metric projection coefficients maximize mutual information with the measurements (Theorem~\ref{th:linear_gaussian_equivalence}). This result motivates incorporating sensor-noise covariance into the representation and suggests a possible extension to nonlinear settings through information-based objectives. Such extensions would require accounting for nonlinear measurement relationships and statistical dependencies that are not captured by the present linear covariance-based metric.

\section{Conclusions}
\label{sec:conclusions}

This work introduced Sensor-Aware Proper Orthogonal Decomposition (SAPOD), a reduced-basis construction that accounts explicitly for the prescribed sensing operator in sparse linear reconstruction. Starting from a coefficient-error bound, we identified three mechanisms governing sparse coefficient estimation: the conditioning of the retained sensor--representation map, the sensor-visible contribution of unresolved dynamics, and measurement noise. This motivated a basis-design objective that combines sensor-metric orthonormality with minimization of the sensor-visible residual, leading to a generalized eigenvalue problem and an efficient snapshot implementation. Furthermore, under linear-Gaussian assumptions, we established that the sensor-metric projection coefficients of inverse-noise-weighted SAPOD maximize mutual information with the measurements among all linear projections of the same rank. This provides a statistical interpretation of the sensor-aware representation and a principled extension to nonuniform or correlated sensor noise.

The method was evaluated using a pitching-airfoil direct numerical simulation (DNS), the one-dimensional Kuramoto--Sivashinsky (KS) equation, and experimental particle image velocimetry (PIV) measurements of turbulent separated flow over a three-dimensional Gaussian bump. These datasets span coherent low-rank wake dynamics, spatiotemporal chaos, and broadband experimental turbulence. To isolate the effect of representation design, proper orthogonal decomposition (POD) and SAPOD were compared using both unregularized pseudoinverse and covariance-regularized linear stochastic estimation (LSE)/Wiener estimators, with QR-selected and random sensor configurations. The largest improvements with SAPOD occurred when the retained POD coordinates were poorly conditioned with respect to the available measurements. For the airfoil, covariance regularization substantially reduced the instability of POD-based reconstruction, resulting in comparable accuracy among LSE-POD and the SAPOD-based methods with QR-selected sensors. In contrast, the KS and Gaussian-bump results showed more persistent improvements with SAPOD, including with regularized estimators. In the experimental bump data, these improvements were evident in the suppression of large-amplitude coherent reconstruction artifacts. Furthermore, the greater sensitivity of POD-based reconstruction to unfavorable sensor placements highlights the relevance of sensor-aware representation design when measurement locations are constrained by experimental geometry or instrumentation.

These improvements remain subject to the information available from the measurements and the approximation limits of a finite-rank linear representation. In particular, fine-scale turbulent fluctuations remained difficult to reconstruct in the experimental data, despite improved recovery of the larger-scale structures. Nonetheless, the results demonstrate the importance of accounting for the sensing configuration when selecting reduced coordinates for sparse reconstruction. More broadly, the connection between sensor-aware basis design and information-optimal linear projections provides a basis for extending this approach to indirect sensing and nonlinear representations.



\begin{appendix}

\section{SAPOD Proofs}
\subsection{Proof of Lemma~\ref{lemma:mse}}\label{app:mse_proof}

\begin{proof}

From the exact coefficient identity \eqref{eq:exact_coeff_error},
\(
\hat q_r - q_r = C_r^\dagger C_\perp q_\perp + C_r^\dagger \varepsilon,
\)
we first define
\[
a := C_r^\dagger C_\perp q_\perp,
\qquad
b := C_r^\dagger \varepsilon .
\]

Then
\[
\hat q_r - q_r = a + b .
\]

Taking the squared norm gives
\[
\|\hat q_r - q_r\|_2^2
=
\|a+b\|_2^2
=
\|a\|_2^2
+
\|b\|_2^2
+
2\, a^\top b .
\]

Taking expectations,

\begin{equation}\label{eq:exp_exact}
    \mathbb E \|\hat q_r - q_r\|_2^2
=
\mathbb E \|a\|_2^2
+
\mathbb E \|b\|_2^2
+
2\,\mathbb E[a^\top b].    
\end{equation}

We evaluate each term separately.

\paragraph{First term}

Substituting the definition of \(a\) yields
\(
\|a\|_2^2
=
q_\perp^\top
C_\perp^\top
(C_r^\dagger)^\top
C_r^\dagger
C_\perp
q_\perp,
\)
and using the identity for a PSD matrix \(M\), 
\begin{equation}\label{eq:PSD_trace}
    \mathbb E[x^\top M x]
    =
    \operatorname{tr}\!\left(
    M\,\mathbb E[xx^\top]
    \right),    
\end{equation}

we obtain
\(
\mathbb E \|a\|_2^2
=
\operatorname{tr}\!\left(
C_\perp^\top (C_r^\dagger)^\top C_r^\dagger C_\perp
\,\Sigma_\perp
\right),
\)
where
\(
\Sigma_\perp = \mathbb E[q_\perp q_\perp^\top].
\)
Using cyclic invariance of the trace,

\begin{equation} \label{eq:exp_a}
    \mathbb E \|a\|_2^2
=
\operatorname{tr}\!\left(
C_r^\dagger C_\perp
\Sigma_\perp
C_\perp^\top
(C_r^\dagger)^\top
\right).    
\end{equation}

\paragraph{Second term}

Similarly,
\(
\|b\|_2^2
=
\varepsilon^\top
(C_r^\dagger)^\top
C_r^\dagger
\varepsilon, 
\)
which yields
\(
\mathbb E \|b\|_2^2
=
\operatorname{tr}\!\left(
(C_r^\dagger)^\top C_r^\dagger
\,\Sigma_\varepsilon
\right),
\)
where
\(
\Sigma_\varepsilon = \mathbb E[\varepsilon \varepsilon^\top].
\)
Using cyclic invariance of the trace again,

\begin{equation} \label{eq:exp_b}
    \mathbb E \|b\|_2^2
=
\operatorname{tr}\!\left(
C_r^\dagger \Sigma_\varepsilon (C_r^\dagger)^\top
\right).    
\end{equation}

\paragraph{Cross term}

For the cross term, we get
\(
a^\top b
=
q_\perp^\top
C_\perp^\top
(C_r^\dagger)^\top
C_r^\dagger
\varepsilon .
\)
Taking expectations yields
\(
\mathbb E[a^\top b]
=
\operatorname{tr}\!\left(
C_\perp^\top
(C_r^\dagger)^\top
C_r^\dagger
\,\Sigma_{\perp\varepsilon}
\right).
\)
where we define the cross-covariance
\(
\Sigma_{\perp\varepsilon}
:=
\mathbb E[q_\perp \varepsilon^\top].
\)
Using cyclic invariance of the trace once more,

\begin{equation}\label{eq:exp_cross}
    \mathbb E[a^\top b]
    =
    \operatorname{tr}\!\left(
    C_r^\dagger
    C_\perp
    \Sigma_{\perp\varepsilon}
    (C_r^\dagger)^\top
    \right).    
\end{equation}

\paragraph{Final expression}

Substituting Eqs.~\eqref{eq:exp_a}, \eqref{eq:exp_b} and \eqref{eq:exp_cross} into  Eq.~\eqref{eq:exp_exact} gives

\begin{equation}
    \mathbb E\|\hat q_r - q_r\|_2^2
    =
    \operatorname{tr}\!\left(
    C_r^\dagger C_\perp \Sigma_\perp C_\perp^\top (C_r^\dagger)^\top
    \right)
    +
    \operatorname{tr}\!\left(
    C_r^\dagger \Sigma_\varepsilon (C_r^\dagger)^\top
    \right)
    +
    2\,
    \operatorname{tr}\!\left(
    C_r^\dagger C_\perp
    \Sigma_{\perp\varepsilon}
    (C_r^\dagger)^\top
    \right).    
\end{equation}

This concludes the proof.
\end{proof}

\subsection{Proof of Proposition~\ref{prop:G_ortho}}\label{app:G_ortho_proof}
\begin{proof}
    By definition, $C_r = H\Psi_r$. We evaluate the inner product of the sensor map:
    \begin{align*}
        C_r^\top C_r &= (H\Psi_r)^\top (H\Psi_r) \\
        &= \Psi_r^\top H^\top H \Psi_r \\
        &= \Psi_r^\top G \Psi_r.
    \end{align*}
    Substituting the $G$-orthonormality constraint $\Psi_r^\top G \Psi_r = I_r$, we obtain:
    \begin{equation}
        C_r^\top C_r = I_r.
    \end{equation}
        
    It follows that the columns of $C_r$ are orthonormal in $\mathbb R^{N_s}$. Therefore, all nonzero singular values of $C_r$ are exactly equal to $1$:
    \begin{equation}
        \sigma_1(C_r)=\cdots=\sigma_r(C_r)=1.    
    \end{equation}
     
    Moreover, the condition number of the sensor map is thus perfectly bounded:
    \begin{equation}
        \kappa(C_r) = \frac{\sigma_{\max}(C_r)}{\sigma_{\min}(C_r)} = 1.    
    \end{equation}

    Furthermore, because $C_r$ has orthonormal columns, its Moore--Penrose pseudoinverse simplifies exactly to its transpose:
    \begin{equation}\label{eq:pinv_transpose_equivalance}
        C_r^\dagger = (C_r^\top C_r)^{-1} C_r^\top = I_r\, C_r^\top = C_r^\top.
    \end{equation}
    
    It immediately follows that the spectral and Frobenius norms are bounded:
    \begin{align*}
        \|C_r^\dagger\|_2 &= \|C_r^\top\|_2 = 1 \\
        \|C_r^\dagger\|_F^2 &= \operatorname{tr}\!\left((C_r^\dagger)^\top C_r^\dagger\right) = \operatorname{tr}(C_r C_r^\top) = \operatorname{tr}(C_r^\top C_r) = \operatorname{tr}(I_r) = r.
    \end{align*}
    This completes the proof. 
\end{proof}

\subsection{Proof of Lemma~\ref{lemma:min_bound}}\label{app:min_bound_proof}
\begin{proof}
    By Proposition~\ref{prop:G_ortho}, for every admissible basis $\Psi_r \in \mathcal A_r$, we are guaranteed that $\|C_r^\dagger\|_2 = 1$. The error bound therefore reduces to:
    \[
    \mathcal B(\Psi_r) = \operatorname{tr}\!\left(C_\perp \Sigma_\perp C_\perp^\top\right) + \operatorname{tr}(\Sigma_\varepsilon).
    \]
        
    Since the measurement-noise trace $\operatorname{tr}(\Sigma_\varepsilon)$ is a property of the sensor hardware and is independent of the projection basis, minimizing $\mathcal B(\Psi_r)$ over $\mathcal A_r$ requires minimizing only the truncation trace:
    \begin{equation}
            \arg\min_{\Psi_r \in \mathcal A_r} \mathcal B(\Psi_r) = \arg\min_{\Psi_r \in \mathcal A_r} \operatorname{tr}\!\left(C_\perp \Sigma_\perp C_\perp^\top\right).
    \end{equation}

    We expand the trace of the truncated sensor map and apply the linearity of the expectation operator to pass it outside the trace:
    \begin{align*}
        \operatorname{tr}\!\left(C_\perp \Sigma_\perp C_\perp^\top\right) 
        &= \operatorname{tr}\!\left(H\Psi_\perp \mathbb{E}[q_\perp q_\perp^\top] \Psi_\perp^\top H^\top\right) \\
        &= \mathbb{E} \left[ \operatorname{tr}\!\left(H\Psi_\perp q_\perp q_\perp^\top \Psi_\perp^\top H^\top\right) \right].
    \end{align*}

    Next, we group the vector terms to reveal an outer product structure:
    \begin{align*}
        \phantom{\operatorname{tr}\!\left(C_\perp \Sigma_\perp C_\perp^\top\right)} 
        &= \mathbb{E} \left[ \operatorname{tr}\!\left( (H\Psi_\perp q_\perp) (H\Psi_\perp q_\perp)^\top \right) \right].
    \end{align*}
    
    Using the cyclic permutation property of the trace ($\operatorname{tr}(AB) = \operatorname{tr}(BA)$), we convert the outer product to an inner product:
    \begin{align*}
        \phantom{\operatorname{tr}\!\left(C_\perp \Sigma_\perp C_\perp^\top\right)} 
        &= \mathbb{E} \left[ \operatorname{tr}\!\left( (H\Psi_\perp q_\perp)^\top (H\Psi_\perp q_\perp) \right) \right].
    \end{align*}
    
    Because the inner product of two vectors is a scalar, and the trace of a scalar is simply the scalar itself, this reduces to the squared $L_2$ norm:
    \begin{align}
        \phantom{\operatorname{tr}\!\left(C_\perp \Sigma_\perp C_\perp^\top\right)} 
        &= \mathbb{E} \left[ (H\Psi_\perp q_\perp)^\top (H\Psi_\perp q_\perp) \right] \nonumber\\
        &= \mathbb{E} \left[ \| H\Psi_\perp q_\perp \|_2^2 \right]\label{eq:tr_perp}.
    \end{align}

    Now let
    \[
        e_r^G := u-u_r^G
    \]
    denote the residual left by the \(G\)-orthogonal projection onto \(\operatorname{span}(\Psi_r)\). If this residual is represented in a discarded basis as \(e_r^G=\Psi_\perp q_\perp\), then
    \[
        H e_r^G
        =
        H\Psi_\perp q_\perp
        =
        C_\perp q_\perp .
    \]
    Therefore \eqref{eq:tr_perp} can be rewritten as
    \begin{align*}
        \operatorname{tr}
        \left(
            C_\perp\Sigma_\perp C_\perp^\top
        \right)
        &=
        \mathbb E
        \left[
            \|H e_r^G\|_2^2
        \right] \\
        &=
        \mathbb E\|H(u-u_r^G)\|_2^2 .
    \end{align*}
    Thus, over \(\mathcal A_r\), minimizing the error bound is equivalent, up to
    the basis-independent noise term, to minimizing
    \(
        \mathbb E\|H(u-u_r^G)\|_2^2 .
    \)
\end{proof}

\subsection{Proof of Lemma~\ref{lemma:objective_equivalence}}\label{app:objective_equivalence_proof}
\begin{proof}
    
    \textbf{1. Expanding the residual energy} \\
    In the absence of noise, the sensor measurement is $y = Hu$. For a fixed basis $\Psi_r$, we evaluate the expected sensor-visible signal residual associated with the \(G\)-orthogonal projection using 
    \[
        u_r^G=\Psi_r q_r^G,
        \qquad
        q_r^G=\Psi_r^\top G u,
    \]
    from \eqref{eq:q_r_G} and \eqref{eq:u_r_G}, respectively.

    Now we rewrite the sensor norm as a \(G\)-weighted inner product, giving
    \begin{align*}
        \mathbb E\|H(u-u_r^G)\|_2^2
        &=
        \mathbb E
        \left[
            (u-\Psi_r q_r^G)^\top
            H^\top H
            (u-\Psi_r q_r^G)
        \right] \\
        &=
        \mathbb E
        \left[
            (u-\Psi_r q_r^G)^\top
            G
            (u-\Psi_r q_r^G)
        \right] \\
        &=
        \mathbb E
        \left[
            u^\top G u
            -2u^\top G\Psi_r q_r^G
            +(q_r^G)^\top\Psi_r^\top G\Psi_r q_r^G
        \right].
    \end{align*}
    Applying \eqref{eq:G_ortho} (\(\Psi_r^\top G\Psi_r=I_r\)) and substituting
    \(q_r^G=\Psi_r^\top G u\) yields
    \begin{align}
        \mathbb E\|H(u-u_r^G)\|_2^2
        &=
        \mathbb E
        \left[
            u^\top G u
            -2u^\top G\Psi_r\Psi_r^\top G u
            +u^\top G\Psi_r\Psi_r^\top G u
        \right] \nonumber\\
        &=
        \mathbb E
        \left[
            u^\top G u
            -
            u^\top G\Psi_r\Psi_r^\top G u
        \right] \nonumber\\
        &=
        \mathbb E[u^\top G u]
        -
        \mathbb E[u^\top G\Psi_r\Psi_r^\top G u].
        \label{eq:exp_uGu}
    \end{align}

    \textbf{2. Trace Conversion and Optimization} \\
    We then apply the standard expectation identity in Eq.~\ref{eq:PSD_trace} to each term in Eq.~\ref{eq:exp_uGu}:
    \begin{align*}
        \mathbb E\|H(u-u_r^G)\|_2^2 &= \operatorname{tr}(G\Sigma_u) - \operatorname{tr}(G \Psi_r \Psi_r^\top G \Sigma_u),
    \end{align*}
    where $\Sigma_u = \mathbb E[uu^\top]$ and since $G\succeq0$ and $G\Psi_r\Psi_r^\top G \succeq0$.
     
    Applying the cyclic permutation property of the trace ($\operatorname{tr}(ABC) = \operatorname{tr}(CAB)$) to the second term produces the final analytic expansion:
    \begin{equation}
        \mathbb E\|H(u-u_r^G)\|_2^2 = \underbrace{\operatorname{tr}(G\Sigma_u)}_{\text{Total Sensor Energy}} - \underbrace{\operatorname{tr}(\Psi_r^\top G \Sigma_u G \Psi_r)}_{\text{Captured Subspace Energy}}.    
    \end{equation}
    
    Because the total sensor energy $\operatorname{tr}(G\Sigma_u)$ is a constant property of the flow and strictly independent of the basis $\Psi_r$, minimizing the residual is identical to maximizing the captured energy term. Therefore:
    \[
    \arg\min_{\Psi_r^\top G \Psi_r = I_r} \mathbb E\|H(u-u_r^G)\|_2^2 \equiv \arg\max_{\Psi_r^\top G \Psi_r = I_r} \operatorname{tr}\!\left(\Psi_r^\top G \Sigma_u G \Psi_r \right).\]
\end{proof}

\subsection{Proof of Theorem~\ref{th:sapod}}\label{app:sapod_proof}
\begin{proof}
     As shown in \ref{lemma:objective_equivalence}, minimizing the sensor-visible residual energy is equivalent to maximizing the captured variance in the sensor metric:
    \[
    \max_{\Psi_r^\top G \Psi_r = I_r} \operatorname{tr}\!\left(\Psi_r^\top G \Sigma_u G \Psi_r \right).
    \]
    We formulate the Lagrangian, introducing a symmetric multiplier matrix $\Lambda \in \mathbb{R}^{r\times r}$:
    \[
    \mathcal L(\Psi_r,\Lambda) = \operatorname{tr}\!\left(\Psi_r^\top G \Sigma_u G \Psi_r\right) - \operatorname{tr}\!\left[\Lambda(\Psi_r^\top G \Psi_r - I_r)\right].
    \]
        
    Taking the first variation with respect to the basis matrix $\Psi_r$ and enforcing stationarity yields:
    \begin{align*}
        \frac{\partial \mathcal L}{\partial \Psi_r} &= 2 G \Sigma_u G \Psi_r - 2 G \Psi_r \Lambda = 0 \\
        \implies & G \Sigma_u G \Psi_r = G \Psi_r \Lambda.
    \end{align*}
    Therefore, each individual column $\psi_j$ of $\Psi_r$ must satisfy the generalized eigenvalue problem:
    \[
    G \Sigma_u G \psi_j = \lambda_j G \psi_j,
    \]
    where $\lambda_j$ is the corresponding diagonal entry of the multiplier matrix $\Lambda$.
    
    By the Rayleigh--Ritz principle for generalized eigenvalue problems, the trace is maximized when the $r$-dimensional subspace is spanned by the generalized eigenvectors corresponding to the $r$ largest eigenvalues.
\end{proof}

\section{Trace Inequality for Positive Semidefinite Matrices}
\begin{lemma}[Trace inequality for positive semidefinite matrices]\label{lemma:trace_inequality}
If \(M,N \succeq 0\) (i.e., real symmetric positive semidefinite) of the same dimension, then
\[
\operatorname{tr}(MN) \le \|M\|_2 \operatorname{tr}(N).
\]
\end{lemma}

\begin{proof}
Since \(N \succeq 0\), it admits an eigenvalue decomposition
\[
N = \sum_{j} \mu_j v_j v_j^\top,
\qquad
\mu_j \ge 0,
\qquad
v_i^\top v_j=\delta_{ij},
\]
where $\delta_{ij}$ is the Kronecker delta.

Then
\[
\operatorname{tr}(MN)
=
\sum_j \mu_j\, v_j^\top M v_j.
\]
Since \(M \succeq 0\),
\[
v_j^\top M v_j \le \|M\|_2 \|v_j\|_2^2 = \|M\|_2.
\]
Hence
\[
\operatorname{tr}(MN)
\le
\sum_j \mu_j \|M\|_2
=
\|M\|_2 \operatorname{tr}(N).
\]
\end{proof}
\section{Practical Computation of SAPOD}
\label{app:practical_sapod}

For realistic flow fields, the full state dimension \(M\) is typically very large, so it is neither practical nor necessary to form the matrix
\(
    G = H^\top H \in \mathbb{R}^{M\times M}
\)
explicitly. Instead, the structure of the sensing operator should be exploited. In particular, if $ N_s \ll M,$ 
then \(G\) has rank at most \(N_s\), and its action on a vector \(x\in\mathbb{R}^{M}\) can always be computed matrix-free as
\(
    Gx = H^\top(Hx).
\)
Thus, all computations involving \(G\) can be implemented through repeated applications of \(H\) and \(H^\top\), rather than by assembling \(G\).

Suppose a set of \(N\) centered state snapshots is available,
\[
    X = [u_1,\dots,u_N]\in\mathbb{R}^{M\times N},
\]
so that the state covariance is approximated by
\begin{equation}\label{eq:cov_u}
        \Sigma_u \approx \frac{1}{N}XX^\top\in \mathbb{R}^{M\times M}.    
\end{equation}

Then the sensor-aware generalized eigenproblem of \eqref{eq:gevp},
\(
    G\Sigma_u G\psi = \lambda\,G\psi,
\)
can be solved without ever forming an \(M\times M\) matrix.

\subsection{Method of Snapshots for SAPOD}
An efficient approach, analogous to the classical method of snapshots for POD \citep{sirovich1987}, is obtained by restricting the search for modes to the span of the data snapshots. Since the covariance approximation \eqref{eq:cov_u}
has range contained in \(\operatorname{span}(X)\), the leading sensor-aware modes may be sought in the form
\begin{equation} \label{eq:psi_form}
    \psi = Xa,
    \qquad
    a\in\mathbb{R}^{N}.    
\end{equation}

Substituting \eqref{eq:cov_u} and \eqref{eq:psi_form} into our GEVP \eqref{eq:gevp}, \(
    G\Sigma_u G\psi = \lambda\,G\psi,
\)
gives
\begin{equation} \label{eq:snapshot_int}
        H^\top H
    \left(
    \frac{1}{N}XX^\top
    \right)
    H^\top H X a
    =
    \lambda H^\top H X a.    
\end{equation}

Define the sensor snapshot matrix
\begin{equation}\label{eq:matrix_Y}
        Y := HX\in\mathbb{R}^{N_s\times N}.    
\end{equation}

Then we form the snapshot Gram matrix
\begin{equation}\label{eq:gram_Y}
        K := Y^\top Y = X^\top H^\top H X \in \mathbb{R}^{N\times N}.    
\end{equation}

Premultiplying \eqref{eq:snapshot_int} by \(X^\top\) and substituting \eqref{eq:matrix_Y} and \eqref{eq:gram_Y} yields
\[
    \frac{1}{N}
    KKa
    =
    \lambda K a.
\]
Thus, on the range of $K$, the problem reduces to the snapshot-space eigenproblem
\begin{equation}\label{eq:snapshot_eig}
        Ka_j = \mu_j a_j,
    \qquad
    \mu_1\geq\mu_2\geq\dots0,
    \qquad
    \lambda_j = \frac{\mu_j}{N}.    
\end{equation}

We then lift the eigenvectors $a_j\in\mathbb{R}^{N}$ back to state space via:
\begin{equation}\label{eq:lift_eig}
    \tilde\psi_j = X a_j \in \mathbb{R}^{M},
\end{equation}
and normalize the lifted modes in the sensor metric:
\begin{equation}\label{eq:lift_norm_eig}
    \psi_j
        =
        \frac{\tilde\psi_j}
        {\sqrt{\tilde\psi_j^\top G\tilde\psi_j}}
        =
        \frac{\tilde\psi_j}
        {\|H\tilde\psi_j\|_2}.
\end{equation}

Finally, we retain the first \(r\) nonzero normalized modes to form the SAPOD basis $\Psi_r=[\psi_1,\dots,\psi_r] \in \mathbb{R}^{M\times r}.$
This construction yields a sensor-aware basis that is optimal within the snapshot span and avoids computation with dense \(M\times M\) matrices.

\begin{remark}[$G$-orthonormality of snapshot-SAPOD]
    The lifted modes in \eqref{eq:lift_eig} obtained from the snapshot-space eigenproblem of the Gram matrix $K:=Y^\top Y \in\mathbb{R}^{N\times N}$ in \eqref{eq:snapshot_eig} are automatically orthogonal with respect to the sensor metric induced by $G = H^\top H$ since $K$ is real and symmetric.
\end{remark}
\begin{proof}
    Indeed, since \(K\) is real and symmetric, its eigenvectors are orthogonal, so we can choose them to be orthonormal:
\begin{equation}\label{eq:snapshot_eig_ortho}
        a_i^\top a_j = \delta_{ij}.    
\end{equation}

Using the lifting definition \eqref{eq:lift_eig} yields:
\begin{align}
        \tilde\psi_i^\top G\tilde\psi_j
    &=
    (Xa_i)^\top H^\top H(Xa_j) \nonumber\\
    &=
    a_i^\top X^\top H^\top H X a_j\nonumber\\
    &=
    a_i^\top K a_j \qquad \eqref{eq:gram_Y}\nonumber\\ 
    &=
    a_i^\top\mu_ja_j \qquad \eqref{eq:snapshot_eig} \nonumber \\
    & = \mu_j\delta_{ij} \qquad \eqref{eq:snapshot_eig_ortho}. \label{eq:snapshot_ortho_norm}
\end{align}

After the normalization
\begin{equation*}
    \psi_j
    =
    \frac{\tilde\psi_j}
    {\sqrt{\tilde\psi_j^\top G\tilde\psi_j}}
    =
    \frac{\tilde\psi_j}{\sqrt{\mu_j}}, \qquad \mu_j>0, \qquad\text{(by \eqref{eq:snapshot_ortho_norm})},
\end{equation*}
    
the resulting basis satisfies
\begin{align}
    \psi_i^\top G\psi_j &= \frac{\tilde\psi_i^\top}{\sqrt{\mu_i}}G\frac{\tilde\psi_j}{\sqrt{\mu_j}} \nonumber\\
                        &= \frac{1}{\sqrt{\mu_i\mu_j}}\mu_j\delta_{ij} \qquad \eqref{eq:snapshot_ortho_norm}\nonumber\\
                        &=\sqrt{\frac{\mu_j}{\mu_i}}\delta_{ij}\nonumber\\
                        &=\delta_{ij}. \label{eq:snapshot_eig_norm_ortho}
\end{align}
In matrix form, \eqref{eq:snapshot_eig_norm_ortho} becomes
\(
    \Psi_r^\top G\Psi_r = I_r.
\)
Thus, the snapshot construction produces a \(G\)-orthonormal SAPOD basis for all retained nonzero eigenvalues.
\end{proof}

\begin{remark}[Observed rank]
    Since
\(
    G = H^\top H \in\mathbb{R}^{N_s\times N_s}
\)
has rank at most \(N_s\), the number of nontrivial SAPOD modes is bounded by the rank of the sensor snapshot matrix \(Y=HX\in\mathbb{R}^{N_s \times N}\). In particular,
\[
    r \le \operatorname{rank}(Y)
    \le
    \min(N_s,N).
\]
Modes associated with \(\mu_j=0\) have zero sensor norm and cannot be normalized in the \(G\)-metric. These directions are invisible to the sensors within the snapshot span and are excluded from the SAPOD basis.
\end{remark}

\subsection{SAPOD coefficients and reconstruction of training snapshots.}\label{app:sapod_coeffs}
Once the sensor-aware basis \(\Psi_r\) has been constructed, the modal coefficients corresponding to a new full state \(u\in\mathbb{R}^{M}\) can be obtained by solving the least-squares problem
\begin{equation}\label{eq:q_star}
        q^\star
    =
    \arg\min_{q\in\mathbb{R}^{r}}
    \|H(u-\Psi_r q)\|_2^2.    
\end{equation}

The normal equations are
\[
    \Psi_r^\top H^\top H\Psi_r\,q
    =
    \Psi_r^\top H^\top H u.
\]
Since we have the $G$-orthonormality constraint,
\[
    \Psi_r^\top G\Psi_r
    =
    \Psi_r^\top H^\top H\Psi_r
    =
    I_r,
\]
the coefficient vector has the explicit expression
\begin{equation}\label{eq:sapod_coeff}
        q^\star = \Psi_r^\top H^\top H u
    =
    \Psi_r^\top G u = q_r^G \in \mathbb{R}^r,    
\end{equation}
consistent with the $G$-projection coefficients $q_r^G$ in \eqref{eq:q_r_G}.

For the training snapshot matrix
\(
    X_{\text{train}}=[u_1,\dots,u_{N_{\text{train}}}]\in\mathbb{R}^{M\times N_{\text{train}}},
\)
the coefficient matrix is therefore
\begin{equation}\label{eq:sapod_coeff_matrix}
        Q_r = \Psi_r^\top G X_{\text{train}}\in\mathbb{R}^{r\times N_{\text{train}}},    
\end{equation}

whose covariance is
\begin{align}
    \frac{1}{N}Q_rQ_r^\top
    &=
    \frac{1}{N} (\Psi_r^\top G X_{\text{train}})(X_{\text{train}}^\top G^\top \Psi_r) \nonumber\\
    &\approx
    \Psi_r^\top G \Sigma_u G^\top \Psi_r \qquad \eqref{eq:cov_u} \nonumber\\
    &=\Psi_r^\top (G\Sigma_uG \Psi_r) \qquad (G=G^\top) \nonumber\\
    &= \Psi_r^\top \Lambda_{\Psi,r} G \Psi_r \qquad \text{(GEVP~\eqref{eq:gevp})} \nonumber\\
    &= \Lambda_{\Psi,r} \quad \eqref{eq:G_ortho},    \label{eq:sapod_coeff_cov_pop}
\end{align}

where \(\Lambda_{\Psi,r}=\operatorname{diag}(\lambda_1,\ldots,\lambda_r)\) contains the retained SAPOD eigenvalues. Thus, in the population limit as in classical POD, the SAPOD coefficients defined by the sensor-consistent projection are uncorrelated but not generally orthonormal.

Finally, the rank-\(r\) SAPOD reconstruction of the training snapshots is
\begin{equation} \label{eq:recon}
        \hat X_{\text{train},\,r}
    =
    \Psi_r Q_r
    =
    \Psi_r\Psi_r^\top G X_{\text{train}}.    
\end{equation}

\subsection{State reconstruction given sensor measurements}
Given new sensor measurements
\(
    y_{\text{new}} = Hu_{\text{new}},
\)
\eqref{eq:sapod_coeff} can be applied directly to obtain the corresponding SAPOD coefficients:
\[
    q_{\text{new}}^\star
    =
    \Psi_r^\top H^\top y_{\text{new}}.
\]
The corresponding SAPOD reconstruction is
\[
    \hat u
    =
    \Psi_r q_{\text{new}}^\star
    =
    \Psi_r\Psi_r^\top H^\top y_{\text{new}}.
\]

Equivalently, SAPOD provides a linear sensor-to-latent encoder
\[
    y_{\text{new}} \mapsto q_{\text{new}}^\star = \Psi_r^\top H^\top y_{\text{new}}\in\mathbb{R}^{r},
\]
followed by a linear decoder
\[
    q_{\text{new}}^\star \mapsto \hat u_{\text{new}} = \Psi_r q_{\text{new}}^\star\in\mathbb{R}^{M}.
\]

\section{Reduced-order LSE/Wiener estimator}
\label{app:lse_wiener_derivation}

For completeness, we derive the reduced-coordinate estimator used for LSE-POD and LSE-SAPOD. Let \(B_r\in\mathbb R^{M\times r}\) be a reduced basis and define \(C_r=HB_r\). We model the sensor measurements as
\begin{equation}
    y = C_r q_r + \varepsilon,
    \label{eq:reduced_lse_measurement_model}
\end{equation}
where \(q_r\in\mathbb R^r\) is a zero-mean coefficient vector with covariance \(\Sigma_q\), and \(\varepsilon\) is zero-mean sensor noise with covariance \(\sigma_\varepsilon^2 I\), independent of \(q_r\). This reduced observation model neglects the contribution of discarded modes to the sensor measurements, \(C_\perp q_\perp\), present in the full measurement model \eqref{eq:measurement_model}. The resulting estimator is therefore optimal in the linear mean-square sense under this reduced-model assumption.

The linear minimum-mean-square-error estimator (LMMSE) has the form
\[
    \hat q_r = L y,
\]
where \(L\) minimizes
\[
    \mathbb E\|q_r-Ly\|_2^2 .
\]
The optimal linear map is the standard LMMSE, or Wiener, gain
\begin{equation}
    L
    =
    \Sigma_{qy}\Sigma_y^{-1},
    \label{eq:lmmse_gain}
\end{equation}
where \(\Sigma_{qy}:=\mathbb E[q_r y^\top]\) and
\(\Sigma_y:=\mathbb E[yy^\top]\). 
In the experimental fluid mechanics literature, this covariance-based estimator is commonly referred to as linear stochastic estimation (LSE) \citep{adrian1994,adrian1996}.
From
\eqref{eq:reduced_lse_measurement_model},
\[
    \Sigma_{qy}
    =
    \mathbb E[q_r(C_rq_r+\varepsilon)^\top]
    =
    \Sigma_q C_r^\top,
\]
and
\[
    \Sigma_y
    = \mathbb E [yy^\top] = 
    \mathbb E[(C_rq_r+\varepsilon)(C_rq_r+\varepsilon)^\top]
    =
    C_r\Sigma_q C_r^\top+\sigma_\varepsilon^2 I.
\]
Substituting these expressions into \eqref{eq:lmmse_gain} gives
\begin{equation}
    \hat q_r
    =
    \Sigma_q C_r^\top
    \left(
        C_r\Sigma_q C_r^\top+\sigma_\varepsilon^2 I
    \right)^{-1}y.
    \label{eq:lse_wiener_appendix}
\end{equation}
The reconstructed state is \(\hat u=B_r\hat q_r\).

For a POD basis \(B_r=\Phi_r\), the POD coefficients are uncorrelated and \(\Sigma_q=\Lambda_r\), giving the LSE-POD estimator. For a SAPOD basis \(B_r=\Psi_r\), we use the sensor-consistent SAPOD coefficients
\[
    Q_\Psi=\Psi_r^\top G X_{\mathrm{train}},
    \qquad
    G=H^\top H,
\]
and estimate
\[
    \Sigma_q^\Psi
    =
    \frac{1}{N_{\mathrm{train}}-1}Q_\Psi Q_\Psi^\top .
\]
Using \eqref{eq:lse_wiener_appendix} with \(B_r=\Psi_r\) gives LSE-SAPOD.
Equation~\eqref{eq:lse_wiener_appendix} yields the Wiener/LMMSE estimator under the reduced observation model \eqref{eq:reduced_lse_measurement_model} and requires only the specified second-order statistics. If \(q_r\) and \(\varepsilon\) are jointly Gaussian, the estimator also coincides with the conditional mean \(\mathbb E[q_r\mid y]\).

\section{Additional results}

\subsection{Common subspace diagnostics}
\label{app:subspace_diagnostics}

The following diagnostics distinguish the full-state approximation
properties of POD and SAPOD from errors introduced by sparse
coefficient estimation. For a generic full-column-rank basis
$B_r\in\mathbb R^{M\times r}$, we define the Euclidean orthogonal
projector
\begin{equation}\label{eq:P_r}
    P_r(B_r)
    =
    B_r(B_r^\top B_r)^{-1}B_r^\top.
\end{equation}
For POD, $B_r=\Phi_r$ and the modes are Euclidean orthonormal, so
$P_r(\Phi_r)=\Phi_r\Phi_r^\top$. For SAPOD, $B_r=\Psi_r$ and the
modes are generally not Euclidean orthonormal. In practice,
the projection is computed by first orthonormalizing $B_r$
through QR factorization.

The cumulative Euclidean subspace energy is defined as
\begin{equation}\label{eq:cumulative_subspace_energy}
    E_{\mathrm{cum}}(r;B_r)
    =
    \frac{
        \|P_r(B_r)X_{\mathrm{train}}\|_F^2
    }{
        \|X_{\mathrm{train}}\|_F^2
    },
\end{equation}
while the projection-only error on held-out test snapshots is
\begin{equation}\label{eq:projection_only_error}
    E_{\mathrm{proj}}(r;B_r)
    =
    \frac{
        \|X_{\mathrm{test}}-P_r(B_r)X_{\mathrm{test}}\|_F
    }{
        \|X_{\mathrm{test}}\|_F
    }.
\end{equation}

These diagnostics characterize the Euclidean approximation properties of the retained subspaces independently of sensor noise and coefficient-estimation error. In particular, $E_{\mathrm{cum}}$ measures the fraction of training-set energy captured by the subspace, while $E_{\mathrm{proj}}$ evaluates its approximation error on held-out test-set snapshots. The normalized eigenvalue spectra are also compared, with each spectrum divided by its leading eigenvalue. As discussed in \S\ref{subsec:sapod_solution}, the POD eigenvalues characterize full-state variance, whereas the SAPOD generalized eigenvalues characterize sensor-visible variance.

\subsection{Additional airfoil DNS diagnostics}
\label{app:airfoil}

This appendix provides additional diagnostics for the airfoil DNS results in \S\ref{subsec:results_airfoil}. These figures are intended to separate three effects that are coupled in the main reconstruction results: sensor placement, subspace energy content, and projection error.

\begin{figure}[h!]
    \centering
    \includegraphics[width=\textwidth]{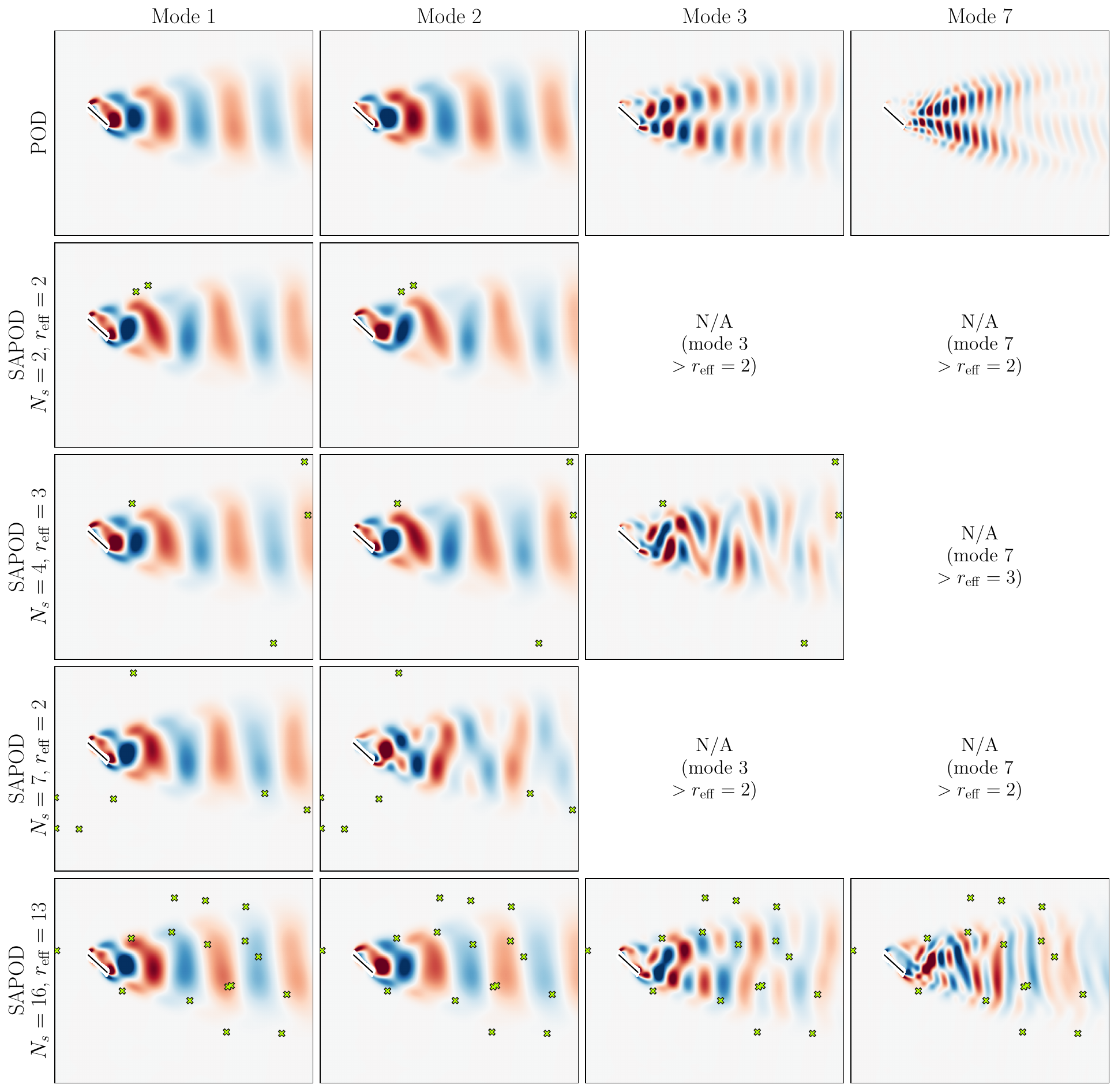}
    \caption{
    Airfoil DNS basis comparison for a representative random sensor
    realization. The top row shows selected POD modes, while the
    remaining rows show SAPOD modes for $N_s=\{2,4,7,16\}$, with
    sensor locations overlaid. Columns correspond to modes
    $1,2,3,$ and $7$. Entries marked N/A indicate mode indices
    exceeding the effective SAPOD rank, which is
    $r_{\mathrm{eff}}=\{2,3,2,13\}$ for the respective sensor counts.
    }
    
    \label{fig:airfoil_modes_random}
\end{figure}

Figure~\ref{fig:airfoil_modes_random} repeats the POD--SAPOD mode comparison using a representative random sensor realization instead of the QR-selected sensors in Figure~\ref{fig:airfoil_modes_qr}.
Unlike the POD modes, which are independent of sensor placement, the SAPOD modes vary with the prescribed sensing operator. This dependence is particularly evident for the $N_s=7$ random configuration, where only the first two sensor-snapshot eigenvalues, approximately $45.9$ and $2.14$, exceed the numerical inclusion threshold. Consequently, the effective SAPOD rank is two, and the higher-order modes shown in the QR case (Figure~\ref{fig:airfoil_modes_qr}) are absent. This reduction reflects the limited number of numerically independent directions supported by the sensor snapshots for this configuration.

Figure~\ref{fig:airfoil_subspace_diagnostics} presents the subspace diagnostics defined in Appendix~\ref{app:subspace_diagnostics}. The left panel compares normalized eigenvalue spectra and cumulative Euclidean subspace energy, with SAPOD evaluated using a fixed $N_s=7$ QR sensor configuration. The right panel reports projection-only error on held-out snapshots, with the SAPOD bases recomputed at each requested rank using $N_s=r$ QR or random sensors. The SAPOD-QR projection errors closely follow those of POD, whereas random sensor configurations incur larger errors and greater variability. Thus, for the QR-selected configuration, the change in representation has relatively little effect on Euclidean approximation accuracy despite the differences observed in sparse reconstruction.

\begin{figure}[h!] 
\centering \includegraphics[width=\textwidth]{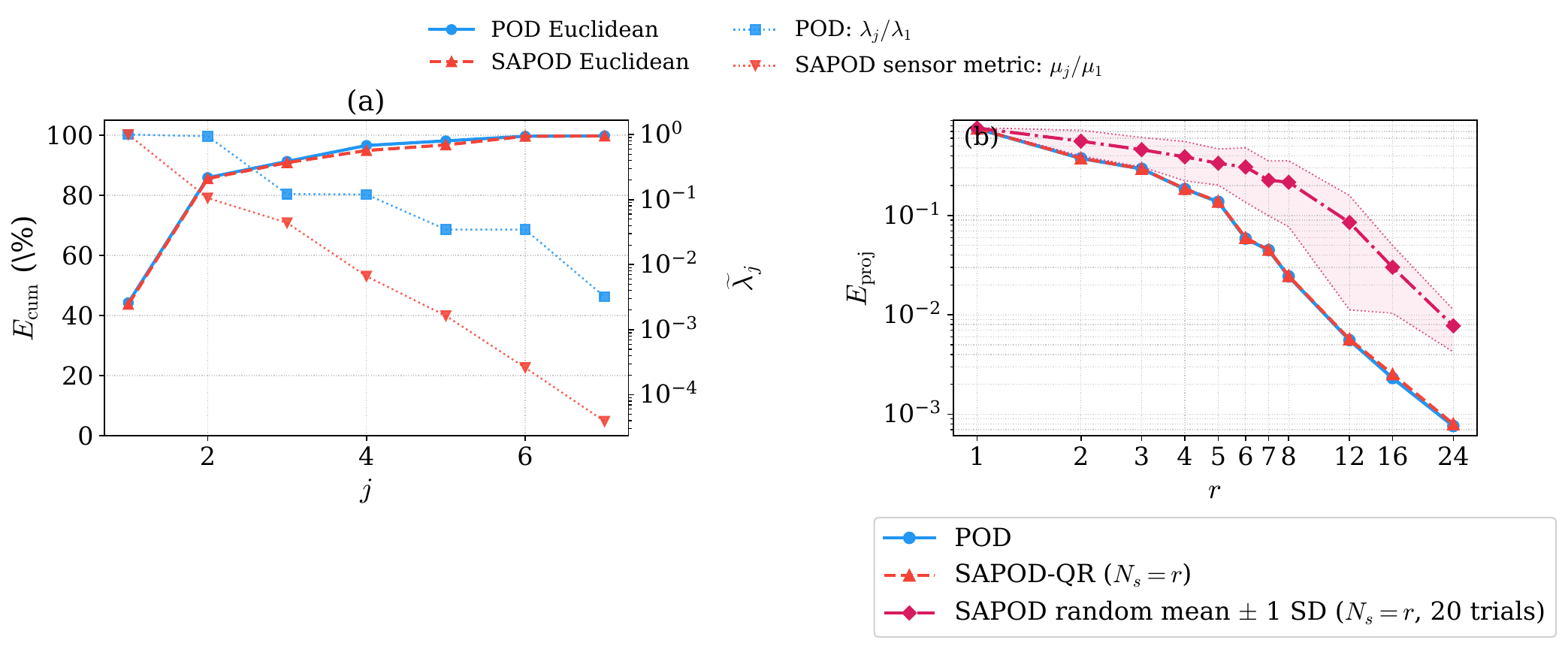} 
\caption{
Airfoil DNS subspace diagnostics. (a) Cumulative Euclidean subspace energy and normalized eigenvalue spectra for POD and SAPOD, using a fixed $N_s=7$ QR sensor configuration for SAPOD. (b) Euclidean projection-only test error versus retained rank. SAPOD-QR and SAPOD-random bases are recomputed at each rank using $N_s=r$ sensors. The random-sensor curve reports the ensemble mean with a standard-deviation band.
}
\label{fig:airfoil_subspace_diagnostics} 
\end{figure}

\subsection{Additional KS diagnostics}
\label{app:ks}

\begin{figure}[h!]
    \centering
    \includegraphics[width=\textwidth]{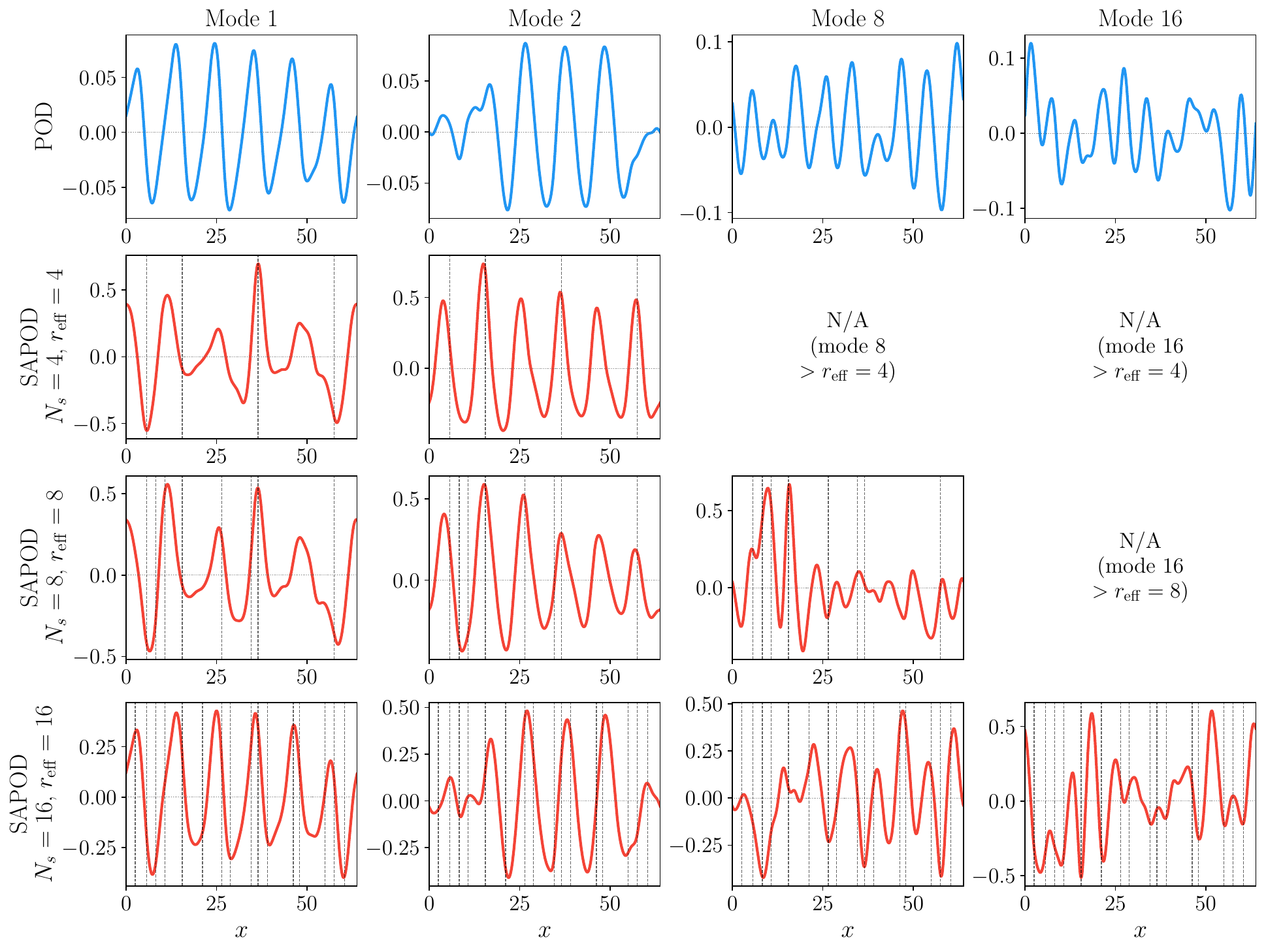}
    \caption{
    KS basis comparison with QR-selected sensors. The top row shows selected POD modes. The remaining rows show SAPOD modes for \(N_s=\{4,8,16\}\), with sensor locations indicated by vertical dashed lines. Columns correspond to  modes \(1,2,8,\) and \(16\). N/A entries indicate that the requested mode  index exceeds the effective SAPOD rank.
    }
    \label{fig:ks_modes_qr}
\end{figure}

Figure~\ref{fig:ks_modes_qr} compares POD and SAPOD modes for the KS dataset using QR-selected sensors. Because the KS state is one dimensional, the modes are shown as functions of \(x\), with vertical dashed lines indicating sensor locations. The POD modes are independent of the sensor configuration, whereas the SAPOD modes change with \(N_s\) and are defined only up to the effective rank supported by the sensor snapshots. Entries marked N/A indicate that the requested mode index exceeds the effective SAPOD rank for that sensor configuration.

\begin{figure}[h!]
    \centering
    \includegraphics[width=\textwidth]{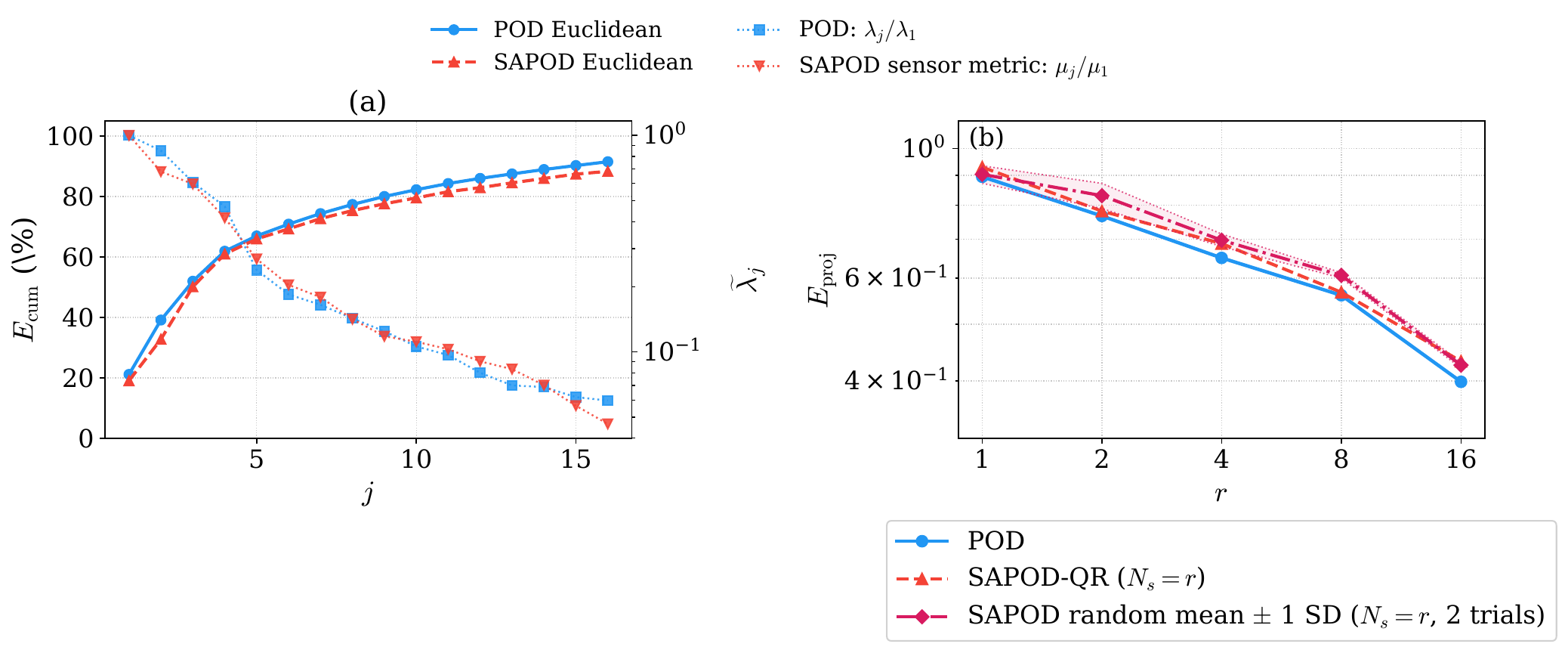}
    \caption{
    KS subspace diagnostics. Left: cumulative Euclidean subspace energy and normalized eigenvalue decay for POD and SAPOD. Right: projection-only error  versus rank using the Euclidean orthogonal projector. The SAPOD-QR curve is  recomputed at each rank using \(N_s=r\) QR sensors, while the SAPOD-random  curve reports the random-sensor ensemble mean with a standard deviation  band.
    }
    \label{fig:ks_subspace_diagnostics}
\end{figure}

Figure~\ref{fig:ks_subspace_diagnostics} presents the corresponding energy-spectrum and projection-only diagnostics for the KS dataset. The cumulative Euclidean energy captured by SAPOD closely follows that of POD, although the normalized eigenvalue spectra exhibit differences in their decay. Similarly, the SAPOD-QR projection errors remain relatively close to those of POD, while random sensor configurations produce somewhat larger errors. These results indicate that the improvements in sparse reconstruction reported in \S\ref{subsec:results_ks} are accompanied by relatively modest differences in the Euclidean approximation properties of the retained subspaces.

\subsection{Additional bump PIV diagnostics}
\label{app:bump}

\begin{figure}[h!]
    \centering
    \includegraphics[width=\textwidth]{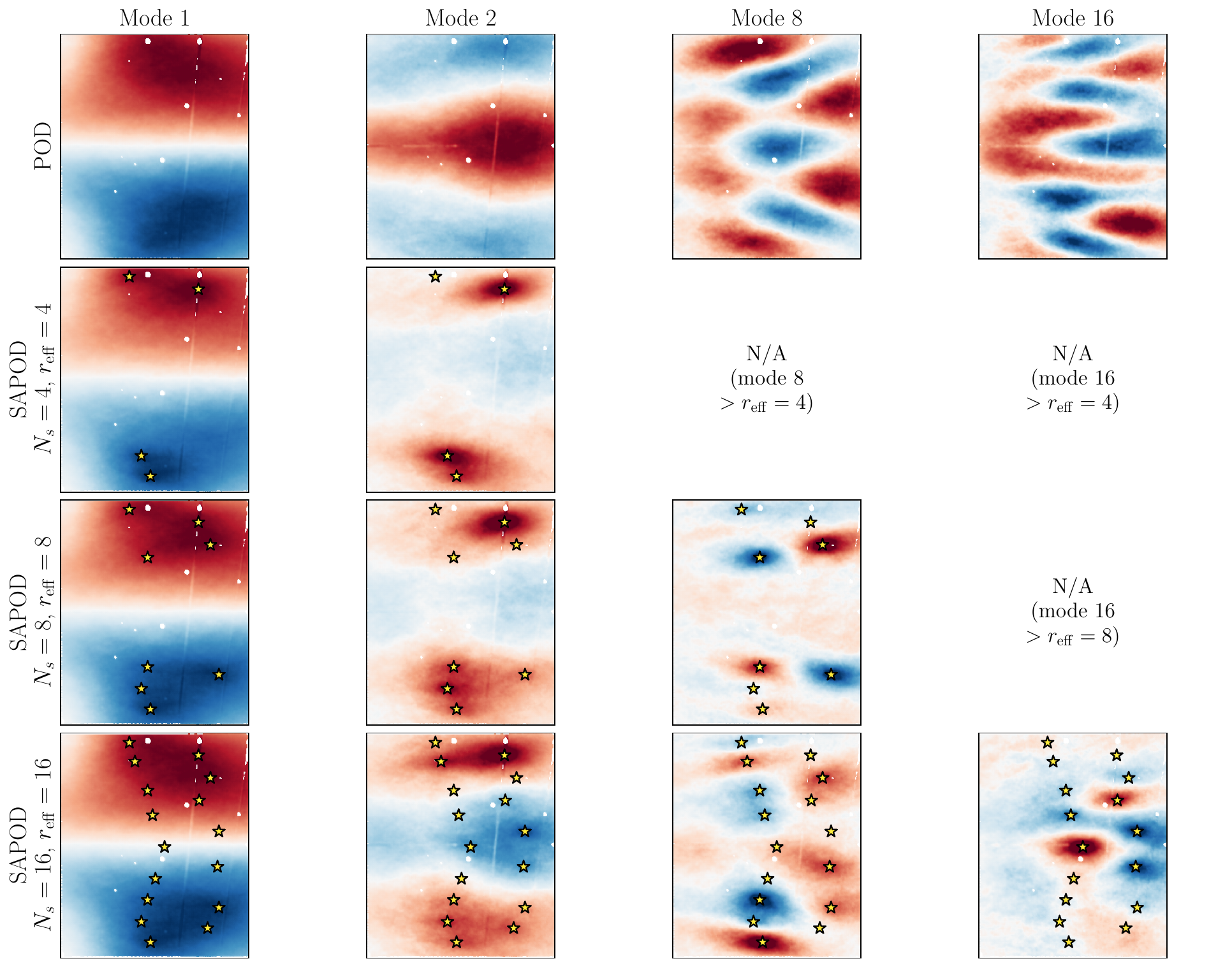}
    \caption{  Bump PIV basis comparison with QR-selected sensors. The top row shows selected POD modes. The remaining rows show SAPOD modes for \(N_s=\{4,8,16\}\), with QR sensor locations overlaid. Columns correspond to  modes \(1,2,8,\) and \(16\). N/A entries indicate that the requested mode  index exceeds the effective SAPOD rank.
    }
    \label{fig:bump_modes_qr}
\end{figure}

Figure~\ref{fig:bump_modes_qr} compares POD and SAPOD modes for the bump PIV dataset using QR-selected sensors.
The POD modes show the dominant full-field streamwise fluctuation structures in the PIV field of view. The SAPOD modes instead reflect the structures that are energetic after observation through the sensor map. As in the other datasets, modes whose index exceeds the effective SAPOD rank are not defined.

\begin{figure}[h!]
    \centering
    \includegraphics[width=\textwidth]{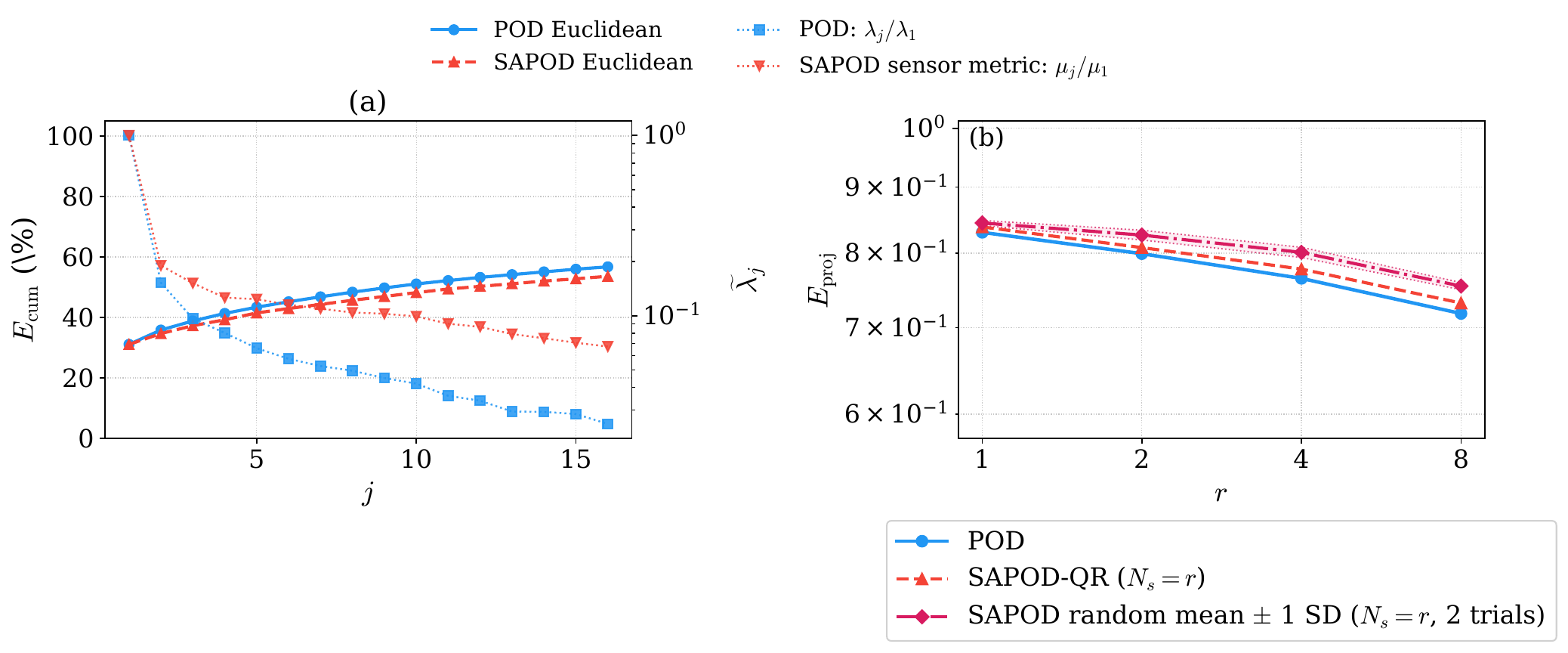}
    \caption{
    Bump PIV subspace diagnostics. Left: cumulative Euclidean subspace energy and normalized eigenvalue decay for POD and SAPOD. The SAPOD cumulative  energy is computed by Euclidean projection onto the SAPOD subspace. Right:  projection-only error versus rank using the Euclidean orthogonal projector.  SAPOD-QR is recomputed at each rank using \(N_s=r\) QR sensors, and  SAPOD-random reports the random-sensor ensemble mean with a  standard-deviation band.
    }
    \label{fig:bump_subspace_diagnostics}
\end{figure}

Figure~\ref{fig:bump_subspace_diagnostics} provides the corresponding subspace diagnostics for the experimental bump PIV dataset. The cumulative Euclidean energy curves show that SAPOD retains a similar fraction of full-state fluctuation energy to POD over the investigated ranks, although the normalized eigenvalue spectra differ. Likewise, the projection-only errors remain relatively close across the representations, with somewhat larger errors for random sensor configurations. These differences are considerably smaller than those observed in the sparse reconstruction results of \S\ref{subsec:results_bump}, indicating that the improved SAPOD reconstruction is associated primarily with the compatibility between the retained representation and the sensing operator.

\subsection{Conditioning under random sensor placement}\label{app:random_conditioning}  

Table~\ref{tab:random-sensor-conditioning} summarizes the conditioning of the POD sensor--representation map $C_r=H\Phi_r$ for selected random sensor configurations near $N_s=r$. Large reconstruction errors coincide with severe ill-conditioning, including numerical rank deficiency in several airfoil realizations. For the KS and bump datasets, increasing the sensor count substantially reduces both the condition numbers and the largest reconstruction errors, while the airfoil results exhibit greater variability across sensor configurations. These observations are consistent with the inverse-amplification mechanism identified in \S\ref{subsec:error_analysis}.

\begin{table*}[t]
\centering
\caption{Conditioning of the POD sensor--representation matrix
$C_r=H\Phi_r$ for selected random sensor configurations,
where $r$ is the retained POD rank, $N_s$ is the number of
sensors, and $N_{\rm rand}$ is the number of independent
random realizations. Numerical rank is determined using
the relative singular-value cutoff
$\sigma_j>10^{-12}\sigma_{\max}$.
The rank range gives the minimum and maximum numerical
ranks across realizations, while rank-deficient draws
have $\operatorname{rank}(C_r)<r$.
The spectral condition number is
$\kappa(C_r)=\sigma_{\max}(C_r)/\sigma_{\min}(C_r)$
for full-column-rank matrices and is taken as infinite
otherwise. Median condition numbers are computed over
full-column-rank realizations only, whereas the maximum
includes rank-deficient realizations. The final column
reports the maximum relative Gappy POD reconstruction
error $E_{\rm rel}$ computed via \eqref{eq:Erel} across the corresponding sensor-count
sweep.}
\label{tab:random-sensor-conditioning}
\small
\begin{tabular}{lrrrrrrrr}
\toprule
Dataset & Target $r$ & $N_s$ & $N_{\rm rand}$ & $\mathrm{rank}(H\Phi_r)$ range & Rank-def. draws & Median $\kappa$ & Max $\kappa$ & Max $E_{\rm rel}$ \\
\midrule
Airfoil & 7  & 7  & 10 & 3--7   & 9/10 & $9.55\times10^{7}$ & $\infty$ & $4.48\times10^{8}$ \\
Airfoil & 7  & 8  & 10 & 2--7   & 7/10 & $1.05\times10^{8}$ & $\infty$ & $1.38\times10^{9}$ \\
Airfoil & 7  & 12 & 10 & 5--7   & 1/10 & $1.85\times10^{4}$ & $\infty$ & $1.69\times10^{8}$ \\
KS      & 16 & 16 & 5  & 16     & 0/5  & $6.99\times10^{2}$ & $1.99\times10^{3}$ & $2.50\times10^{1}$ \\
KS      & 16 & 20 & 5  & 16     & 0/5  & $2.21\times10^{1}$ & $3.59\times10^{1}$ & $1.70$ \\
KS      & 16 & 24 & 5  & 16     & 0/5  & $1.07\times10^{1}$ & $1.39\times10^{1}$ & $1.27$ \\
Bump    & 16 & 16 & 5  & 16     & 0/5  & $8.04\times10^{2}$ & $2.83\times10^{3}$ & $7.22\times10^{1}$ \\
Bump    & 16 & 20 & 5  & 16     & 0/5  & $2.12\times10^{1}$ & $3.93\times10^{1}$ & $3.74$ \\
Bump    & 16 & 24 & 5  & 16     & 0/5  & $9.05$ & $1.47\times10^{1}$ & $1.71$ \\
\bottomrule
\end{tabular}
\end{table*}

\section{Appendix. Proof of Theorem~\ref{th:linear_gaussian_equivalence}}\label{app:linear_gaussian_equivalence_proof}
We first start with a series of lemmas~\ref{lemma:linear_gaussian_covariances}, ~\ref{lemma:gen_det_rr} and ~\ref{lemma:whitened_sapod_metric}, before proving the main theorem in \S\ref{sec:lin_gauss_proof_main}.

\subsection{Linear-Gaussian covariance identities}
The linear-Gaussian posterior covariance identities used in this section are standard results in Bayesian inverse problems (for e.g., see \citet{cui2014} and \citet{spantini2015}). In particular, the posterior covariance $\Sigma_{u|y}$ may be written as the inverse of the sum of the prior precision $\Sigma_u^{-1}$ and the observation-induced information matrix $G_R=H^\top R^{-1}H$. For completeness, we derive these identities in the notation of the present work before establishing the mutual-information result.

\begin{lemma}[Linear-Gaussian covariance identities]\label{lemma:linear_gaussian_covariances}
Let
\[
y=Hu+\varepsilon,
\qquad
u\sim\mathcal N(0,\Sigma_u),
\qquad
\varepsilon\sim\mathcal N(0,R),
\]
where $\Sigma_u\succ0$, $R\succ0$, and $\varepsilon$ is independent of $u$.
Then
\[
\Sigma_y = H\Sigma_uH^\top+R \succ0,
\qquad
\Sigma_{uy}=\Sigma_uH^\top,
\qquad
\Sigma_{yu}=H\Sigma_u.
\]
Moreover, the conditional covariance of $u$ given $y$ is
\[
\Sigma_{u|y}
=
\Sigma_u-\Sigma_uH^\top
(H\Sigma_uH^\top+R)^{-1}
H\Sigma_u,
\]
and the covariance of the conditional mean
\[
\hat u:=\mathbb E[u\mid y]
\]
is
\[
\Sigma_{\hat u}
=
\Sigma_uH^\top
(H\Sigma_uH^\top+R)^{-1}
H\Sigma_u.
\]
Consequently,
\[
\Sigma_{u|y}=\Sigma_u-\Sigma_{\hat u}.
\]
Finally,
\[
\Sigma_{u|y}
=
\left(\Sigma_u^{-1}+H^\top R^{-1}H\right)^{-1}
\succ0.
\]
\end{lemma}
\begin{proof}
     Under the given assumptions, the observation covariance is
    \begin{align*}
    \Sigma_y
    &:=\mathbb E[yy^\top] \\
    &=\mathbb E\!\left[(Hu+\varepsilon)(Hu+\varepsilon)^\top\right] \\
    &=H\mathbb E[uu^\top]H^\top
      +H\mathbb E[u\varepsilon^\top]
      +\mathbb E[\varepsilon u^\top]H^\top
      +\mathbb E[\varepsilon\varepsilon^\top] \\
    &=H\Sigma_uH^\top+R.
    \end{align*}
    Here the cross terms vanish because $\varepsilon$ is independent of $u$ and both
    variables are zero mean. Moreover, since $R\succ0$ and
    $H\Sigma_uH^\top\succeq0$, we have
    \[
    \Sigma_y=H\Sigma_uH^\top+R\succ0.
    \]
    
    The state--observation cross-covariance is
    \begin{align*}
    \Sigma_{uy}
    &:=\mathbb E[uy^\top] \\
    &=\mathbb E\!\left[u(Hu+\varepsilon)^\top\right] \\
    &=\mathbb E[uu^\top]H^\top+\mathbb E[u\varepsilon^\top] \\
    &=\Sigma_uH^\top.
    \end{align*}
    Similarly,
    \[
    \Sigma_{yu}=\Sigma_{uy}^\top=H\Sigma_u.
    \]
    
    By the properties of jointly Gaussian random variables, the conditional mean is
    \[
    \hat u:=\mathbb E[u\mid y]
    =
    \Sigma_{uy}\Sigma_y^{-1}y,
    \]
    and the conditional covariance is
    \[
    \Sigma_{u|y}
    =
    \Sigma_u-\Sigma_{uy}\Sigma_y^{-1}\Sigma_{yu}.
    \]
    Substituting the expressions above gives
    \[
    \Sigma_{u|y}
    =
    \Sigma_u-\Sigma_uH^\top
    (H\Sigma_uH^\top+R)^{-1}
    H\Sigma_u.
    \]
    
    The covariance of the conditional mean, equivalently the covariance of the
    Wiener estimate, is
    \begin{align*}
    \Sigma_{\hat u}
    &:=\operatorname{Cov}(\hat u) \\
    &=\mathbb E[\hat u\hat u^\top] \\
    &=\mathbb E[
    \Sigma_{uy}\Sigma_y^{-1}y
    y^\top
    \Sigma_y^{-1}\Sigma_{yu}
    ] \\
    &=\Sigma_{uy}\Sigma_y^{-1}
    \mathbb E[yy^\top]
    \Sigma_y^{-1}\Sigma_{yu} \\
    &=\Sigma_{uy}\Sigma_y^{-1}\Sigma_y\Sigma_y^{-1}\Sigma_{yu} \\
    &=\Sigma_{uy}\Sigma_y^{-1}\Sigma_{yu}.
    \end{align*}
    Therefore,
    \begin{equation}\label{eq:cond_cov}
        \Sigma_{u|y}
    =
    \Sigma_u-\Sigma_{\hat u}.    
    \end{equation}

    Finally, by the Woodbury matrix identity,
\[
(A+UCV)^{-1}
=
A^{-1}
-
A^{-1}U(C^{-1}+VA^{-1}U)^{-1}VA^{-1}.
\]
Choose
\[
A=\Sigma_u^{-1},
\qquad
U=H^\top,
\qquad
C=R^{-1},
\qquad
V=H.
\]
Then
\[
A+UCV
=
\Sigma_u^{-1}+H^\top R^{-1}H,
\]
and
\[
C^{-1}+VA^{-1}U
=
R+H\Sigma_uH^\top.
\]
Therefore,
\begin{align*}
(\Sigma_u^{-1}+H^\top R^{-1}H)^{-1}
&=
\Sigma_u
-
\Sigma_u H^\top
(R+H\Sigma_uH^\top)^{-1}
H\Sigma_u \\
&=
\Sigma_u
-
\Sigma_u H^\top
(H\Sigma_uH^\top+R)^{-1}
H\Sigma_u \\
&=
\Sigma_{u|y}.
\end{align*}
Thus
\begin{equation}\label{eq:posterior_cov}
    \Sigma_{u|y}
=
(\Sigma_u^{-1}+H^\top R^{-1}H)^{-1}.    
\end{equation}

Since $\Sigma_u\succ0$, we have $\Sigma_u^{-1}\succ0$. Since
$R\succ0$, we also have $R^{-1}\succ0$, and therefore
\[
x^\top H^\top R^{-1}Hx
=
(Hx)^\top R^{-1}(Hx)
\ge 0
\]
for all $x$. Hence
\[
H^\top R^{-1}H\succeq0.
\]
Consequently, for every nonzero $x$,
\[
x^\top(\Sigma_u^{-1}+H^\top R^{-1}H)x
=
x^\top\Sigma_u^{-1}x
+
(Hx)^\top R^{-1}(Hx)
>0.
\]
Therefore,
\[
\Sigma_u^{-1}+H^\top R^{-1}H\succ0.
\]
Since the inverse of a positive-definite matrix is positive definite,
\[
\Sigma_{u|y}\succ0.
\]
Thus all projected covariance determinants appearing hereafter are well-defined
for full-rank $V_r$.

\end{proof}


\subsection{Generalized determinant Rayleigh--Ritz}

The mutual-information maximization in
Theorem~\ref{th:linear_gaussian_equivalence} leads to a generalized
determinant-ratio optimization problem. We state and prove the
required determinant form of the generalized Rayleigh--Ritz
principle for completeness. The result follows from reducing a
definite generalized eigenvalue problem to a symmetric eigenproblem
and applying the Poincar\'e separation theorem (or Cauchy's
interlacing theorem) \citep[Ch.~8]{golub2013}.

\begin{lemma}[Generalized determinant Rayleigh--Ritz]
\label{lemma:gen_det_rr}

Let $A=A^\top\succeq0$ and $B=B^\top\succ0$ be matrices in
$\mathbb R^{M\times M}$. Let
$\lambda_1\ge\cdots\ge\lambda_M\ge0$ denote the generalized
eigenvalues of the matrix pencil
\[
    Av=\lambda Bv.
\]
For $1\le r\le M$, consider the maximization over all
full-column-rank matrices $V_r\in\mathbb R^{M\times r}$. Then
\[
    \max_{\operatorname{rank}(V_r)=r}
    \frac{\det(V_r^\top A V_r)}
         {\det(V_r^\top B V_r)}
    =
    \prod_{i=1}^r\lambda_i.
\]
The maximum is attained by any $r$-dimensional generalized
invariant subspace associated with the $r$ largest generalized
eigenvalues, with possible non-uniqueness when eigenvalues
are repeated.

\end{lemma}

\begin{proof}

Since $B\succ0$, define the symmetric matrix
\begin{equation}\label{eq:C_def}
    C:=B^{-1/2}AB^{-1/2}\succeq0.
\end{equation}

The generalized eigenvalues of $(A,B)$ coincide with the
eigenvalues of $C$, and their corresponding eigenvectors
satisfy
\begin{equation}\label{eq:C_eig_u}
    Av=\lambda Bv
    \quad\Longleftrightarrow\quad
    C\xi=\lambda\xi,
    \qquad
    \xi=B^{1/2}v.
\end{equation}

To verify this equivalence, substituting
$C=B^{-1/2}AB^{-1/2}$ and $\xi_i=B^{1/2}v_i$
into the symmetric eigenvalue problem gives
\begin{align*}
    C\xi_i &= \lambda_i\xi_i,\\
    B^{-1/2}AB^{-1/2}B^{1/2}v_i
        &= \lambda_i B^{1/2}v_i,\\
    B^{-1/2}Av_i
        &= \lambda_i B^{1/2}v_i,\\
    Av_i &= \lambda_i Bv_i,
\end{align*}
where the final equality follows by left-multiplying both
sides by $B^{1/2}$.

Now, let $V_r\in\mathbb R^{M\times r}$ have full column
rank, and define
\begin{equation}\label{eq:Z_def}
    Z:=B^{1/2}V_r.
\end{equation}

Then
\[
    V_r^\top A V_r=Z^\top C Z,
    \qquad
    V_r^\top B V_r=Z^\top Z.
\]
Consequently, the determinant-ratio objective becomes
\[
    \frac{\det(V_r^\top A V_r)}
         {\det(V_r^\top B V_r)}
    =
    \frac{\det(Z^\top C Z)}
         {\det(Z^\top Z)}.
\]

Let $Z=QR$ be a QR factorization, where
$Q\in\mathbb R^{M\times r}$ satisfies $Q^\top Q=I_r$
and $R\in\mathbb R^{r\times r}$ is invertible. Then
\[
    Z^\top C Z=R^\top Q^\top C Q R,
    \qquad
    Z^\top Z=R^\top R.
\]
Therefore,
\begin{equation}\label{eq:det_simple}
\begin{aligned}
    \frac{\det(Z^\top C Z)}
         {\det(Z^\top Z)}
    &=
    \frac{
        \det(R^\top)\det(Q^\top C Q)\det(R)
    }{
        \det(R^\top)\det(R)
    }\\
    &=\det(Q^\top C Q).
\end{aligned}
\end{equation}

Thus, the determinant ratio depends only on the subspace
spanned by the columns of $Z$, independently of the
invertible factor $R$. Since $B^{1/2}$ is invertible,
maximization over full-column-rank $V_r$ is equivalent
to maximization over matrices $Q$ with orthonormal columns:
\[
    \max_{\operatorname{rank}(V_r)=r}
    \frac{\det(V_r^\top A V_r)}
         {\det(V_r^\top B V_r)}
    =
    \max_{Q^\top Q=I_r}
    \det(Q^\top C Q).
\]

So now, the maximization problem reduces to finding a $Q$ that maximizes $\det (Q^\top C Q)$.

The eigenvalues of $C$ are
\(
    \lambda_1\ge\cdots\ge\lambda_M\ge0,
\)
with corresponding orthonormal eigenvectors
$\xi_1,\ldots,\xi_M$ satisfying
\[
    C\xi_i=\lambda_i\xi_i,
    \qquad
    \xi_i^\top\xi_j=\delta_{ij}.
\]
Define
\[
    \Xi_r:=[\xi_1,\ldots,\xi_r],
    \qquad
    \Lambda_r:=
    \operatorname{diag}(\lambda_1,\ldots,\lambda_r).
\]

For any $Q\in\mathbb R^{M\times r}$ satisfying
$Q^\top Q=I_r$, the matrix $Q^\top C Q$ is symmetric
positive semidefinite. Let its eigenvalues be
\[
    \mu_1\ge\cdots\ge\mu_r\ge0.
\]
By the Poincar\'e separation theorem, equivalently the
Courant--Fischer variational principle applied to the
compression of $C$ onto the $r$-dimensional subspace
$\operatorname{range}(Q)$, these Ritz values satisfy
\[
    \mu_i\le\lambda_i,
    \qquad i=1,\ldots,r.
\]
Therefore,
\begin{equation}\label{eq:poincare_sep}
    \det(Q^\top C Q)
    =
    \prod_{i=1}^r\mu_i
    \le
    \prod_{i=1}^r\lambda_i.
\end{equation}

It remains to show that this upper bound is attainable.
Choose
\[
    Q=\Xi_r=[\xi_1,\ldots,\xi_r].
\]
Then
\[
\begin{aligned}
    CQ
    &=C[\xi_1,\ldots,\xi_r]\\
    &=[\lambda_1\xi_1,\ldots,\lambda_r\xi_r]\\
    &=Q\Lambda_r.
\end{aligned}
\]
Premultiplying by $Q^\top$ gives
\[
    Q^\top C Q
    =
    Q^\top Q\Lambda_r
    =
    \Lambda_r,
\]
since $Q^\top Q=I_r$. Hence
\[
    \det(Q^\top C Q)
    =
    \det(\Lambda_r)
    =
    \prod_{i=1}^r\lambda_i.
\]
Together with \eqref{eq:poincare_sep}, this establishes
\begin{equation}\label{eq:max_det}
    \max_{Q^\top Q=I_r}
    \det(Q^\top C Q)
    =
    \prod_{i=1}^r\lambda_i.
\end{equation}

We now map the maximizing subspace back to the original
generalized eigenvalue problem.

Since $Z=B^{1/2}V_r$ and $Z=QR$, we have
\[
    V_r=B^{-1/2}QR.
\]
Because $R\in\mathbb R^{r\times r}$ is invertible,
\[
    \operatorname{range}(V_r)
    =
    \operatorname{range}(B^{-1/2}Q).
\]
For the maximizing choice $Q=\Xi_r$, this gives
\[
\begin{aligned}
    \operatorname{range}(V_r)
    &=
    \operatorname{range}(B^{-1/2}\Xi_r)\\
    &=
    \operatorname{span}\{v_1,\ldots,v_r\},
\end{aligned}
\]
where the generalized eigenvectors are related to the
eigenvectors of $C$ through
\begin{equation}\label{eq:phi}
    v_i=B^{-1/2}\xi_i,
\end{equation}
as established in \eqref{eq:C_eig_u}.

Thus, the maximizing subspace is an $r$-dimensional
generalized invariant subspace associated with the
largest $r$ generalized eigenvalues of
\[
    Av=\lambda Bv.
\]

For $r<M$ and $\lambda_r>\lambda_{r+1}$, the maximizing
$r$-dimensional subspace is unique, although the basis
chosen within that subspace is not. If
$\lambda_r=\lambda_{r+1}>0$, the maximizing subspace is
not unique: any $r$-dimensional subspace containing the
eigendirections associated with eigenvalues strictly
larger than $\lambda_r$, together with an appropriate
choice of directions from the eigenspace corresponding
to $\lambda_r$, attains the same determinant value.

If $\lambda_r=0$, the determinant ratio vanishes for
every admissible $V_r$, so every such matrix attains
the maximum. For $r=M$, the only admissible
$M$-dimensional subspace is $\mathbb R^M$.

This completes the proof.

\end{proof}

\subsection{Whitened sensing and weighted SAPOD representation}
\begin{lemma}[Whitened sensing and weighted SAPOD representation]\label{lemma:whitened_sapod_metric}
    Under the assumptions of Lemma~\ref{lemma:linear_gaussian_covariances}, define
    \[
    \tilde y:=R^{-1/2}y,
    \qquad
    \tilde H:=R^{-1/2}H,
    \qquad
    \tilde\varepsilon:=R^{-1/2}\varepsilon.
    \]
    Then whitening preserves mutual information between the state coordinates and measurements
    \[
    I(V_r^\top u;y)=I(V_r^\top u;\tilde y).
    \]
    
    Suppose a mutual-information-optimal projection direction $v_j$ satisfies
    \begin{equation}\label{eq:gevp_lemma}
        \Sigma_{\hat u}v_j
        =
        \gamma_j\Sigma_uv_j,
        \qquad 0<\gamma_j<1.
    \end{equation}
    Then
    \[
        G_R\Sigma_uv_j
        =
        \lambda_jv_j,
        \qquad
        \lambda_j=\frac{\gamma_j}{1-\gamma_j}.
    \]
    
    Since $v_j\in\operatorname{range}(G_R)$, there exists a vector $\psi_j$ such that $v_j=G_R\psi_j$. This vector thus satisfies the noise-weighted SAPOD eigenproblem of \eqref{eq:weighted_gevp} with $W=R^{-1}$.
    \[
        G_R\Sigma_uG_R\psi_j
        =
        \lambda_jG_R\psi_j.
    \]
    The associated linear projection coordinate is therefore
    \[
        v_j^\top u=\psi_j^\top G_Ru.
    \]
        
    
\end{lemma}

\begin{proof}
    \textbf{1. Wiener Covariance} \\
    Restating the assumptions: we have a linear observation model with sensor noise: $y = H u + \varepsilon$, where $\varepsilon \sim \mathcal{N}(0, R),\,R\succ 0$. 
    Since $R\succ0$, the whitening map $R^{-1/2}$ is invertible and a deterministic bijection on the observation space. Therefore,
    the transformation
    \[
        \tilde y := R^{-1/2}y
    \]
    does not change the mutual information:
    \[
        I(V_r^\top u;y)=I(V_r^\top u;\tilde y).
    \]
    In the whitened coordinates, we have
    \[
        \tilde y = \tilde H u + \tilde\varepsilon,
        \qquad
        \tilde H := R^{-1/2}H,
        \qquad
        \tilde\varepsilon := R^{-1/2}\varepsilon \sim \mathcal N(0,I).
    \]
    Thus the following algebra is performed without loss of generality in
    whitened sensor coordinates. In the original sensor coordinates, the
    corresponding sensor metric is
    \begin{equation}\label{eq:G_R_def}
        G_R := \tilde H^\top \tilde H
        =
        H^\top R^{-1}H.        
    \end{equation}

    The cross-covariance in whitened coordinates follows directly from
    \[
    \tilde y=\tilde H u+\tilde\varepsilon,
    \qquad
    \mathbb E[u\tilde\varepsilon^\top]=0.
    \]
    Thus
    \begin{align*}
    \Sigma_{u\tilde y}
    &:=\mathbb E[u\tilde y^\top] \\
    &=\mathbb E\!\left[u(\tilde H u+\tilde\varepsilon)^\top\right] \\
    &=\mathbb E[uu^\top]\tilde H^\top
        +\mathbb E[u\tilde\varepsilon^\top] \\
    &=\Sigma_u\tilde H^\top.
    \end{align*}
    
    Similarly, since $\mathbb E[\tilde\varepsilon u^\top]=0$ and
    $\mathbb E[\tilde\varepsilon\tilde\varepsilon^\top]=I$, the whitened
    sensor covariance is
    \begin{align*}
    \Sigma_{\tilde y}
    &:=\mathbb E[\tilde y\tilde y^\top] \\
    &=\mathbb E\!\left[(\tilde H u+\tilde\varepsilon)
    (\tilde H u+\tilde\varepsilon)^\top\right] \\
    &=\tilde H\mathbb E[uu^\top]\tilde H^\top
    +\mathbb E[\tilde\varepsilon\tilde\varepsilon^\top] \\
    &=\tilde H\Sigma_u\tilde H^\top+I.
    \end{align*}
    
    Therefore, the covariance of the linear conditional mean
    $\hat u=\mathbb E[u\mid \tilde y]$ is
    \begin{align*}
    \Sigma_{\hat u}
    &=
    \Sigma_{u\tilde y}\Sigma_{\tilde y}^{-1}\Sigma_{\tilde y u} \\
    &=
    \Sigma_u\tilde H^\top
    (\tilde H\Sigma_u\tilde H^\top+I)^{-1}
    \tilde H\Sigma_u.
    \end{align*}
    
    Substituting this explicit covariance into our intermediate GEVP~\eqref{eq:gevp_lemma} and pre-multiplying both sides by $\Sigma_u^{-1}$ yields:
    \begin{equation}\label{eq:gevp_2}
        \tilde H^\top (\tilde H \Sigma_u \tilde H^\top + I)^{-1} \tilde H \Sigma_u v_j = \gamma_j v_j.
    \end{equation}

    \textbf{2. Recovery of Linear SAPOD} \\

    We use the push-through identity
    \begin{equation}\label{eq:pushforward}
        A^\top(I + ABA^\top)^{-1}A
    =
    (I + A^\top A B)^{-1}A^\top A,   
    \end{equation}
    where the inverses exist because $I + ABA^\top\succ0$ and
$I + A^\top A B$ is nonsingular. Applying \eqref{eq:pushforward} with $A=\tilde H$ and $B=\Sigma_u$, and using \eqref{eq:G_R_def}, gives
    \begin{equation}
        \tilde H^\top(I + \tilde H\Sigma_u\tilde H^\top)^{-1}\tilde H
    =
    (I+G_R\Sigma_u)^{-1}G_R,    
    \end{equation}
    which is the RHS of equation~\eqref{eq:gevp_2}. Notice the explicit dependence on whitened coordinates is removed through the definition of the sensor metric $G_R$ in equation~\eqref{eq:G_R_def}.
    
    Thus the eigenproblem~\eqref{eq:gevp_2} becomes
    \begin{align}
        (I + G_R\Sigma_u)^{-1}G_R \Sigma_u v_j &= \gamma_j v_j \nonumber\\
        G_R \Sigma_u v_j & = \gamma_j (I + G_R\Sigma_u) v_j \nonumber\\
        G_R \Sigma_u v_j & = \gamma_j v_j+\gamma_j G_R\Sigma_u v_j \nonumber\\
        (1-\gamma_j)G_R\Sigma_u v_j &= \gamma_j v_j \nonumber\\
         G_R \Sigma_u v_j &= \lambda_j v_j,
    \qquad
    \lambda_j = \frac{\gamma_j}{1 - \gamma_j}. \label{eq:gevp_3}
    \end{align}

    For $\lambda_j>0$, the eigenvalue equation \eqref{eq:gevp_3} implies
    \[
        v_j=\lambda_j^{-1}G_R\Sigma_uv_j.
    \]
    Hence $v_j\in\operatorname{range}(G_R)$.
    
    Since $G_R\succeq0$ may be singular, there exists a vector $\psi_j$ such that
    \begin{equation}\label{eq:v_j}
        v_j=G_R\psi_j.
    \end{equation}
        
    However, note that this representation is not necessarily unique since vectors in $\ker(G_R)$ do not change the product $G_R\psi_j$.
    
    Substituting \eqref{eq:v_j} into \eqref{eq:gevp_3} yields
    \begin{equation}\label{eq:G_R_eig}
        G_R\Sigma_uG_R\psi_j
        =
        \lambda_jG_R\psi_j,
    \end{equation}
        
    which is the inverse-noise-weighted SAPOD generalized eigenvalue problem of \eqref{eq:weighted_gevp} with $W=R^{-1}$.
    
    The correspondence between these vectors also establishes
    \begin{equation}\label{eq:v_j_sapod_correspondence}
        v_j^\top u
        =
        \psi_j^\top G_Ru.    
    \end{equation}
    
    Thus, the linear-Gaussian mutual-information objective \eqref{eq:mi_max_objective} and weighted SAPOD with $W=R^{-1}$ \eqref{eq:weighted_gevp} identify the same sensor-metric latent coordinates, up to normalization. The physical modes $\psi_j$ and the Euclidean projection directions $v_j$ need not span the same subspace.
    
    This completes the proof.

    
    


\end{proof}

\subsection{Main Theorem: Information optimality of noise-weighted SAPOD coordinates} \label{sec:lin_gauss_proof_main}
Finally, we prove the main theorem~\ref{th:linear_gaussian_equivalence}.

\begin{proof}
Let $z_r=V_r^\top u$ be the general projected coordinates. The mutual information is defined via differential conditional entropies:
\begin{equation}\label{eq:entropies}
    I(z_r ; y) = h(z_r) - h(z_r \mid y).    
\end{equation}

Since $z_r = V_r^\top u$ is a linear projection of a Gaussian, it is also Gaussian. Moreover, since $V_r$ has full column rank and $\Sigma_u \succ 0$ by assumption, the projected covariance $V_r^\top \Sigma_u V_r$ is positive definite. The differential entropy of an $r$-dimensional multivariate Gaussian $x \sim \mathcal{N}(0, \Sigma)$ is $h(x) = \frac{1}{2}\log((2\pi e)^r \det(\Sigma))$ by definition. Using the determinant identity $c^r\det(A)=\det(cA)$ for $A\in\mathbb{R}^{r\times r}$, this simplifies to $h(x)=\frac{1}{2}\log\det(2\pi e \Sigma)$.
Therefore, the unconditional entropy of the projection is:
\begin{equation}\label{eq:uncond_entropy}
    h(z_r) = \frac{1}{2}\log\det(2\pi e V_r^\top \Sigma_u V_r).    
\end{equation}

By Lemma~\ref{lemma:linear_gaussian_covariances}, the conditional covariance is
\(\Sigma_{u|y}=\Sigma_u-\Sigma_{\hat u}\succ0\) from \eqref{eq:cond_cov}. Thus, projecting it onto the basis $V_r$ with full column rank yields the conditional entropy of $z_r$ given $y$:
\begin{align}
    h(z_r \mid y) & = \frac12\log\det(2\pi e\,V_r^\top\Sigma_{u|y}V_r)\nonumber\\
                 & =  \frac{1}{2}\log\det\big(2\pi e V_r^\top (\Sigma_u - \Sigma_{\hat{u}}) V_r\big). \label{eq:cond_entropy}
\end{align}
By substituting the entropies in equations~\eqref{eq:uncond_entropy}--\eqref{eq:cond_entropy} back into \eqref{eq:entropies}, we note that the difference of logs becomes the log of the determinant ratio. Because the logarithm is monotonically increasing, maximizing $I(z_r ; y)$ is equivalent to maximizing the determinant ratio directly:
\begin{equation}\label{eq:det_obj}
    \arg\max_{\mathrm{rank}(V_r)=r} I(z_r ; y) = \arg\max_{\mathrm{rank}(V_r)=r} \frac{\det(V_r^\top \Sigma_u V_r)}{\det\big(V_r^\top (\Sigma_u - \Sigma_{\hat{u}}) V_r\big)}.
\end{equation}

Applying Lemma~\ref{lemma:gen_det_rr} with
$A=\Sigma_u$ and $B=\Sigma_{u|y}$
shows that the maximizing subspace is spanned by the leading generalized
eigenvectors of
\begin{equation}\label{eq:gen_eig}
    \Sigma_u v_j=\kappa_j\Sigma_{u|y}v_j.
\end{equation}

Substituting equation~\eqref{eq:cond_cov}, \eqref{eq:gen_eig}
may be written as
\[
\Sigma_uv_j=\kappa_j(\Sigma_u-\Sigma_{\hat u})v_j,
\]
or equivalently,
\[
\Sigma_{\hat u}v_j
=
\gamma_j\Sigma_u v_j,
\qquad
\gamma_j=\frac{\kappa_j-1}{\kappa_j}.
\]

Finally, \eqref{eq:v_j} in Lemma~\ref{lemma:whitened_sapod_metric} shows that the corresponding positive-information projection directions satisfy
\[
v_j = G_R \psi_j,
\qquad
\lambda_j = \frac{\gamma_j}{1-\gamma_j}
\implies
\lambda_j = \kappa_j - 1,
\]
where $\psi_j$ satisfies the inverse-noise-weighted SAPOD generalized eigenvalue problem \eqref{eq:G_R_eig}:
\[
G_R\Sigma_uG_R\psi_j
    =
\lambda_jG_R\psi_j.
\]

Collecting the leading $r$ directions, we can state - in matrix form - the correspondence between the Euclidean spaces spanned by $V_r$ and $\Psi_r$:
\[
V_r = G_R\Psi_r,
\]

up to invertible changes of basis within the retained eigenspaces. Their projection of the state $u$ recovers the sensor-metric SAPOD coefficients,
\[
 V_r^\top u =\Psi_r^\top G_R u =: q_r^{G_R}.
\]
Since the columns of $V_r$ maximize the determinant ratio \eqref{eq:det_obj}, the above result implies that the sensor-metric SAPOD coefficients $q_r^{G_R}$ maximize mutual information with the measurements among all rank-$r$ linear projections of the state. 

This completes the proof.
\end{proof}

\end{appendix}

\begin{Backmatter}

\paragraph{Acknowledgments}
The authors used OpenAI's GPT-6 Luna to assist with Python
code debugging and figure formatting only. These tools were used during 2026.
The authors reviewed the generated material
and take full responsibility for the scientific content,
analyses, and conclusions of this work.

\paragraph{Funding Statement}
K.H.M. would like to acknowledge support from the
Natural Sciences and Engineering Research Council of Canada
through the Postgraduate Scholarships--Doctoral program (PGS D), and from the
Rao and Usha Varanasi Endowed Fellowship in Aeronautics
and Astronautics at the University of Washington. The authors additionally acknowledge support from the National Science Foundation
through the AI Institute in Dynamic Systems (award 2112085) and Boeing Commercial Airplanes.
The funders had no role in the study design, data analysis, interpretation of results, or preparation of the manuscript.

\paragraph{Competing Interests}
The authors declare no competing interests.

\paragraph{Data Availability Statement} 
The pitching-airfoil DNS data are available from \url{https://deepblue.lib.umich.edu/data/concern/data_sets/6395w7505?locale=en}.
During peer review, the reproducibility package for the Boeing Gaussian bump and KS datasets as well as the code will be made available from the corresponding author upon reasonable request.

\paragraph{Ethical Standards}
This study did not involve human participants or animal
subjects and therefore did not require ethics approval.

\paragraph{Author Contributions}
Conceptualization: K.H.M.;
Methodology: K.H.M.;
Software: K.H.M.;
Formal analysis: K.H.M.;
Investigation: K.H.M., K.M., O.W.;
Data curation: K.H.M., O.W.;
Visualization: K.H.M.;
Writing -- original draft: K.H.M.;
Writing -- review and editing: K.H.M., K.M., O.W.;
Supervision: K.M., O.W.;
Resources and funding acquisition: K.H.M., O.W..
All authors reviewed and approved the submitted manuscript.


\printbibliography

\end{Backmatter}

\end{document}